\pdfoutput=1
\PassOptionsToPackage{hyphens}{url}
\documentclass[mnsc,nonblindrev]{informs1}
\usepackage[T1]{fontenc}

\OneAndAHalfSpacedXI
\DeclareMathSizes{10}{10}{6}{5}
\usepackage[left=1in,top=1in,right=1in,bottom=1in]{geometry}
\usepackage{amssymb,amsmath,amsxtra,amstext,mathtools}
\usepackage{graphicx,booktabs,enumerate,array,multirow,float,threeparttable}
\usepackage[caption=false]{subfig}
\usepackage[table]{xcolor}
\usepackage[english]{babel}
\usepackage{etoolbox}
\IfFileExists{xurl.sty}{\usepackage{xurl}}{}
\definecolor{MyDarkRed}{RGB}{158,0,0}
\usepackage[colorlinks=true,citecolor=MyDarkRed,urlcolor=MyDarkRed,linkcolor=MyDarkRed]{hyperref}
\hypersetup{pdftitle={Who Gets the Chips? Lease Guarantees and Equity Stakes in the AI Supply Chain},pdfauthor={Mengyuan Lu and Fasheng Xu}}
\graphicspath{{fig/}}
\makeatletter
\long\def\FIGURE#1#2#3{%
  \long\def\testfignote{#3}%
  \long\def\itis@empty{}%
  \ifx\testfignote\itis@empty
    \long\def\fignote##1{\relax}%
  \else
    \long\def\fignote##1{\par\noindent
      \FigureNoteStyle\HD{11}{0}{\it\FigureNoteName}\enskip ##1\endgraf}%
  \fi
  \setbox4=\hbox to \hsize{\vbox{%
    \begin{minipage}{\hsize}
      \hbox to\hsize{\hss{#1}\hss}%
      \vspace{0.5em}%
      \caption[]{#2}%
      \fignote{#3}%
    \end{minipage}}}%
  \box4}
\makeatother
\usepackage{natbib}
\bibpunct[, ]{(}{)}{,}{a}{}{,}
\def\bibfont{\small}

\TheoremsNumberedThrough
\EquationsNumberedThrough
\mathtoolsset{showonlyrefs=true}
\newcommand{\E}{\mathbb{E}}

\begin{document}
\raggedbottom
\RUNAUTHOR{Lu and Xu}
\RUNTITLE{Who Gets the Chips?}
\TITLE{Who Gets the Chips? Lease Guarantees and Equity Stakes in the AI Supply Chain}
\ARTICLEAUTHORS{
\AUTHOR{Mengyuan Lu$^1$ ~~~ Fasheng Xu$^2$ \\[-2mm]}
\AFF{$^1$School of Business, Sun Yat-sen University} 
\AFF{$^2$School of Business, University of Connecticut} 
} 
\ABSTRACT{How can a supplier influence who gets scarce graphics processing units (GPUs) without changing its price or allocation rule? Two AI cloud providers can sell all the compute they deliver. Before supply is known, each leases space and power for every GPU ordered. The supplier rations GPUs in proportion to orders. When the supplier guarantees rent against default, landlords charge less, encouraging larger orders. Our analysis yields four key insights. First, the supplier may guarantee only the riskier provider's lease. The riskier provider saves more rent per GPU ordered, so backing it can generate more sales. As facility rents rise, its smaller lease can cost less to guarantee even when backing the safer provider would sell more chips. Second, the supplier may offer guarantees that lower the three firms' combined profit or decline others that would raise it. A guarantee can increase sales while raising total rent and shifting chips to the riskier provider, which earns less per GPU before rent. Third, at intermediate margins per GPU, the supplier can earn more with lease guarantees even when optimal discounts sell more chips. A guarantee lowers rent on all reserved space. Under rationing, ordering more GPUs may barely increase deliveries. Encouraging larger orders can therefore require steep discounts on every GPU delivered. Fourth, the supplier may withhold one provider's guarantee to steer chips toward a rival it partly owns, even if total sales fall. As equal stakes in both providers rise, each resulting policy change raises the three firms' combined profit.}
\KEYWORDS{AI supply chain, lease guarantees, capacity rationing, partial ownership, supply chain finance}
\HISTORY{December 2026}
\maketitle

\vspace{-8mm}

\section{Introduction}\label{sec:intro}

A cloud provider can have customers under contract and still pay rent on empty racks. Cloud providers often lease space, power, and cooling before taking delivery of graphics processing units (GPUs). Lease payments can begin before the chips arrive, while service revenue depends on the compute the provider delivers. A GPU supplier can help the provider secure a lease by agreeing to pay the rent if the provider defaults. Why would the supplier assume that obligation when other customers are competing for the same chips?

NVIDIA offers such guarantees selectively. It reports that some providers have difficulty securing infrastructure for their planned deployments and that it expects large cloud providers and investment-grade customers to secure facilities on their own \citep{NVIDIA2026Q2Form10Q}. As of October 25, 2026, NVIDIA reported \$3.5 billion in maximum gross exposure on guarantees for the land, power, and building shells leased by specialized GPU cloud providers, known as \emph{neoclouds} \citep{NVIDIA2026Q3CFOCommentary}.

Nscale contracted to provide Microsoft with computing capacity at a facility in Ward County, Texas, leased from Ionic Digital \citep{Nscale2025MicrosoftDeployment}. The lease ties monthly rent to contracted power capacity and requires a guarantee from Nscale's GPU supplier \citep{IonicNscale2025Lease}. The service term for each tranche of compute begins when Microsoft accepts it \citep{Nscale2026AmendedS1}. A delay in GPU deliveries can therefore leave Nscale paying rent on capacity that has yet to earn service revenue. In October 2025, NVIDIA, already an investor in Nscale, agreed to guarantee Nscale's lease payments for the first five years, up to a total of \$860.34 million \citep{Nscale2026AmendedS1}.

An extra GPU sold to one provider need not be an extra sale for the supplier. A lease guarantee can lower the cost of reserving space and power, encouraging the provider to order more GPUs. Each additional chip it receives would otherwise have gone unsold or gone to its rival. 
At a common GPU price, only new sales generate additional hardware margin to help cover the supplier's expected guarantee payment on the entire reservation.

An equity stake gives the supplier a reason to care who gets a chip it could sell to either provider. The supplier earns the same margin per GPU either way, but it also shares in the profit of a provider it partly owns. Which leases does the supplier choose to guarantee, and how does that choice affect who gets the chips? How do equity stakes in the providers influence the supplier's decision? When does the supplier's preferred policy fail to maximize supply chain profit, the combined operating profit of the supplier and both providers?

We develop a game-theoretic model of a segment of the AI supply chain in which two cloud providers compete for GPUs from a single supplier. Although Nscale's lease required a supplier guarantee, we ask whether the supplier would offer one even when both providers can lease facilities on their own at rents that reflect their default risk. Both providers can borrow to finance GPU purchases, but the provider more likely to default pays a higher financing premium. It therefore earns a lower expected contribution per chip before rent.

To isolate the incentive to sell more GPUs, we first assume the supplier holds no equity in either provider. The supplier can guarantee either lease, both, or neither. It charges both providers the same GPU price and commits to fill both orders when possible and to ration scarce GPUs in proportion to orders. Landlords quote lower rents on guaranteed leases because the supplier pays in default. Before supply is known, each provider orders GPUs and reserves space and power for its entire order. It owes rent even on capacity left idle by a GPU shortfall.

We focus on providers that have already contracted to sell all the compute they can deliver.\footnote{Appendix~\ref{sec:demand-risk} examines how the results change when the providers also compete for customers.} This lets us isolate how lease guarantees affect competition for GPUs when the supplier's price and allocation rule are fixed. Since the supplier could also encourage orders by cutting prices, we compare guarantees with buyer-specific GPU discounts. We then examine how the supplier's guarantee decisions change when it holds a stake in one provider or equal stakes in both.

Our analysis yields four findings. First, the supplier may guarantee only the riskier provider's lease. Higher default risk makes each reservation more costly to guarantee but also increases the rent saving per reservation. At lower rents, the riskier provider saves more relative to its contribution per GPU, so backing it can generate more sales than backing its safer rival. At higher rents, backing the safer provider sells more chips. Yet the riskier provider's lower contribution limits how much capacity it reserves, so its lease can cost less to guarantee in total.

Second, the supplier may offer a guarantee that reduces supply chain profit or decline one that would increase it. Suppose only the riskier provider receives a guarantee and expands its order. Under proportional rationing, the safer provider expects the supplier to fill a smaller fraction of its order. To limit the rent it pays on idle capacity, the safer provider may order fewer GPUs. It then receives fewer chips even when supply turns out to be ample. New sales can cover the supplier's expected guarantee payment. Yet the extra rent and the contribution lost on chips shifted to the riskier provider can outweigh the value of those sales to the supply chain. Conversely, when the supplier can sell every GPU without a guarantee, it declines to guarantee the safer provider's lease. Shifting chips to that provider can raise supply chain profit but brings the supplier no new sales.

Third, the supplier can earn more by guaranteeing rent than by discounting GPUs despite selling fewer chips. To compare costs, first consider a discount that induces the same orders as a guarantee. A guarantee saves rent on every reservation, whereas a discount applies only to deliveries. As an order grows, the expected fraction filled falls, so the last reservation adds fewer expected deliveries than the average reservation. A price cut large enough to induce that last reservation applies to every GPU the provider buys. At those orders, a discount can cost the supplier more than a guarantee. The discount reduces the amount the provider borrows per GPU, raising supply chain profit if the provider buys GPUs and pays a positive financing premium. When the supplier optimizes each instrument, it can still prefer guarantees at intermediate margins per GPU. What the supplier saves by guaranteeing rent can outweigh the margin on the extra chips it would sell under optimal discounts.

Fourth, the supplier may forgo sales to redirect scarce GPUs to a provider it partly owns. Suppose the supplier would otherwise guarantee only the rival's lease. The stake can induce the supplier to withdraw that guarantee, choosing to cover neither lease before orders are placed. The rival then orders less. If both providers would order under the guarantee, the partly owned provider gains chips at every level of supply, even though the supplier may sell fewer GPUs overall. The extra equity income and the savings on guarantee payments can cover the margin on forgone sales.

With equal stakes, shifting a dollar of profit between providers leaves the supplier's equity income unchanged. As the common stake rises, the supplier switches policies only if its share of the providers' combined gain covers any loss in its own operating profit. Because the supplier owns only a fraction of each provider, their full gain exceeds the loss. Each switch therefore raises supply chain profit. A sufficiently large common stake leads the supplier to maximize supply chain profit across the four policies even without full ownership.

To gauge the scale of reallocation, we calibrate the model to the first five years of Nscale's Texas lease. 
We take rent from the lease but allow both providers to lease on their own and set aside equity stakes. When choosing among the four guarantee policies, the supplier backs only the riskier provider over a narrow range of compute prices. Across the sampled combinations of compute price and minimum supply where it does so, a median of 84\% of the recipient's additional GPUs would otherwise have gone to its rival. Supply chain profit falls relative to no guarantee in every such case, and optimal discounts would earn the supplier more in most of them.

The remainder of this paper is organized as follows. Section~\ref{sec:literature} reviews the related literature. Sections~\ref{sec:model} and~\ref{sec:procurement} present the model and procurement without guarantees. Section~\ref{sec:guarantees} analyzes guarantee choice and its effects on sales, allocation, and profit. Sections~\ref{sec:discounts} and~\ref{sec:equity} examine GPU discounts and equity ownership, respectively. Section~\ref{sec:conclusion} concludes. Appendix~\ref{app:supplementary} presents supplementary analyses with their proofs, and Appendix~\ref{app:proofs} proves the main-text results.

\section{Literature Review}\label{sec:literature}

We build on research in supply chain finance, capacity allocation, and partial ownership.

\subsection{Supply Chain Finance and Credit Guarantees}\label{sec:lit-finance}

Trade credit \citep{YangBirge2018}, factoring and reverse factoring \citep{KouvelisXu2021}, and platform lending \citep{HuangEtAl2025} link financing to procurement and risk sharing. Trade credit can soften price competition among financially constrained suppliers \citep{PeuraYangLai2017}. In \citet{Ning2022}, buyers compete for customers and may order more with trade credit than with outside financing. Our providers compete for GPUs to serve customers already under contract.

\citet{ZhouLinCai2020} ask who guarantees a retailer's bank loan. In \citet{LiuSongXiao2026}, a supplier's guarantee can signal a buyer's creditworthiness. Even under complete information, a larger guarantee can raise the buyer's order at a fixed wholesale price. Our supplier chooses whose lease to guarantee, knowing that a sale to one provider can displace a sale to the other.

The choice of contract matters. Fixed default costs can break the equivalence of buybacks and revenue sharing \citep{KouvelisZhao2016}. For a given budget, capacity subsidies can induce more investment than sales subsidies \citep{KazazWebsterYadav2023}. Here a lease guarantee can cost the supplier less than a GPU discount that induces the same orders, even though the discount reduces borrowing.

\subsection{Capacity Allocation and Cloud Infrastructure}\label{sec:lit-capacity}

Under proportional rationing, larger orders secure larger shares \citep{LeePadmanabhanWhang1997}. \citet{CuiZhang2018} predict that buyers with limited strategic reasoning order more on average as capacity shrinks. Order inflation depends on the allocation rule \citep{ChoTang2014,SpiliotopoulouEtAl2022} and can fall when buyers know whether a rival has ordered \citep{CuiGaurLiu2024}. Anticipated chip shortages can spur aggressive bids \citep{ChenDeshpande2026}. Here a lease guarantee lowers reservation costs without changing the GPU price or allocation rule. We distinguish new sales from chips diverted from a rival to explain how supplier profit can rise while supply chain profit falls.

Suppliers can charge higher reservation fees when buyers retain a larger share of the gains from transferring unused capacity \citep{KhanjariEtAl2022}. Cloud customers can reserve capacity or pay for usage \citep{ChenLeeMoinzadeh2019} and combine both options to meet demand surges \citep{ChenLeiMoinzadeh2024}. Providers plan infrastructure before deploying servers \citep{LiuEtAl2025CloudDeployment}. Data center space and contracted power limit how many servers they can deploy \citep{ChenEtAl2023}. Power shortages can also constrain operations at existing AI data centers \citep{NetessineShunko2026}.

Leases and debt finance data centers \citep{VanNieuwerburgh2026}. Missed payments for compute can leave providers unable to pay rent \citep{VanNieuwerburghSu2026}. In \citet{Wagner2026}, a vendor may offer a guarantee because it can put the assets to better use than outside buyers after default. Here new GPU sales can justify a guarantee even without recovery in default.

\subsection{Partial Ownership and Competition}\label{sec:lit-ownership}

Holding a stake in a rival can soften output competition and encourage a retailer to learn about demand \citep{AvivShamir2021}. A stake in its supplier can shape retail pricing \citep{FangJiangSun2023} and capacity financing through advance orders \citep{AvinadavShamir2023}. In \citet{LaiMengShang2026}, a software vendor's stake in a foundation model provider encourages investment in model development and raises total industry profit when development costs are sufficiently low. Favoring a partly owned supplier can strengthen or weaken suppliers' incentives to innovate \citep{ChenMihmSchlapp2025}.

Ownership and control need not coincide. In the full-integration benchmark of \citet{XuWangChenXie2026FM}, an AI firm must use its own foundation model. In \citet{Xiong2026Compute}, a supplier's stakes alone leave competing AI labs' expected compute spending unchanged when financing is unconstrained. Here, too, a nonvoting stake leaves orders unchanged for a given guarantee policy. Yet the supplier can steer GPUs toward a provider it partly owns by withdrawing the rival's guarantee, even if total sales fall. As equal stakes in both providers rise, each resulting policy change raises supply chain profit.

\section{Model}\label{sec:model}

\begin{figure}[!htb]
\centering
\FIGURE{\includegraphics[width=\linewidth]{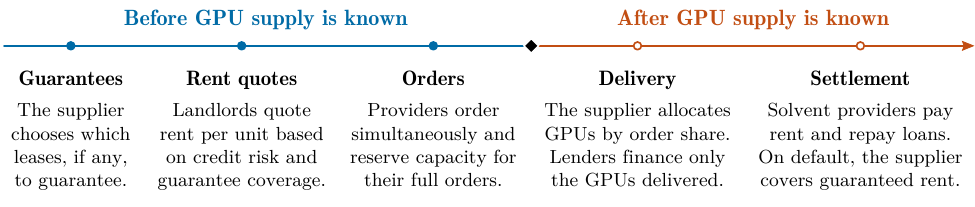}}{Timing of Guarantees, Orders, and Deliveries\label{fig:timing}}{}
\end{figure}

Two cloud providers, $i\in\{A,B\}$, compete for GPUs from a single supplier in one procurement cycle. Both can rent space and finance purchases, although $A$ is more likely to default than $B$. Before landlords quote rents, the supplier chooses which leases, if any, to guarantee (Figure~\ref{fig:timing}). A guarantee commits the supplier to pay if a provider defaults, so the landlord quotes a lower rent. Lower rent makes a larger order less costly because each provider must reserve data center space and power for its entire order before supply is known. It borrows only for GPUs delivered but owes rent even on capacity left idle by a shortfall.

The supplier charges both providers the same fixed wholesale price $w>0$ and incurs a production cost $c\in[0,w)$ per GPU. At the posted price, the supplier earns a margin of $h=w-c$ per GPU delivered. A GPU provides one unit of compute over the cycle at no additional operating cost. In the baseline, customers contract for all the compute each provider can supply at a fixed price $p>0$ per unit, so a solvent provider earns revenue $p$ per GPU delivered.\footnote{CoreWeave \citeyearpar[]{CoreWeave2025AmendedS1} reports that it typically orders new systems only when customer contracts cover the computing capacity those systems will provide. \citet[]{Nscale2026AmendedS1} similarly reports that it typically orders infrastructure components upon signing customer contracts.}

\subsection{GPU Supply, Procurement, and Financing}\label{sec:primitives}

\textit{Orders and Deliveries.} After observing rent quotes, the providers simultaneously order GPUs and reserve capacity. When allocating GPUs, NVIDIA considers whether customers will have space and power ready upon delivery \citep[]{NVIDIA2026Q3EarningsCall}. We assume that each unit of capacity provides space, power, and cooling for one GPU. An order qualifies for allocation only up to the capacity reserved. Excess capacity incurs rent and has no other use during the cycle, so provider $i$ reserves exactly $q_i$ units for an order of $q_i\geq 0$ GPUs.

The providers order before observing GPU supply $K\sim U[K_L,K_H]$, where $0<K_L<K_H$ and $\bar K=(K_L+K_H)/2$ is the mean. The supplier commits in advance to fill all orders when possible and to ration scarce GPUs in proportion to orders. In the rationing game of \citet{LeePadmanabhanWhang1997}, a manufacturer uses this rule to allocate random output among identical retailers. Here buyers differ in credit risk, and the supplier can influence orders by guaranteeing leases.

Let $Q=q_A+q_B$ denote total orders. If $Q=0$, neither provider receives any GPUs. For $Q>0$, the common \textit{fill rate} is $\min\{1,K/Q\}$. Provider $i$ receives $x_i=q_i\min\{1,K/Q\}$ GPUs, so its expected deliveries equal its order times the expected fill rate $\mathcal F(Q)$,
\begin{equation}\label{allocation_q}
 \bar{x}_i=\E[x_i]=q_i\,\mathcal F(Q),\qquad
 \mathcal F(Q)=\E\!\left[\min\left\{1,\frac{K}{Q}\right\}\right]
 =\frac{\E[\min\{K,Q\}]}{Q}.
\end{equation}
The supplier's expected sales are $\bar{X}=\bar{x}_A+\bar{x}_B=\E[\min\{K,Q\}]$. A larger order can generate new sales when supply exceeds total orders. When supply falls short, ordering more can shift GPUs from a rival but cannot increase total sales.

\textit{Credit Risk and GPU Financing.} Competitive lenders advance $w$ per GPU delivered. Provider $i$ then defaults if it suffers a firm-level credit shock \citep{KouvelisXu2021}. The shock occurs with exogenous probability $\rho_i$, where $0<\rho_B<\rho_A<1$. The shocks are independent of each other and of $K$. In default, the provider generates no operating cash flow and its creditors recover nothing from it. %

The financing premium $\eta_i$ covers funding and servicing costs per dollar lent, separately from expected default losses. We assume these costs are higher for $A$ ($0\leq\eta_B<\eta_A$) because a riskier loan requires closer monitoring. To receive $(1+\eta_i)w$ in expectation per GPU, a lender must collect $(1+\eta_i)w/(1-\rho_i)$ when the provider is solvent. Subtracting expected repayment from expected revenue gives provider $i$'s expected contribution per delivered GPU before rent,
\begin{equation}\label{eq:margin}
 m_i= (1-\rho_i)p-(1+\eta_i)w.
\end{equation}
We assume $m_A>0$. Provider $A$ earns revenue less often and repays more per GPU when solvent. Its contribution is therefore lower in expectation ($m_A<m_B$) and conditional on solvency ($m_A/(1-\rho_A)<m_B/(1-\rho_B)$).

\subsection{Facility Leases and the Guarantee Contract}\label{sec:lease}

Nscale owes rent on contracted power capacity in Texas even when transportation delays qualify as force majeure \citep[]{IonicNscale2025Lease}. We assume that once the facility is available, a solvent provider pays rent even on units left idle by a GPU shortfall.
We assume that, absent a firm-level credit shock, each provider has sufficient liquidity to cover any rental shortfall after repaying its GPU loan, even when GPU shortages leave some of its reserved capacity idle.\footnote{For example, Nscale's credit agreement for its Ward County facility requires separate reserves for debt service and for operating expenses, which include rent. The operating expense reserve is sized to cover the highest projected operating expenses over any three consecutive months, excluding annual expenses \citep{NscaleWardCounty2026CreditAgreement}.}
A GPU shortfall can therefore reduce the provider's profit but cannot by itself trigger default.
If provider $i$ defaults, the supplier pays the full rent on a guaranteed lease ($z_i=1$). Without a guarantee ($z_i=0$), the landlord collects nothing in default. As in \citet{BruecknerRosenthal2025}, we assume the landlord cannot relet the space within the cycle. To isolate the supplier's incentive to generate GPU sales, we set the guarantee fee to zero.

Landlords compete for new leases, as in \citet{VanNieuwerburghSu2026}. We assume they are risk neutral. At signing, a landlord forgoes expected rent $L>0$ per unit from another tenant. After observing $\rho_i$ and $z_i$, the landlord quotes rent $\ell_i(z_i)$ per reserved unit. Competition equates the landlord's expected receipts per unit to $L$,
\begin{equation}\label{eq:rent}
 (1-\rho_i+\rho_i z_i)\ell_i(z_i)=L.
\end{equation}
Without a guarantee, \eqref{eq:rent} gives $\ell_i(0)=L/(1-\rho_i)$. Each provider pays only when solvent, so both pay $L$ in expectation despite $A$'s higher quote. With a guarantee, the landlord always collects and quotes $\ell_i(1)=L$. In expectation, the provider pays $(1-\rho_i)L$ and the supplier pays $\rho_i L$.

A free guarantee saves provider $i$ an expected $\rho_i L$ per reserved unit, including idle units. An expected fee of that amount per unit would offset the saving and leave orders unchanged. Because $A$ is more likely to default, it saves more than $B$. Even so, guaranteeing both leases does not put $A$ on an equal footing with $B$. Both then owe the same rent per unit when solvent. Yet loan terms do not change, so a solvent $A$ still repays more and keeps less per GPU. We assume $L<m_B$ so that $B$ orders without guarantees. Even if $L<m_A$, $A$ may stay out because $B$'s order can lower the expected fill rate.

\subsection{Payoffs and Equilibrium}\label{sec:payoffs}

The supplier chooses $z=(z_A,z_B)$ from $\mathcal Z=\{N,G_A,G_B,G_{AB}\}$. It can guarantee neither lease ($N=(0,0)$), only $A$'s ($G_A=(1,0)$), only $B$'s ($G_B=(0,1)$), or both ($G_{AB}=(1,1)$). Under $z$, provider $i$ earns $m_i$ per GPU delivered and pays $(1-\rho_i z_i)L$ per unit reserved, both in expectation. For any given order $q_j$ by its rival $j$, $i$ chooses $q_i\geq 0$ to maximize expected profit,
\begin{equation}\label{eq:buyer}
 \pi_i(q_i,q_j;z)=m_i\bar{x}_i(q_i,q_j)-(1-\rho_i z_i)Lq_i.
\end{equation}
The subscript $z$ denotes orders $q_{i,z}$, expected deliveries $\bar{x}_{i,z}$, and expected profits $\pi_{i,z}$ in the unique Nash equilibrium under $z$. We write $Q_z$ for total orders and $\bar{X}_z$ for expected sales.

The supplier receives $w$ at delivery, so a later default leaves its margin of $h$ per GPU intact. If provider $i$ defaults on a guaranteed lease, the supplier pays $Lq_{i,z}$ on the entire reservation even if it filled only part of the order. The supplier holds no equity ($\alpha_A=\alpha_B=0$) until Section~\ref{sec:equity}, where it receives a share $\alpha_i\in[0,1)$ of provider $i$'s profit. Anticipating orders, the supplier chooses $z\in\mathcal Z$ to maximize expected profit,
\begin{equation}\label{eq:supplier}
 \pi_{S,z}=h\bigl(\bar{x}_{A,z}+\bar{x}_{B,z}\bigr)-L\sum_{i\in\{A,B\}}\rho_i z_i q_{i,z}+\alpha_A\pi_{A,z}+\alpha_B\pi_{B,z}.
\end{equation}

The supplier's expected payment $\rho_i z_i L$ per reserved unit offsets the provider's rent saving. Together they pay $L$ in expectation under every policy. Since landlords and lenders break even and equity payments only redistribute profit, we sum the three firms' operating profits to obtain
\begin{equation}\label{eq:joint}
\begin{aligned}
 W_{z} &= h\bigl(\bar{x}_{A,z}+\bar{x}_{B,z}\bigr)-L\sum_{i\in\{A,B\}}\rho_i z_i q_{i,z}+\pi_{A,z}+\pi_{B,z}\\
    &= (h+m_A)\bar{x}_{A,z}+(h+m_B)\bar{x}_{B,z}-L\bigl(q_{A,z}+q_{B,z}\bigr).
\end{aligned}
\end{equation}
Guarantees thus affect supply chain profit only through reservations and deliveries.

We solve by backward induction. Given the wholesale price, allocation rule, and ownership stakes, the supplier anticipates how each policy affects orders and compares the resulting profits. Among tied policies, it guarantees the fewest leases. If $G_A$ and $G_B$ remain tied, it chooses $G_B$. Table~\ref{tab:notation} summarizes the notation. We begin with orders and deliveries under $N$, our benchmark without guarantees.

\begin{table}[!htb]
\definecolor{NotationShade}{gray}{0.93}
\setlength{\belowrulesep}{0pt}
\newcommand{\notationheading}[1]{%
  \rowcolor{NotationShade}[0pt][0pt]%
  \multicolumn{4}{@{}l@{}}{\rule{0pt}{11.5pt}\hspace{0.4em}\textit{#1}}\\
  \addlinespace[2pt]}
\TABLE{Summary of Notation\label{tab:notation}}{%
\begin{tabular}{@{}l@{\hspace{0.6em}}p{.31\linewidth}@{\hspace{1.5em}}l@{\hspace{0.6em}}p{.50\linewidth}@{}}
\toprule
\notationheading{Primitive Parameters}
$p$ & Price per unit of compute & $\rho_i$ & Cloud provider $i$'s default probability\\
$w$ & Wholesale price per GPU & $\eta_i$ & GPU financing premium\\
$c$ & Production cost per GPU & $L$ & Landlord's expected rent per unit\\
$K_L,K_H$ & Bounds on GPU supply & $\alpha_i$ & Supplier's stake in cloud provider $i$\\
\midrule
\notationheading{Decision Variables}
$z_i$ & Supplier's guarantee decision & $q_i$ & Cloud provider $i$'s order and reservation\\
\midrule
\notationheading{Derived Quantities}
$h$ & Supplier's margin per GPU & $m_i$ & Expected contribution per delivered GPU before rent\\
$Q$ & Total GPU orders & $\mathcal F(Q)$ & Expected fill rate\\
$\bar{x}_i$ & Expected deliveries to provider $i$ & $\bar{X}$ & Total expected GPU sales\\
$\ell_i(z_i)$ & Quoted rent per reserved unit & $W_z$ & Supply chain profit under $z$\\
\bottomrule
\end{tabular}}{}
\end{table}

\section{Competition for GPUs Without Guarantees}\label{sec:procurement}

A lease guarantee can increase GPU sales only if some GPUs would otherwise go unsold. Under $N$, both providers pay the same expected \textit{facility rent} $L$ per reserved unit. They divide expected sales in proportion to orders, $\bar{x}_{i,N}=(q_{i,N}/Q_N)\bar{X}_N$.

Suppose provider $i$ increases its order at the margin while its rival $j$ holds $q_j$ fixed. When $K>Q$, the increase generates a new sale. When $K<Q$, every GPU already sells. The extra reservation yields $K/Q$ GPUs at the prevailing fill rate, but increasing the order lowers the fill rate on $i$'s existing reservations. The loss offsets a fraction $q_i/Q$ of the gain, leaving $(q_j/Q)(K/Q)$ GPUs shifted from the rival. Each active provider orders until the expected contribution from its marginal reservation equals the expected rent,
\begin{equation}\label{eq:marginal-contribution}
m_i\Biggl[
\underbrace{\Pr(K>Q)\vphantom{\left[\frac{K}{Q}\right]}}_{\text{new sales}}
+\underbrace{\frac{q_j}{Q}\,\E\!\left[\frac{K}{Q}\,\mathbf{1}_{\{K<Q\}}\right]}_{\text{reallocation from }j}
\Biggr]=L.
\end{equation}

When a provider orders alone, only a new sale can justify another reservation. When both order, a rent increase can also prompt the rival to cut back.

\begin{lemma}\label{lem:baseline}
Without guarantees, there are two rent thresholds $0<\underline L_K<\bar L_K<m_A$.
\begin{enumerate}[\upshape(i)]
\item \textup{Low Rent:} If $L\le \underline L_K$, both providers order and all available GPUs sell ($Q_{N}\ge K_H$, $\bar{X}_{N}=\bar K$). Each provider orders $q_{i,N}=\frac{\bar K m_i m_A m_B}{L(m_A+m_B)^2}.$
\item \textup{Intermediate Rent:} If $\underline L_K<L<\bar L_K$, both providers order and $K_L<Q_{N}<K_H$. Provider $i$ orders $q_{i,N}=\frac{Q_{N}}{2}+\frac{(K_H-K_L)L}{1-(K_L/Q_{N})^2}\left(\frac{1}{m_j}-\frac{1}{m_i}\right), j\ne i.$
\item \textup{High Rent:} If $\bar L_K\le L<m_B$, only $B$ orders ($q_{A,N}=0$, $q_{B,N}=K_H-\frac{(K_H-K_L)L}{m_B}$).
\end{enumerate}
As $L$ rises, total orders $Q_{N}$ strictly decrease. Total expected sales $\bar{X}_{N}$, $A$'s order $q_{A,N}$, and its expected deliveries $\bar{x}_{A,N}$ are nonincreasing. Only in case (ii) can $B$'s order or expected deliveries increase. Its expected deliveries rise strictly just above $\underline L_K$.
\end{lemma}

\begin{figure}[!htb]
\FIGURE{%
\hbox to\linewidth{%
  \subfloat[GPU orders\label{paper_lease_baseline_orders_and_deliveries:a}]{%
    \includegraphics[width=.48615\linewidth]{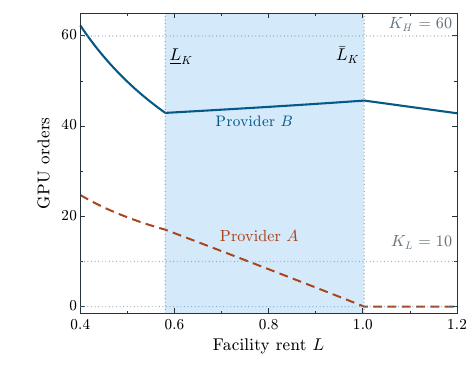}}%
  \hfil
  \subfloat[Expected GPU deliveries\label{paper_lease_baseline_orders_and_deliveries:b}]{%
    \includegraphics[width=.48615\linewidth]{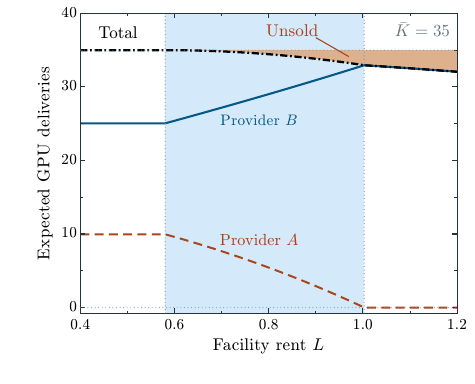}}}%
}{GPU Orders and Expected Deliveries Without Guarantees\label{fig:baseline}}{\scriptsize Unless otherwise stated, numerical plots use $p=10$, $w=5.5$, $K\sim U[10,60]$, $(\rho_A,\rho_B)=(0.30,0.10)$, $(\eta_A,\eta_B)=(0.02,0)$.}
\end{figure}

When both providers order, provider $i$ needs $L/m_i$ expected deliveries per marginal reservation to cover rent. In ample supply, either provider would gain one GPU. In a shortage, their marginal gains sum to the fill rate because their order shares sum to one. Dividing \eqref{eq:marginal-contribution} by $m_i$ and adding gives $\mathcal F(Q_N)+\Pr(K>Q_N)=L/m_A+L/m_B$. The left side falls strictly with $Q_N$ for $Q_N>K_L$, so higher rent reduces the unique $Q_N$ that solves this equation.

At low rents, all GPUs sell even when supply is at its highest ($Q_N\ge K_H$). Under this \textit{persistent scarcity}, both orders are proportional to $1/L$ (Figure~\ref{fig:baseline}(a)). With shares fixed, the expected fill rate $\bar K/Q_N$ rises in proportion to rent, giving each provider the increase in marginal deliveries it needs. Only idle capacity falls. Expected deliveries remain $\bar{x}_{i,N}=\bar K m_i/(m_A+m_B)$ (Figure~\ref{fig:baseline}(b)).

At intermediate rents, total orders continue to fall, but $B$'s share rises. Since $m_A<m_B$, the same rent increase requires a larger gain in marginal expected deliveries for $A$ than for $B$. Scarcity is now \textit{contingent} ($K_L<Q_N<K_H$). The supplier rations GPUs when supply is low and leaves some unsold when it is high. In ample supply, either provider gains one GPU at the margin. In a shortage, each gains in proportion to its rival's order share, so the smaller buyer $A$ gains more. Under uniform supply, fewer shortages reduce their weight $\E[(K/Q_N)\mathbf{1}_{\{K<Q_N\}}]$ in \eqref{eq:marginal-contribution}. At fixed shares, $A$'s advantage would shrink when it needs to grow. Thus $B$ must gain share. With a smaller share of a shrinking total, $A$ orders fewer GPUs and receives fewer in expectation.

Just above $\underline L_K$, $B$ receives more GPUs in expectation even as the supplier sells fewer (Figure~\ref{fig:baseline}(b)). A small cut in total orders from $K_H$ leaves GPUs unsold only when supply is near $K_H$, and even then very few go unsold. Expected sales therefore have zero slope at the threshold, whereas $B$'s share rises at a positive rate. The share gain initially dominates.

The increase in $B$'s expected deliveries need not reflect a larger order. A higher fill rate can more than offset a smaller order. At $B$'s original order, $A$'s cut raises the expected fill rate and makes shortages less likely. Under uniform supply, $B$ therefore expects to lose fewer deliveries on its existing reservations if it orders one more GPU. If the gain in marginal contribution exceeds the rent increase, $B$ orders more. When $m_B\ge 2m_A$, $B$'s order rises throughout this regime (proof of Lemma~\ref{lem:baseline}, Figure~\ref{fig:baseline}(a)). With the fill rate rising as well, its expected deliveries also rise throughout.

At high rents, scarcity remains contingent but only $B$ orders. Since $B$ alone orders more than $K_L$, $A$'s first reservation may go partly unfilled. Its expected contribution $m_A\mathcal F(q_{B,N})$ just covers rent at $\bar L_K<m_A$. With $A$ out, $B$ orders until $m_B\Pr(K>q_{B,N})=L$. Higher rent reduces $B$'s order and expected deliveries. The smaller order improves the fill rate $A$ could expect upon entry. To see why $A$ still stays out, compare its first reservation with $B$'s last. In ample supply, each would yield one GPU, worth more to $B$. In a shortage, $A$ could take GPUs from $B$, whereas $B$'s last reservation adds nothing. As $B$ cuts back, ample supply becomes more likely and the weight on shortages falls. Since $B$'s last reservation just covers the higher rent, $A$'s first falls short.

Under persistent scarcity ($L\le\underline L_K$), a guarantee can shift GPUs between providers but cannot increase sales. Under contingent scarcity ($L>\underline L_K$), it can do both. Suppose the supplier guarantees only $A$'s lease. For sales to rise, the extra orders from $A$ must outweigh any reduction in orders from $B$. Once $L\ge\bar L_K$, the guarantee must first induce $A$ to enter.
\section{Lease Guarantees and Competition for GPUs}\label{sec:guarantees}

An extra GPU delivered to $A$ under $G_A$ earns the supplier an additional $h$ only if the chip would otherwise have gone unsold. If $B$ would have bought it, the supplier earns the same $h$ either way. Yet if $A$ defaults, the supplier owes rent on all of $A$'s reservations, including space left idle by a GPU shortage.

By \eqref{eq:supplier}, the supplier's expected profit gain from policy $z$ relative to no guarantee is
\begin{equation}\label{eq:guarantee-profit-gain}
\pi_{S,z}-\pi_{S,N}
=\underbrace{\vphantom{\sum_{i\in\{A,B\}}}h\bigl(\bar{X}_{z}-\bar{X}_{N}\bigr)}_{\text{Margin on new sales}}
-\quad\underbrace{L\sum_{i\in\{A,B\}}\rho_i z_i q_{i,z}}_{\mathclap{\text{Expected guarantee payment}}}.
\end{equation}
The supplier earns more under $G_A$ than under $N$ precisely when the margin on new sales exceeds $\rho_A Lq_{A,G_A}$. How many additional GPUs it sells depends on $B$'s response.

\subsection{How Guarantees Reshape GPU Allocation}\label{sec:guarantee-allocation}

Suppose the supplier guarantees only provider $i$'s lease. Compare $G_i$ with $N$ at the same realization of supply. Each additional GPU that $i$ receives under $G_i$ would otherwise have gone unsold or gone to its rival $j$. Taking expectations gives
\begin{equation}\label{eq:delivery-sources}
\bar{x}_{i,G_i}-\bar{x}_{i,N}
=\underbrace{\bar{X}_{G_i}-\bar{X}_{N}}_{\text{new sales}}
+\underbrace{\bar{x}_{j,N}-\bar{x}_{j,G_i}}_{\text{GPUs shifted from provider }j}.
\end{equation}
The rival may receive fewer GPUs even when the supplier can fill every order under both policies. Because the providers order before they know how many GPUs will be available, the rival may already have cut its order in anticipation of a lower fill rate.

\begin{proposition}\label{prop:guarantee}
For $i,j\in\{A,B\}$ with $i\ne j$, the following comparisons hold.
\begin{enumerate}[\upshape(i)]
\item Total orders and expected sales satisfy $Q_{G_{AB}}\ge Q_{G_i}\ge Q_{N}$ and $\bar{X}_{G_{AB}}\ge \bar{X}_{G_i}\ge \bar{X}_{N}$.
\item Suppose both providers order under $G_i$. For every realization of supply, more than half of the additional GPUs that $i$ receives under $G_i$ would have gone to $j$ under $N$. In expectation, $\bar{x}_{j,N}-\bar{x}_{j,G_i}>\bar{X}_{G_i}-\bar{X}_{N}$.
\end{enumerate}
\end{proposition}

A guarantee lowers provider $i$'s expected rent per reservation from $L$ to $(1-\rho_i)L$. If the rival cut its order by exactly as much as $i$ increased its own, total orders and the expected fill rate would be unchanged. Yet adding back one reservation would lower the fill rate on fewer of the rival's existing reservations. Since the rival still pays the same rent, that reservation would now be profitable. Any cut by the rival therefore falls short of the guaranteed provider's increase. Total orders rise strictly whenever $i$ orders under $G_i$. Extending coverage to provider $j$ also raises total orders if $j$ orders under $G_{AB}$ and leaves them unchanged otherwise. Under $G_i$, expected sales rise precisely when the guaranteed provider orders and some GPUs could go unsold under $N$ ($Q_N<K_H$).

To see why more than half of the guaranteed provider's gain comes from its rival, suppose both providers order under $G_i$. An extra reservation yields the rival an expected $\mathcal F(Q)$ GPUs but lowers the expected fill rate on each of its existing reservations. Consider a small increase in total orders $Q$ while $K_L<Q<K_H$. If the loss per existing reservation stayed fixed, the rival could restore the return on its last reservation by cutting its order by exactly the increase in $Q$. Under uniform supply, however, the fill rate falls faster as $Q$ rises, so the loss on each remaining reservation rises as well. To cover the same rent on its last reservation, the rival must cut its order by more than the increase in total orders.

Now fix supply at $K$. While $Q<K$, each extra unit of total orders adds one sale, but the rival gives up more than one GPU. When $Q\ge K$, sales are fixed at $K$ and the rival's share falls. Even if the guarantee turns ample supply into a shortage, the rival loses more GPUs than the supplier gains in new sales. Thus more than half of the guaranteed provider's additional GPUs come from its rival for every realization of supply (Proposition~\ref{prop:guarantee}(ii)).

\subsection{The Supplier's Optimal Guarantee Policy}\label{sec:guarantee-policy}

The supplier chooses how many leases to guarantee and, if it guarantees only one, which provider to back. To isolate the role of the supplier's margin per GPU, $h=w-c$, we vary production cost $c$ while holding the wholesale price $w$ and all other primitives fixed.\footnote{\citet[]{Nvidia2025Form10Q} reports that its product and solution prices generally remain stable despite short-term fluctuations in its costs.} At a fixed $w$, a change in $c$ leaves orders, deliveries, and the expected guarantee payment under each policy unchanged. A one-dollar increase in $h$ therefore raises the supplier's gain over $N$ by one dollar per new GPU sale.

\begin{proposition}\label{prop:policy}
If $L\le\underline L_K$, the supplier chooses $N$. If $L>\underline L_K$, there exist a rent cutoff $\hat L$ and cutoffs $h_0(L)\le h_{AB}(L)$ and $\hat h(L)$ for the margin per GPU such that
\begin{enumerate}[\upshape(i)]
\item \textup{Low Margin:} If $h\le h_0(L)$, the supplier chooses $N$.
\item \textup{Intermediate Margin:} If $h_0(L)<h\le h_{AB}(L)$, the supplier guarantees one lease. For $L\le\hat L$, it chooses $G_A$ if $h>\hat h(L)$ and $G_B$ otherwise. For $L>\hat L$, it chooses $G_A$ if $h<\hat h(L)$ and $G_B$ otherwise.
\item \textup{High Margin:} If $h>h_{AB}(L)$, the supplier chooses $G_{AB}$.
\end{enumerate}
\end{proposition}

\begin{figure}[!htb]
\FIGURE{%
\hbox to\linewidth{%
  \subfloat[Optimal guarantee policy\label{paper_lease_guarantee_choice_and_deliveries:a}]{%
    \includegraphics[width=.48615\linewidth]{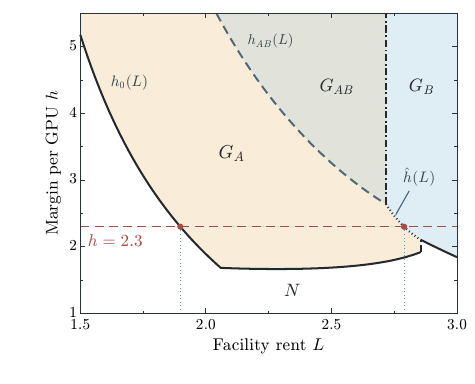}}%
  \hfil
  \subfloat[Expected GPU deliveries at $h=2.3$\label{paper_lease_guarantee_choice_and_deliveries:b}]{%
    \includegraphics[width=.48615\linewidth]{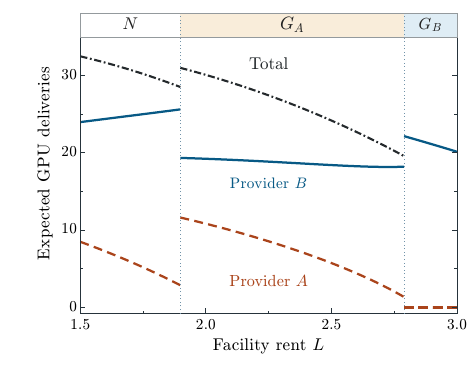}}}%
}{Guarantee Choice and GPU Deliveries as Rent Rises\label{fig:policy-maps}}{\scriptsize
The upper dash-dotted vertical boundary marks the rent at which $A$ stops ordering when both leases are guaranteed. Beyond this boundary, $G_{AB}$ and $G_B$ coincide.
Here $\rho_A=0.20$, with other parameters as in Figure~\ref{fig:baseline}.}
\end{figure}

Proposition~\ref{prop:policy} and Figure~\ref{fig:policy-maps}(a) show how facility rent and the supplier's margin per GPU determine its optimal guarantee policy. Under persistent scarcity every GPU already sells, so the supplier chooses $N$. Under contingent scarcity, divide each policy's expected guarantee payment by the number of new sales it generates, omitting policies that add no sales. The lowest such cost per new sale is $h_0(L)$. Until $h$ exceeds it, the supplier again chooses $N$.

Guaranteeing both leases maximizes expected sales by Proposition~\ref{prop:guarantee}(i). When $G_{AB}$ sells strictly more GPUs than either single guarantee, a higher $h$ makes covering both leases more attractive. But a second guarantee need not add any sales. To the right of the dash-dotted boundary in Figure~\ref{fig:policy-maps}(a), $A$ orders nothing even when both leases are guaranteed. Dropping $A$'s guarantee leaves sales and payments unchanged, so the tie-breaking rule favors $G_B$ over $G_{AB}$.

When the supplier guarantees one lease, it costs more per reservation to cover the riskier provider $A$. Yet backing $A$ can generate more sales or leave the supplier with fewer reservations to cover. By \eqref{eq:guarantee-profit-gain},
\[
 \pi_{S,G_A}-\pi_{S,G_B}
 =h(\bar{X}_{G_A}-\bar{X}_{G_B})+L(\rho_Bq_{B,G_B}-\rho_Aq_{A,G_A}).
\]

At lower rents ($L\le\hat L$), $G_A$ sells at least as many GPUs as $G_B$. Recall from Section~\ref{sec:procurement} that a provider needs $L/m_i$ expected deliveries on its last reservation to cover rent without a guarantee. A guarantee reduces that requirement by $\rho_i L/m_i$. The reduction is larger for $A$ because it saves more rent per reservation and earns less per GPU. When both providers order under both policies, the sum of their required deliveries falls more under $G_A$. Since the sum of the two providers' marginal expected deliveries decreases as total orders rise, $G_A$ induces more orders. When $G_A$ generates more sales, the supplier prefers it to $G_B$ if $h>\hat h(L)$.

At higher rents ($L>\hat L$), $G_B$ sells more GPUs. What limits $A$'s order is the rent it still has to cover. Despite its larger rent saving, $A$ needs more deliveries per guaranteed reservation than $B$ does, since $(1-\rho_A)L/m_A>(1-\rho_B)L/m_B$. At these rents, $B$ alone under $G_B$ orders more than the total under $G_A$. But $A$ may reserve so little capacity that its lease costs less to guarantee despite its higher default probability. The supplier chooses $G_A$ over $G_B$ when this saving exceeds the margin on the sales it gives up ($h<\hat h(L)$).

Figure~\ref{fig:policy-maps}(b) traces deliveries as rent rises along the horizontal line in panel~(a). When the supplier switches from $N$ to $G_A$, $A$'s deliveries jump by more than total sales do because $B$ loses GPUs. When the supplier later switches to $G_B$, $A$ stops ordering and $B$ buys every GPU the supplier sells.

\subsection{How Credit Conditions Affect the Value of a Guarantee}\label{sec:credit}

A smaller reservation can make $A$'s lease less costly to guarantee. But if $A$ reserves too little capacity, the guarantee may generate few new sales. To isolate these effects, we compare $G_A$ with $N$ at each level of $A$'s default probability $\rho_A$ or financing premium $\eta_A$, varying one at a time.

An increase in either $\rho_A$ or $\eta_A$ reduces $A$'s expected contribution per GPU, $m_A=(1-\rho_A)p-(1+\eta_A)w$. A higher financing premium raises expected loan repayment but leaves the lease terms unchanged. A higher default probability reduces expected revenue. Competitive lenders then require a larger payment when $A$ is solvent, keeping expected repayment at $(1+\eta_A)w$ per GPU. Higher default risk also raises both $A$'s rent saving and the supplier's expected payment per guaranteed reservation ($\rho_A L$).

If $A$ stays out, $B$ pays the same rent and orders $K_H-(K_H-K_L)L/m_B$ GPUs under either policy. Thus $A$ faces the same expected fill rate on its first reservation. Under $N$, $A$ enters if and only if its expected contribution per delivered GPU exceeds the rent divided by that fill rate,
\[
 \underline m=
 \frac{L}{\mathcal F\!\left(K_H-(K_H-K_L)L/m_B\right)}.
\]
Under $G_A$, the rent falls to $(1-\rho_A)L$ and the entry threshold falls to $(1-\rho_A)\underline m$. The guarantee therefore induces $A$ to enter precisely when $(1-\rho_A)\underline m<m_A\le\underline m$.

\begin{proposition}\label{prop:financing-premia}
Suppose $B$ orders under $G_A$ and $Q_N<K_H$. As either $\rho_A$ or $\eta_A$ increases, expected GPU sales weakly decrease under both $N$ and $G_A$. New sales ($\bar{X}_{G_A}-\bar{X}_N$) and deliveries shifted from $B$ ($\bar{x}_{B,N}-\bar{x}_{B,G_A}$) both increase strictly while $A$ orders under $N$ ($m_A>\underline m$) and weakly decrease once it stops ($m_A\le\underline m$).
\end{proposition}

While $A$ orders under $N$, a deterioration in its credit raises the number of expected deliveries it needs to cover rent on the last reservation. That requirement rises faster under $N$ than under $G_A$. A higher financing premium reduces contribution per GPU by the same amount under both policies, but $A$ has more rent to cover under $N$. A higher default probability also widens the rent saving under $G_A$.

\begin{figure}[!htb]
\centering
\FIGURE{%
\hbox to\linewidth{%
  \subfloat[Expected GPU sales\label{fig:credit-levels}]{%
    \includegraphics[width=.32308\linewidth]{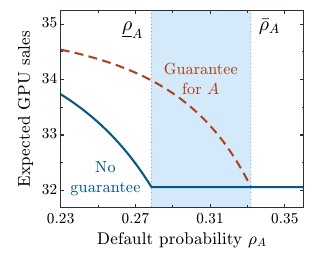}}%
  \hfil
  \subfloat[Expected GPU deliveries to $B$\label{fig:credit-deliveries}]{%
    \includegraphics[width=.32308\linewidth]{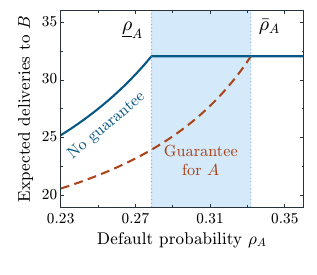}}%
  \hfil
  \subfloat[Margin and guarantee payment\label{fig:credit-payout}]{%
    \includegraphics[width=.32308\linewidth]{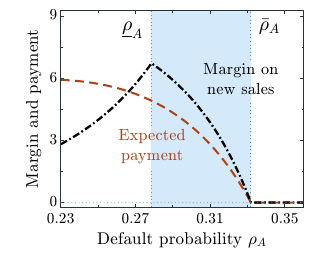}}}%
}{How Credit Risk Shapes GPU Sales and Allocation Under a Lease Guarantee\label{fig:credit-allocation}}{\scriptsize We vary $\rho_A$ at $L=1.2$ and $h=3.5$. Provider $A$ stops ordering at $\rho_A=\underline{\rho}_A$
under $N$ and at $\rho_A=\bar{\rho}_A$ under $G_A$.
The shaded region indicates where the guarantee induces $A$ to enter. }
\end{figure}

Panels (a) and (b) of Figure~\ref{fig:credit-allocation} show how the gaps in sales and in $B$'s deliveries widen as default risk rises. When some GPUs can go unsold under both policies, the faster rise in $A$'s required deliveries leads to a larger cut in total orders under $N$. Since orders are lower to begin with under $N$, each unit cut is also more likely to cost the supplier a sale. The fall in total orders also lets $B$ expand its own order. Under $N$, $B$ expands more and enjoys a higher fill rate on its entire order. Thus expected sales fall faster and $B$'s deliveries rise faster under $N$. Both comparisons continue to hold if every GPU sells under $G_A$, in which case sales there stay fixed.

Once $A$ stops ordering under $N$, further deterioration leaves $B$'s order and the supplier's sales under $N$ unchanged. Only the outcome under $G_A$ can still change. Each GPU that $A$ gives up goes to $B$ or remains unsold. Both gaps are therefore largest at $A$'s exit under $N$ ($m_A=\underline m$), whenever that threshold is reached. In the shaded region of Figure~\ref{fig:credit-allocation}, $A$ orders only with a guarantee. Both gaps vanish when it stops ordering even with one. The guarantee thus has its greatest effect on $A$'s GPU deliveries when $A$ is just unable to procure GPUs on its own.

The supplier's expected payment under $G_A$ is the product of the cost per reservation, $\rho_A L$, and the number of reservations, $q_{A,G_A}$. While $A$ still orders under $N$, a higher financing premium reduces the number covered without changing the cost per reservation. Since the guarantee also generates more new sales, the supplier's profit gain relative to $N$ rises strictly. A higher default probability raises the cost per reservation, but $A$ may cut its order so much that the supplier's total expected payment falls.

As default risk rises, $G_A$ becomes more attractive relative to $N$ precisely when the change in the margin on new sales exceeds the change in the expected payment. Figure~\ref{fig:credit-allocation}(c) illustrates a case in which the expected payment falls. The guarantee becomes profitable relative to $N$ when the margin on new sales overtakes the expected payment. This happens before that margin peaks at $A$'s exit under $N$ ($\rho_A=\underline{\rho}_A$).

Earning more under $G_A$ than under $N$ does not settle which leases to guarantee. For the supplier to cover $A$'s lease, $A$ must be willing to order and the supplier must gain from covering $A$ given its decision about $B$. Corollary~\ref{cor:credit-limits} gives a necessary condition for each.

\begin{corollary}\label{cor:credit-limits}
The supplier guarantees $A$'s lease only if $\eta_A<(1-\rho_A)(p-\underline m)/w-1$ and $\rho_A<h/m_B$. Selecting $G_A$ when both providers order requires the tighter bound $\rho_A<h/(2m_B)$.
\end{corollary}

The bound on $\eta_A$ is the entry condition under $G_A$ expressed in terms of the financing premium. Entry is easiest under $G_A$ because $A$ gets the rent reduction while $B$ pays the full rent. Guaranteeing $B$ as well raises $B$'s order when it buys alone and lowers the fill rate facing $A$ upon entry.

To see what limits the default risk the supplier will bear, hold $B$'s coverage fixed and consider adding a guarantee for $A$. Before the addition, $B$'s last reservation just covers its expected rent of at most $L$. That reservation earns $m_B$ whenever it generates a new sale and can also secure GPUs from $A$ in a shortage. The probability of a new sale can therefore be at most $L/m_B$. Further reservations are even less likely to add sales. Thus each new sale requires at least $m_B$ in extra rent on average.

Over the range in which orders can add sales, $B$'s order cannot rise as total orders increase. Each unit added to total orders therefore requires at least one more reservation by $A$. Even if $B$ is covered, replacing a reservation by $B$ with one by $A$ raises the expected payment because $\rho_A>\rho_B$. The supplier therefore incurs at least $\rho_A m_B$ in additional expected payments per new sale. To cover that cost, $h$ must exceed $\rho_A m_B$.

If both providers order under $G_A$, $B$ cuts its order by more than the increase in total orders while additional sales are possible (Section~\ref{sec:guarantee-allocation}). To replace $B$'s cut and add one unit to total orders, $A$ must reserve more than two units. The expected payment per new sale then exceeds $2\rho_A m_B$, so covering $A$ requires $\rho_A<h/(2m_B)$. The supplier bears credit risk on every guaranteed reservation but earns additional margin only on new sales. Competition for scarce GPUs widens the gap between guaranteed reservations and new sales.

\subsection{When Supplier and Supply Chain Interests Diverge}\label{sec:guarantee-surplus}

Shifting a GPU from $B$ to $A$ leaves the supplier's margin per GPU unchanged but costs the supply chain $m_B-m_A$ in expected contribution. A guarantee also changes who pays rent. The supplier's expected payment exactly offsets the provider's rent saving. Together the three firms still pay $L$ per reservation, including those left idle.

To compare a policy $z$ with $N$, first value each new sale at $h+m_A$, as if every new GPU went to $A$. Add $m_B-m_A$ for each additional GPU that goes to $B$ and subtract the same amount for each GPU that $B$ loses. After deducting the rent on additional reservations, we obtain from \eqref{eq:joint}
\begin{equation}\label{eq:joint-policy-comparison}
W_{z}-W_{N}
=\underbrace{(h+m_A)(\bar{X}_{z}-\bar{X}_{N})}_{\text{Value of new sales}}
\enspace+\underbrace{(m_B-m_A)(\bar{x}_{B,z}-\bar{x}_{B,N})}_{\text{Adjustment for deliveries to }B}
-\enspace\underbrace{L(Q_{z}-Q_{N})}_{\mathclap{\text{Additional facility cost}}}.
\end{equation}
The same decomposition applies to any two policies $z$ and $k$ by replacing $N$ with $k$.

\textit{The Supplier's Choice.} The supplier offers a guarantee only when the margin on new sales exceeds its expected payment. Whether the three firms together earn more depends on what happens to $B$'s deliveries.

\begin{proposition}\label{cor:private-guarantee}
Suppose the supplier selects a guarantee policy $z\in\{G_A,G_B,G_{AB}\}$.
\begin{enumerate}[\upshape(i)]
\item If $\bar{x}_{B,z}\ge \bar{x}_{B,N}$, then $W_{z}>W_{N}$.
\item If $\bar{x}_{B,z}<\bar{x}_{B,N}$, then \(z\in\{G_A,G_{AB}\}\), and there exists a threshold $\tilde h_{z}$ such that $W_{z}<W_{N}$ if and only if $h<\tilde h_{z}$.
In particular, if $z=G_A$ and both providers order, then $h\le 2(m_B-m_A)$ is sufficient for $W_{G_A}<W_N$.
\end{enumerate}
\end{proposition}

A guarantee chosen by the supplier must increase expected sales. If $B$ receives at least as many GPUs as under $N$, any loss of deliveries by $A$ is therefore smaller than $B$'s gain. The proof of Proposition~\ref{cor:private-guarantee} shows that each provider's profit after rent equals $m_i\bar{x}_{i,z}^2$ times a factor that is common to both providers and does not fall as total orders rise. Since $B$ starts with more deliveries and earns more per GPU, its profit gain covers any loss to $A$. The supplier earns strictly more, so supply chain profit rises.

If $B$ loses GPUs, the supplier can gain while the supply chain loses. By \eqref{eq:joint-policy-comparison}, this happens precisely when the additional rent and the contribution lost on GPUs shifted to $A$ exceed the value of new sales ($h<\tilde h_z$). For example, suppose the supplier chooses $G_A$ and both providers order. Each new sale contributes $h+m_A$. The argument behind Corollary~\ref{cor:credit-limits} shows that the chain pays at least $m_B$ in additional rent per new sale (see the inequality immediately preceding \eqref{eq:joint-displacement-bound}). This leaves at most $h-(m_B-m_A)$. For every new sale, more than one other GPU shifts from $B$ to $A$ by Proposition~\ref{prop:guarantee}(ii), so the loss in contribution exceeds $m_B-m_A$ per new sale. Thus supply chain profit falls whenever $h\le 2(m_B-m_A)$.

In the baseline, the supplier's chosen guarantee can reduce supply chain profit only if $B$ receives fewer GPUs in expectation than under $N$ (Proposition~\ref{cor:private-guarantee}(i)). Appendix~\ref{sec:demand-risk} shows why this condition need not hold when customers can divide their work between providers. If the supplier guarantees only $A$'s lease, $B$ may order more GPUs to protect its share of that work. Both providers can then buy more GPUs and sell more compute in expectation than under $N$, yet the extra rent and financing costs can outweigh the gains from those sales.

\textit{The Supply Chain's Preferred Policy.} The supplier may also decline a guarantee that would raise supply chain profit. Even when every GPU already sells, a guarantee can shift deliveries to the provider that earns more per GPU. We now maximize $W_z$ over $z\in\mathcal Z$, applying the tie-breaking rule in Section~\ref{sec:payoffs} to supply chain profit.

\begin{lemma}\label{prop:surplus}
The policy that maximizes supply chain profit depends on whether some GPUs could go unsold under $N$.
\begin{enumerate}[\upshape(i)]
\item \textup{Persistent Scarcity:} If $L\le\underline L_K$, the chain selects $G_B$ when $m_B>2m_A$ and $N$ otherwise.
\item \textup{Contingent Scarcity:} If $L>\underline L_K$, the policies occur in the order $N$, $G_B$, $G_A$, $G_{AB}$ as $h$ rises, with some intervals possibly empty. The chain selects $G_A$ only if $\bar{X}_{G_A}>\bar{X}_{G_B}$.
\end{enumerate}
\end{lemma}

Under persistent scarcity, the supplier declines all guarantees because every GPU sells. For the chain, adding a guarantee for $A$ would increase total rent and shift deliveries toward the provider with the lower contribution. Guaranteeing $B$ instead shifts GPUs toward the provider with the higher contribution, but $B$ expands its order by more than $A$ cuts its own. The chain must pay for additional capacity even though sales stay fixed.

To find the cost of that shift, consider $A$'s last reservation. Under both $N$ and $G_B$, $A$ pays $L$ and can gain GPUs only at $B$'s expense. Proportional allocation gives $A$ an additional $\bar{x}_{B,z}/Q_z$ expected deliveries at the margin. Thus $m_A\bar{x}_{B,z}/Q_z=L$, or $LQ_z=m_A\bar{x}_{B,z}$. Each GPU shifted to $B$ therefore costs the chain $m_A$ in extra rent on top of the $m_A$ in contribution that $A$ gives up. The shift pays precisely when $m_B>2m_A$.

Under contingent scarcity, a higher $h$ favors policies that sell more GPUs, since changing production cost leaves orders and rent payments fixed under each policy. The supplier can prefer $G_A$ to $G_B$ even when $G_A$ sells fewer GPUs if $A$'s lease costs less to guarantee. For the chain, only the number of reservations affects total rent. At equal sales, $G_B$ requires no more reservations and delivers at least as many GPUs to $B$, so the chain selects $G_B$ over $G_A$ even in a tie.

If $G_A$ sells fewer GPUs than $G_B$, it does save the chain rent. At $h\le m_B-m_A$, however, a new sale under $G_A$ relative to $N$ is worth at most $m_B$. The additional rent per new sale is at least that large, and $B$ receives no more GPUs than under $N$. Hence $W_{G_A}\le W_N$. For $h>m_B-m_A$, $G_B$ yields more supply chain profit than $G_A$. Only $B$ orders under $G_B$ in this case, so it buys all the additional GPUs sold as well as those that went to $A$ under $G_A$. As the proof of Lemma~\ref{prop:surplus} shows, the combined gain already exceeds the extra rent at $h=m_B-m_A$ and grows with $h$. Thus the chain chooses $G_A$ only when it sells strictly more GPUs than $G_B$.

\section{Lease Guarantees Versus GPU Discounts}\label{sec:discounts}

Section~\ref{sec:guarantees} shows that the supplier can profitably expand GPU sales by guaranteeing a provider's rent. A GPU discount might seem more attractive. 
It reduces purchasing costs and, when the financing premium is positive, financing costs as well,
and the supplier can choose how much to offer each provider. Moreover, the supplier gives up revenue only on GPUs it delivers. Why, then, would it guarantee rent on space that might stand empty?

A guarantee lowers the provider's expected rent on each reservation, whereas a discount raises its return on each delivery. In our model, either provider can lease without a guarantee at the risk-adjusted rent in Section~\ref{sec:lease}, so the supplier is free to decide whether to offer one.\footnote{Nscale's Texas lease required a guarantee from its GPU supplier \citep{IonicNscale2025Lease}. Nscale reports that NVIDIA had no contractual obligation to offer it preferential GPU prices \citep{Nscale2026AmendedS1}.} We first compare a lease guarantee with a GPU discount that induces the same orders from both providers. Total sales and their allocation are then the same, so any difference in the supplier's profit comes entirely from the cost of support. We then let the supplier optimize each instrument.

\subsection{The Cost of Inducing the Same Orders}\label{sec:matched-orders}

Suppose the supplier offers no guarantees. Before orders are placed, it sets a discount $s_i\in[0,w]$ for each provider $i$. The provider pays its own rent and borrows $w-s_i$ for each GPU delivered. Each dollar off the price saves a dollar in principal and $\eta_i$ dollars in financing costs. Thus $i$ chooses $q_i$ to maximize
\begin{equation}\label{eq:discount-objective}
 [m_i+(1+\eta_i)s_i]\bar{x}_i(q_i,q_j)-Lq_i.
\end{equation}
The subscript $s$ denotes equilibrium orders, deliveries, and profits under the discount pair $s=(s_A,s_B)$.

Recall the order condition in Section~\ref{sec:procurement}. To cover its expected rent, provider $i$'s last reservation must add $(1-\rho_i)L/m_i$ expected deliveries under $G_i$ and $L/[m_i+(1+\eta_i)s_i]$ under a discount. Equating these requirements gives the matching discount policy $M_i$,
\begin{equation}\label{eq:matching-discount}
 s_i^0=\frac{\rho_i m_i}{(1-\rho_i)(1+\eta_i)},\qquad s_j^0=0\quad (j\ne i).
\end{equation}
For this comparison we assume $s_i^0\le w$. Replacing $G_i$ with $M_i$ multiplies $i$'s objective by $1/(1-\rho_i)$, so $i$ chooses the same order for any given order by its rival $j$. The rival's objective is unchanged. Thus both orders coincide across policies, as do deliveries in every supply state. In particular, $q_{i,M_i}=q_{i,G_i}$ and $\bar{x}_{i,M_i}=\bar{x}_{i,G_i}$. The supplier's expected cost is $\rho_i Lq_{i,G_i}$ under the guarantee and $s_i^0\bar{x}_{i,G_i}$ under the discount.

\begin{lemma}\label{lem:matched-orders}
There exists a threshold $\bar{\eta}_i$ for the financing premium such that the supplier earns more under $G_i$ than under $M_i$ if and only if $\eta_i<\bar{\eta}_i$. The matching discount yields at least as much supply chain profit as the guarantee ($W_{M_i}\geq W_{G_i}$), and strictly more if and only if $\eta_i>0$ and $q_{i,G_i}>0$.
\end{lemma}

Suppose provider $i$ orders under $G_i$. The guarantee saves it an expected $\rho_i L$ in rent on its last reservation. The matching discount must generate the same saving on the additional deliveries from that reservation. Yet the supplier discounts every GPU the provider buys. With the rival's order fixed, a larger order by $i$ lowers the expected fill rate on its existing reservations. The last reservation therefore adds fewer expected deliveries than the average reservation. If $\eta_i=0$, the price cut alone must save the provider the full $\rho_i L$ at the margin. Applied to all deliveries, it therefore costs the supplier more than $\rho_i L$ per reservation on average.

As provider $i$'s financing premium $\eta_i$ rises, the guarantee still costs the supplier $\rho_i L$ per reservation, but the matching discount costs less. Two effects work in the same direction. First, each dollar off the price saves the provider $1+\eta_i$ dollars. The supplier can therefore deliver the same $\rho_i L$ saving on the last reservation by giving up only $\rho_i L/(1+\eta_i)$ there. Second, while $i$ continues to order, a higher premium reduces total orders and eases rationing. Under uniform supply, the additional expected deliveries from the last reservation become a larger fraction of average deliveries per reservation. The supplier then spends less on the average reservation for the same saving on the last one (see \eqref{eq:matched-cost-ratio} in Appendix~\ref{app:proofs}). If $\bar{\eta}_i$ lies in the admissible range, the two instruments cost the supplier the same at that premium. Above that threshold the discount costs less if the provider orders. If it stays out, both costs are zero.

At matched orders, compute revenue, production costs, and total rent are unchanged. The price cut and the lease guarantee transfer profit between the supplier and provider $i$. Only the discount reduces the provider's borrowing, raising supply chain profit by the financing costs saved, $W_{M_i}-W_{G_i}=\eta_i s_i^0\bar{x}_{i,G_i}$. When $0<\eta_i<\bar{\eta}_i$, the supplier earns less under the discount and its recipient's rival earns the same. The recipient therefore gains more than the three firms save on financing. The supplier then prefers the guarantee although the supply chain earns more under the discount.

\subsection{When the Supplier Prefers Guarantees}\label{sec:instrument-choice}

Lemma~\ref{lem:matched-orders} holds both orders fixed. The supplier can instead adjust both discounts to change how many GPUs it sells and who buys them. A guarantee is less flexible. It covers the full rent on a lease, so the supplier chooses only which leases to cover. We compare the optimal guarantee policy in Proposition~\ref{prop:policy} with the optimal discount pair without guarantees. For any $s\in[0,w]^2$, the supplier earns additional margin only on new sales but discounts every GPU sold to each recipient. Relative to $N$, it gains
\begin{equation}\label{eq:discount-profit-gain}
 \pi_{S,s}-\pi_{S,N}=h(\bar{X}_s-\bar{X}_N)-s_A \bar{x}_{A,s}-s_B \bar{x}_{B,s}.
\end{equation}

When the supplier offers a single discount, it chooses $A$ at lower rents. Fewer existing purchases receive the price cut, and $A$ saves more on financing per dollar of discount. Even if $A$ has just stopped ordering at the posted price, inducing entry can cost less than discounting all of $B$'s purchases. At higher rents, entry requires a larger discount and $B$ buys fewer GPUs at the posted price, making $B$ cheaper to support. High margins can justify discounts to both providers (Lemma~\ref{lem:discount-adoption} in Appendix~\ref{ec:discount-entry}).

We vary the supplier's margin per GPU, $h=w-c$, through production cost $c$, holding $w$ and all other primitives fixed. When some GPUs can go unsold without support ($L>\underline L_K$), the break-even margins $h_0(L)$ in \eqref{eq:adoption-threshold} and $h_D(L)$ measure how cheaply the supplier can generate additional sales through guarantees and discounts, respectively. Let $s^*(h,L)$ denote an optimal discount pair, with ties broken in favor of supporting the fewest providers. We write $s^*$ when the arguments are clear. If both instruments earn the same profit above $N$, the supplier chooses discounts.

\par\penalty0
\begin{proposition}\label{prop:discount}
The supplier chooses among no support, lease guarantees, and GPU discounts as follows.
\begin{enumerate}[\upshape(i)]
\item The supplier offers no support if and only if $L\le\underline L_K$, or $L>\underline L_K$ and $h\le\min\{h_0(L),h_D(L)\}$.
\item For each guarantee policy $z\in\{G_A,G_B,G_{AB}\}$, there exist thresholds $\underline h_z(L)\le\overline h_z(L)$ for the margin per GPU. Conditional on offering support, the supplier guarantees rent if $\underline h_z(L)<h<\overline h_z(L)$ for at least one such $z$ and offers GPU discounts otherwise.
\end{enumerate}
For each $i\in\{A,B\}$, the supplier's maximum profit under GPU discounts is nonincreasing in the financing premium $\eta_i$.
\end{proposition}

\begin{figure}[!htb]
\centering
\FIGURE{%
\hbox to\linewidth{%
 \subfloat[Choice of instrument]{\includegraphics[width=.48615\linewidth]{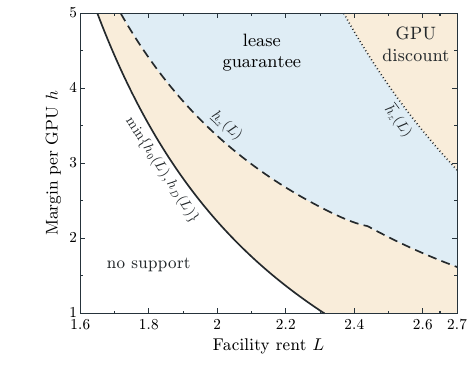}}%
 \hfil
 \subfloat[Supplier profit difference at $L=2.7$]{\includegraphics[width=.48615\linewidth]{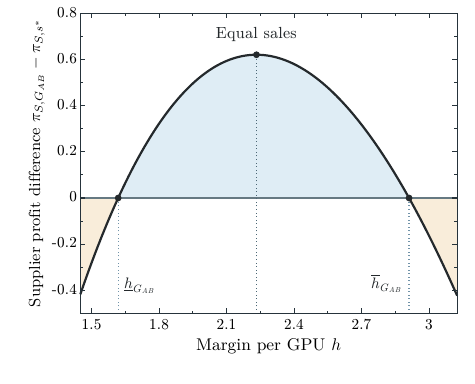}}%
}}{Lease Guarantees and GPU Discounts\label{fig:guarantees-vs-discounts}}{\scriptsize %
Parameters are as in Figure~\ref{fig:baseline} except $p=9.6$ and $\rho_A=0.125$.}
\end{figure}

When all GPUs sell under $N$ ($L\le\underline L_K$), neither instrument can increase sales. At higher rents, read Figure~\ref{fig:guarantees-vs-discounts}(a) upward at a fixed rent. Support begins above the lower break-even margin. Shading identifies the preferred instrument. Where guarantees win, Proposition~\ref{prop:policy} specifies which leases the supplier covers. At low margins per GPU, a smaller expenditure on discounts can justify selling fewer GPUs. At high margins per GPU, the additional sales induced by deeper discounts can justify their higher cost. To see how these considerations determine the supplier's choice, fix a guarantee policy $z$ and a discount pair. With $w$ fixed, changing $h$ leaves sales and support costs unchanged under each policy. A higher margin favors whichever policy sells more GPUs. At equal sales, only support costs matter.

To beat the optimal discounts, $z$ must beat every pair. Pairs that sell fewer GPUs than $z$ impose lower bounds on $h$, and those that sell more impose upper bounds. Together they give the interval in Proposition~\ref{prop:discount}(ii). Suppose $z$ wins at some margin. Below $\underline h_z(L)$ the optimal discounts sell fewer GPUs but save more on support than they forgo in margin. Above $\overline h_z(L)$ discounts sell more GPUs, and the extra margin exceeds the additional discount expenditure. %
Within this interval, the supplier's profit advantage under $z$ is concave in the margin per GPU. When this advantage narrows as the margin rises, optimal discounts generate more sales. The supplier still earns more under $z$ because the savings on support exceed the margin on the additional sales that discounts would generate.

Figure~\ref{fig:guarantees-vs-discounts}(b) shows the profit difference $\pi_{S,G_{AB}}-\pi_{S,s^*}$ at $L=2.7$. At the peak, expected sales coincide, so the profit difference measures the saving on support from guaranteeing both leases. Matching total sales gives the supplier more freedom than matching both orders as in Section~\ref{sec:matched-orders}. Here the supplier reduces discount expenditure by inducing $A$ to buy more GPUs and $B$ fewer than under $G_{AB}$. This adjustment recovers only part of the guarantee's cost advantage because a deeper discount for $A$ applies to all its purchases. Between the peak and the right-hand crossing, the supplier earns more by guaranteeing both leases despite selling fewer GPUs. The saving still exceeds the margin on the extra sales discounts would generate. At the crossing the two amounts are equal, and the supplier switches to discounts.

A higher financing premium $\eta_i$ never raises the supplier's maximum profit under discounts (Proposition~\ref{prop:discount}), even though it lowers the matching discount in \eqref{eq:matching-discount}. The matching discount only has to reproduce provider $i$'s order under $G_i$, which itself shrinks while $i$ remains active. With the rival's discount $s_j$ fixed, preserving a given positive order by $i$ at a positive net price would instead require a larger discount. Even after adjusting both discounts, the supplier earns strictly less if $i$ receives a discount at the higher premium, and no more otherwise. Under guarantees, the supplier may also lose sales as the provider cuts its order. If the supplier guarantees $i$'s lease, the smaller order lowers its expected payment. If it guarantees the rival's lease, its expected payment on that lease rises whenever the rival orders more. Whether a higher premium favors guarantees or discounts therefore depends on the sales lost, how orders shift, and which leases the supplier covers.

\section{How Equity Stakes Shape the Supplier's Guarantee Policy}\label{sec:equity}

A GPU supplier may hold equity in several cloud providers competing for its chips. NVIDIA, for example, has invested in both CoreWeave and Nscale \citep{NvidiaCoreWeave2026,Nscale2026SeriesC}. Suppose the supplier holds a stake in just one of two providers. Guaranteeing the other provider's lease can generate new sales but also divert chips from the provider it partly owns. Diverting chips leaves the supplier's margin per GPU unchanged but reduces its equity income. When would the supplier withdraw the rival's guarantee even if it meant selling fewer GPUs? How would equal stakes in both providers change that choice?

We return to the four guarantee policies of Section~\ref{sec:guarantees}. The supplier holds a predetermined nonvoting stake $\alpha_i\in[0,1)$ in provider $i$. Even if $\alpha_i>1/2$, the other shareholders control the order. They maximize a positive fraction $1-\alpha_i$ of the provider's profit, so their preferred order under each policy is independent of the stake. The supplier's operating profit under $k\in\mathcal Z$ equals its margin per GPU times expected sales less expected guarantee payments, $\pi_{S0,k}=h\bar{X}_k-L\sum_{i\in\{A,B\}}\rho_i k_i q_{i,k}$. Equity affects orders and supply chain profit only through the policy $k=z(\alpha_A,\alpha_B)$ the supplier chooses before landlords quote rents.

\subsection{A Stake in One Provider}\label{sec:equity-allocation}

Suppose the supplier holds a stake only in provider $i$. Its total profit is $\pi_{S,k}=\pi_{S0,k}+\alpha_i\pi_{i,k}$, where we measure provider profits before equity distributions. The supplier can help the investee in two ways. Guaranteeing its lease lowers its expected rent per reservation and can induce it to buy GPUs that would otherwise go unsold. Withholding a guarantee from its rival $j$ can induce the rival to order less, easing competition for scarce GPUs. The two actions can thus have opposite effects on total sales.

\begin{proposition}\label{prop:single-equity-outcomes}
Suppose $\alpha_j=0$ and an increase in $\alpha_i$ changes the supplier's optimal guarantee policy $z(\alpha_A,\alpha_B)$.
\begin{enumerate}[\upshape(i)]
\item Provider $i$'s profit $\pi_i(\alpha_A,\alpha_B)$ increases strictly, and the supplier's operating profit $\pi_{S0}(\alpha_A,\alpha_B)$ weakly decreases.
\item Total expected GPU sales $\bar{X}(\alpha_A,\alpha_B)$ can fall only if the supplier withdraws the guarantee on provider $j$'s lease and can rise only if it extends a guarantee to provider $i$.
\item Only a switch from $N$ to $G_{AB}$ can reduce provider $i$'s expected deliveries $\bar{x}_i(\alpha_A,\alpha_B)$ or increase provider $j$'s expected deliveries $\bar{x}_j(\alpha_A,\alpha_B)$ or profit $\pi_j(\alpha_A,\alpha_B)$.
\end{enumerate}
\end{proposition}

\begin{figure}[!b]
\FIGURE{%
\vbox{%
  \hbox to\linewidth{%
    \subfloat[Expected GPU deliveries\label{paper_lease_equity_reallocation:a}]{%
      \includegraphics[width=.48615\linewidth]{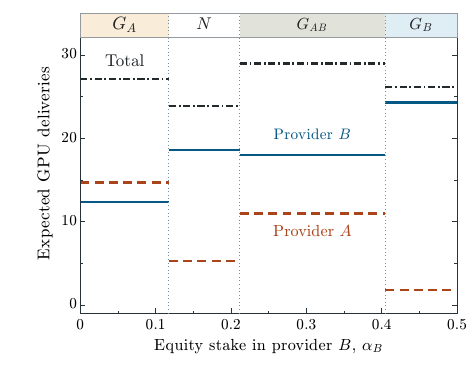}}%
    \hfil
    \subfloat[Provider profits\label{paper_lease_equity_reallocation:b}]{%
      \includegraphics[width=.48615\linewidth]{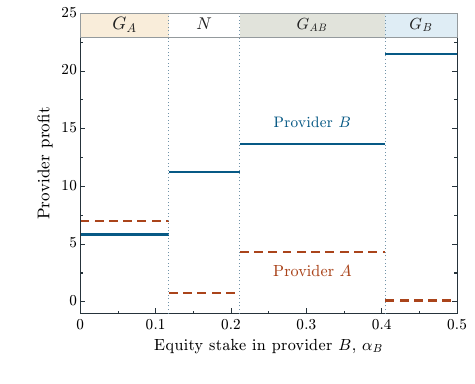}}}%
  \vskip 8pt\nointerlineskip
  \hbox to\linewidth{%
    \subfloat[Supplier profit\label{paper_lease_equity_reallocation:c}]{%
      \includegraphics[width=.48615\linewidth]{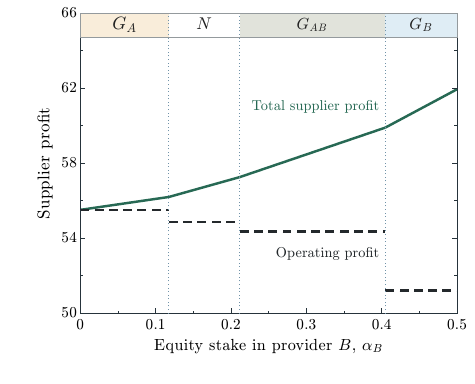}}%
    \hfil
    \subfloat[Supply chain profit\label{paper_lease_equity_reallocation:d}]{%
      \includegraphics[width=.48615\linewidth]{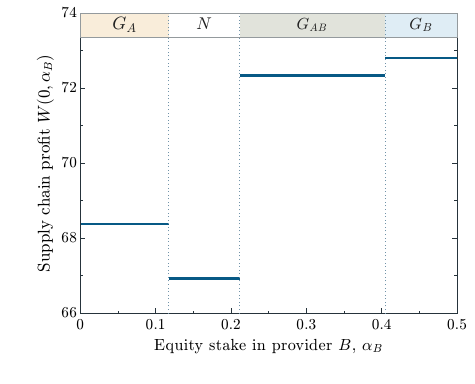}}}%
}%
}{Expected GPU Deliveries and Profits as the Supplier's Stake in Provider $B$ Increases\label{fig:equity-A}}{\scriptsize
$\alpha_A=0$, $(\rho_A,\rho_B)=(0.18,0.145)$, $h=2.3$, and $L=2.19$. Other parameters are as in Figure~\ref{fig:baseline}.}
\end{figure}

Under a fixed policy, each extra percentage point of ownership adds one percent of the investee's profit to the supplier's equity income. A competing policy can therefore overtake the current one as the stake rises only if the investee earns strictly more under it. If the new policy also yielded higher operating profit, the supplier would already have preferred it at the lower stake. Figure~\ref{fig:equity-A} illustrates Proposition~\ref{prop:single-equity-outcomes}(i) for a stake in $B$. At each switch, $B$'s profit rises in panel~(b). In panel~(c), the supplier's operating profit steps down, but the slope of its total profit rises because each additional percentage point now earns it more.

At the first switch in Figure~\ref{fig:equity-A}(a)--(c), the supplier withdraws $A$'s guarantee ($G_A\to N$). Facing higher rent, $A$ orders less. Some of the GPUs it gives up go to $B$ and the rest go unsold. The supplier saves the expected payment on $A$'s lease, but the saving falls short of the margin on forgone sales. Its share of $B$'s profit gain covers the difference. More generally, the investee cannot gain unless the supplier adds a guarantee for it, withdraws the rival's guarantee, or does both. Adding coverage alone cannot reduce sales, and withdrawing coverage alone cannot increase them (Proposition~\ref{prop:guarantee}(i)). Thus a fall in sales requires the supplier to withdraw the rival's guarantee, whereas a rise requires it to guarantee the investee.

At the second switch ($N\to G_{AB}$), $B$ orders more GPUs but receives fewer in expectation (Figure~\ref{fig:equity-A}(a)). With both leases guaranteed, $A$ expands its order so much that the lower fill rate more than offsets $B$'s larger order. Yet $B$'s total expected rent falls by more than the contribution it loses on those chips. Both providers earn more (panel~(b)). No other switch can reduce the investee's expected deliveries or raise its rival's deliveries or profit (Proposition~\ref{prop:single-equity-outcomes}(iii)).

How large a stake would change the supplier's guarantee policy? In Figure~\ref{fig:equity-A}, a minority stake in $B$ suffices because the saving on $A$'s guarantee partly offsets the lost margin. When every GPU already sells without a guarantee, offering one creates a liability without generating new sales.

\begin{lemma}\label{prop:equityA}
Suppose the supplier holds a stake $\alpha_i\in[0,1)$ in provider $i$ alone.
\begin{enumerate}[\upshape(i)]
\item \textup{Persistent Scarcity:} If $L\le\underline L_K$, the supplier chooses $G_B$ when $i=B$ and $\alpha_B>\bar\alpha_B$, and $N$ otherwise. The ownership threshold satisfies $\bar\alpha_B>1/2$, and $\bar\alpha_B<1$ if and only if $m_B>(\rho_B+\sqrt{\rho_B^2+4})m_A/2$.
\item \textup{Contingent Scarcity:} If $\underline L_K<L<m_B$, there exist ownership thresholds $0\le\alpha_i^l\le\alpha_i^u\le1$ such that the supplier chooses
\[
\begin{cases}
G_j & \text{for }\alpha_i<\alpha_i^l,\\
N\text{ or }G_{AB} & \text{for }\alpha_i^l<\alpha_i<\alpha_i^u,\\
G_i & \text{for }\alpha_i>\alpha_i^u.
\end{cases}
\]
\end{enumerate}
\end{lemma}

Under persistent scarcity, the supplier must recover its entire expected guarantee payment through equity income. Suppose it guarantees only provider $i$'s lease. The provider saves rent per reservation, but it reserves more capacity and the fill rate falls. For each dollar the supplier expects to pay, the provider's profit gain equals its initial share of deliveries, $m_i/(m_A+m_B)$, times $1+\bar{x}_{i,N}/\bar{x}_{i,G_i}$ (proof of Lemma~\ref{prop:equityA}(i)). The second factor is less than two because the provider receives more GPUs. Since $A$ initially receives less than half the chips, its profit gain is smaller than the payment, so no stake in $A$ can justify the guarantee. Covering both leases also shifts chips toward $A$, whose gain still falls short of the payment on its lease. Only when $m_B$ exceeds the threshold in part~(i) does $B$ gain more than a dollar per dollar of support. Even then it gains less than two, so the supplier must own more than half of $B$.

Under contingent scarcity, new sales can help pay for a guarantee. A guarantee for the rival can intensify competition, whereas a guarantee for the investee reduces its rent. The investee therefore earns the least under $G_j$ and the most under $G_i$, allowing for ties. Because the investee must gain at every switch, $G_j$ can come only first and $G_i$ only last. The supplier can skip policies, but in Figure~\ref{fig:equity-A} it chooses all four as its stake in $B$ rises ($G_A\to N\to G_{AB}\to G_B$).

The supplier restores $A$'s guarantee when it begins to cover $B$. Compare $G_{AB}$ with $G_B$ in Figure~\ref{fig:equity-A}. Covering $A$ as well raises its order, which generates new sales and lowers the expected fill rate. Provider $B$ responds by reserving less capacity. The margin on new sales and the saving on $B$'s guarantee together exceed the expected payment on $A$'s lease. Joint coverage therefore yields higher operating profit ($\pi_{S0,G_{AB}}>\pi_{S0,G_B}$) but leaves $B$ less profitable. The operating advantage stays fixed as the stake rises, whereas the supplier's share of $B$'s loss grows. Once that loss of equity income matches the operating advantage, the supplier again withdraws $A$'s guarantee.

Proposition~\ref{prop:single-equity-chain} compares supply chain profit under $z(\alpha_A,\alpha_B)$ with profit under the supplier's optimal policy without equity, $z(0,0)$. In Figure~\ref{fig:equity-A} this benchmark is $G_A$. When expected sales differ, the two policies yield the same supply chain profit at a margin of $h_W$ per GPU (see \eqref{eq:single-stake-surplus-cutoff} in Appendix~\ref{app:proofs}, which also defines $h_W$ for equal sales).

\begin{proposition}\label{prop:single-equity-chain}
Suppose the supplier holds a stake in provider $i$ alone.
\begin{enumerate}[\upshape(i)]
\item \textup{Persistent Scarcity:} If $L\le\underline L_K$, supply chain profit is unchanged ($W(\alpha_A,\alpha_B)=W(0,0)$) unless $i=B$ and $\alpha_B>\bar\alpha_B$. In that case, $W(0,\alpha_B)>W(0,0)$ if and only if $m_B>2m_A$.
\item \textup{Contingent Scarcity:} If $\underline L_K<L<m_B$, supply chain profit rises ($W(\alpha_A,\alpha_B)>W(0,0)$) if and only if either $\bar{X}(\alpha_A,\alpha_B)\ge\bar{X}(0,0)$ and $h>h_W$, or $\bar{X}(\alpha_A,\alpha_B)<\bar{X}(0,0)$ and $h<h_W$.
\end{enumerate}
\end{proposition}

When ownership changes the policy, the supplier's share of the investee's profit gain covers any loss in operating profit (Proposition~\ref{prop:single-equity-outcomes}(i)). The investee's full gain therefore exceeds that loss. Supply chain profit falls precisely when the rival's loss exceeds the investee's profit gain net of the supplier's loss in operating profit. Under persistent scarcity, the only possible switch is from $N$ to $G_B$ when $\alpha_B>\bar\alpha_B$ (Lemma~\ref{prop:equityA}(i)). The supplier shares in $B$'s gain but ignores the contribution $m_A$ that $A$ loses on each GPU shifted to $B$. The chain also pays $m_A$ in extra rent per shifted GPU because total reservations rise even though sales stay fixed (Lemma~\ref{prop:surplus}(i)). The switch therefore raises supply chain profit precisely when $m_B>2m_A$.

Under contingent scarcity, a higher margin per GPU favors whichever of the two policies sells more GPUs. If ownership raises expected sales, the chain gains precisely when $h>h_W$. If it reduces sales, the chain gains precisely when $h<h_W$ because a lower margin makes the forgone sales less costly. At equal expected sales, the terms involving $h$ cancel, so the comparison turns on who gets the GPUs and how much capacity the providers reserve.

In Figure~\ref{fig:equity-A}(d), the supplier withdraws $A$'s guarantee twice, with opposite consequences for supply chain profit. At the first switch ($G_A\to N$), the rent savings and the higher contribution on chips shifted to $B$ fall short of the value of forgone sales. At the second switch ($N\to G_{AB}$), new sales more than offset the additional rent and the loss in contribution on chips shifted to $A$, raising supply chain profit above its level without equity. At the final switch ($G_{AB}\to G_B$), the supplier again withdraws $A$'s guarantee. This time, $B$'s lease remains guaranteed. With total orders higher, withdrawing $A$'s guarantee sacrifices fewer sales. The rent savings and the higher contribution on chips shifted to $B$ now exceed the value of forgone sales.

\subsection{Equal Stakes in Both Providers}\label{sec:equity-equal}

Suppose the supplier holds the same stake $\alpha$ in both providers. It now earns a share of their combined profit, so a dollar of profit shifted from one provider to the other leaves its equity income unchanged. A guarantee can still change their combined profit by affecting how much capacity they reserve and who receives the GPUs. Since supply chain profit $W_k$ is the sum of the three firms' operating profits, \eqref{eq:joint} gives
\begin{equation}\label{eq:equal-objective}
\pi_{S,k}=(1-\alpha)\pi_{S0,k}+\alpha W_k.
\end{equation}
As the common stake rises, the supplier puts more weight on supply chain profit.

\begin{proposition}\label{prop:equal}
Suppose the supplier holds equal stakes $\alpha_A=\alpha_B=\alpha\in[0,1)$.
\begin{enumerate}[\upshape(i)]
\item \textup{Supply Chain Profit:} As $\alpha$ rises, supply chain profit is nondecreasing and increases strictly at each policy change. There exists an ownership threshold $\bar\alpha<1$ such that $W(\alpha,\alpha)=\max_{k\in\mathcal Z}W_k$ for $\alpha>\bar\alpha$.
\item \textup{Guarantee Choice:} If $L\le\underline L_K$, the supplier chooses $G_B$ for $\alpha>\bar\alpha_e$ and $N$ otherwise. The threshold satisfies $\bar\alpha_e>\bar\alpha_B$, with $\bar\alpha_e<1$ if and only if $m_B>2m_A$.
\end{enumerate}
\end{proposition}

As the common stake rises, a policy can overtake another only if the providers earn more together. The supplier's share of this gain must cover any loss in operating profit. The other shareholders keep the rest, so supply chain profit rises strictly at each switch and stays constant between switches (Proposition~\ref{prop:equal}(i)). As $\alpha$ approaches one, any operating advantage of a policy with lower supply chain profit carries less weight in \eqref{eq:equal-objective}. With only four policies, a stake below full ownership suffices to rule out every such policy.

\begin{figure}[!htb]
\FIGURE{%
\hbox to\linewidth{%
  \subfloat[Supply chain profit]{\includegraphics[width=.48615\linewidth]{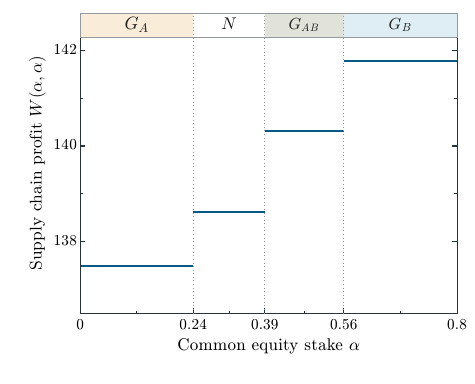}}%
  \hfil
  \subfloat[Provider profits]{\includegraphics[width=.48615\linewidth]{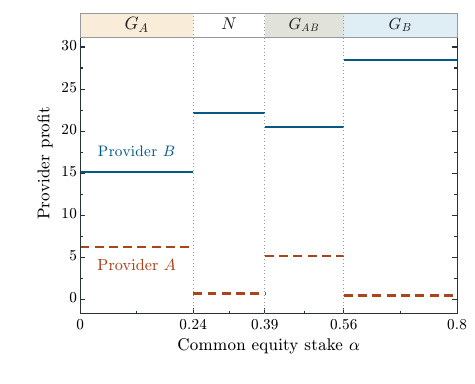}}%
}}{Guarantee Choice and Profits as the Common Stake Rises\label{fig:equal-equity}}{\scriptsize
$\alpha_A=\alpha_B=\alpha$, $h=3.2$, $L=3.2$, $K\sim U[30,60]$, and $(\rho_A,\rho_B)=(0.10,0.05)$.}
\end{figure}

Figure~\ref{fig:equal-equity}(a) shows supply chain profit rising at all three switches ($W_{G_A}<W_N<W_{G_{AB}}<W_{G_B}$). Yet one provider earns less at each switch in panel~(b). At the first and third switches ($G_A\to N$ and $G_{AB}\to G_B$), withdrawing $A$'s guarantee lowers $A$'s profit and benefits $B$ by easing competition for GPUs. At the middle switch ($N\to G_{AB}$), both obtain guarantees, but $A$ receives a larger rent reduction per reservation ($\rho_A L>\rho_B L$). In this example, $A$ expands its order, receives more GPUs, and earns more. Provider $B$ loses more in contribution on the chips shifted to $A$ than it saves in rent.

So far, the two stakes have risen together. Now hold the supplier's stake in $B$ fixed at $\alpha$ and add a matching stake in $A$. Under persistent scarcity, guaranteeing $B$ shifts GPUs from $A$ to $B$ without increasing sales. With a stake in $B$ alone, the supplier shares in $B$'s gain. With equal stakes, it also shares in $A$'s loss. The matching stake reduces the extra equity income from guaranteeing $B$ without changing the expected payment on the lease. The ownership threshold for guaranteeing $B$ rises from $\bar\alpha_B$ to $\bar\alpha_e$ (Proposition~\ref{prop:equal}(ii)).

Adding the matching stake changes the policy from $G_B$ to $N$ precisely when $\bar\alpha_B<\alpha\le\bar\alpha_e$ and $\alpha<1$. In this range, the change raises supply chain profit if $m_B<2m_A$ ($W_N>W_{G_B}$) and leaves it unchanged if $m_B=2m_A$ ($W_N=W_{G_B}$). If $m_B>2m_A$, the change prevents a profitable reallocation ($W_N<W_{G_B}$). The providers' combined gain would exceed the expected guarantee payment, but the supplier receives only a fraction of that gain and bears the entire payment. In this case, a further increase in both stakes eventually makes the supplier willing to guarantee $B$ again.

\section{Conclusion}\label{sec:conclusion}

By choosing which leases to guarantee, a GPU supplier can influence who gets scarce chips in the AI supply chain without changing its price or allocation rule. A lease guarantee lowers the cost of reserving space and power, encouraging a larger order. Under proportional allocation, that order secures a larger share of scarce GPUs. Anticipating tighter competition for GPUs, the rival may cut its order before supply is known. A guarantee can therefore reduce the rival's deliveries even when the supplier ultimately fills every order. An equity stake changes what the supplier gains from that shift and can therefore change which leases it guarantees.

The supplier may find it most profitable to guarantee only the riskier provider's lease. At lower rents, backing the riskier provider can generate more sales than backing its safer rival. At higher rents, backing the safer provider sells more GPUs, but the riskier provider's smaller lease can cost less to guarantee. The supplier's preferred policy, however, need not maximize supply chain profit. A profitable guarantee can reduce supply chain profit by increasing total rent and shifting GPUs toward the riskier provider, which earns a lower expected contribution per GPU. A supplier without equity may also decline a guarantee that would raise supply chain profit. When it can already sell every GPU, guaranteeing the safer provider's lease can improve the allocation of chips without generating additional sales.

When some GPUs could otherwise go unsold, the supplier can encourage larger orders by guaranteeing rent or lowering GPU prices. At intermediate margins per GPU, the supplier can earn more by guaranteeing rent even when optimal discounts would sell more chips. A guarantee lowers the cost of every reservation, whereas a discount applies only to deliveries. When rationing is possible, an extra reservation yields fewer expected deliveries than the average reservation. A discount large enough to make that reservation worthwhile also applies to every GPU the provider would have bought anyway. The additional cost of discounting can therefore outweigh the profit from selling more chips.

Equity stakes give the supplier another reason to forgo GPU sales. A supplier with a stake in one provider may withdraw the rival's guarantee to steer chips toward the provider it partly owns. The investee's profit gain may fall short of the rival's loss plus the supplier's loss in operating profit. With equal stakes, however, shifting profit from one provider to the other leaves the supplier's equity income unchanged. As its stake in both providers grows, the supplier places greater weight on how much the three firms earn together. Every resulting change in guarantee policy raises supply chain profit, even if one provider earns less.

\subsection{Implications for Suppliers, Cloud Providers, and Policymakers}\label{sec:implications}

A supplier evaluating a guarantee should forecast both providers' reservations and deliveries with and without it, holding supply conditions and the rival's coverage fixed. Only the increase in total expected deliveries counts as new sales. If the supplier already guarantees the rival's lease, a change in the rival's order also changes the expected payment on that lease. The supplier should weigh the margin on new sales and any change in equity income against the change in expected payments across both leases. To evaluate a discount, it should estimate how much the provider would save on financing and how many existing purchases would receive the price cut.

A cloud provider can have customers under contract and still pay rent on empty racks if a guarantee induces its rival to order more. Before reserving another unit of capacity, the provider should compare the expected rent with the contribution from the extra deliveries that unit would secure. When rationing is possible, those deliveries fall short of the average per reservation because a larger order also lowers the fill rate on existing reservations.

By declining one provider's request for a guarantee, a supplier can steer GPUs toward a rival it partly owns without changing the GPU price. Policymakers assessing access to GPUs should examine which leases the supplier guarantees and, where records permit, which requests it declines, alongside equity stakes and buyer-specific discounts. To separate new sales from shifts between providers, they need to estimate what each provider would have ordered and received at the same supply had the supplier decided otherwise.

\subsection{Limitations and Future Research}\label{subsec:future-research}

Our analysis leaves three questions open. First, the supplier allocates scarce GPUs in proportion to orders. Under this rule, a lease guarantee can help a provider secure a larger share of the available GPUs by encouraging it to order more. How would alternative allocation rules affect the extent to which guarantees generate new sales or shift GPUs between providers? Would the supplier still be willing to forgo sales to favor a provider it partly owns?

Second, both providers can borrow and lease on their own, and the supplier guarantees rent in full without a fee. 
In this setting, a fee per reservation equal in expectation to the rent saving would induce the same orders as under no guarantee.
How would the parties negotiate a fee and a cap on the supplier's liability if the provider needed a guarantee to secure the lease?

Third, only a firm-level credit shock triggers the guarantee. Its probability is independent of GPU supply even when weak compute demand limits loan repayment. Suppose instead that a GPU shortage leaves enough racks empty to put the provider at risk of default. Would the supplier still guarantee the lease if it were most likely to pay rent precisely when it could already sell every chip?

\makeatletter
\renewcommand{\@biblabel}[1]{} 
\let\OLDthebibliography\thebibliography
\renewcommand{\thebibliography}[1]{%
  \OLDthebibliography{#1}%
  \setlength{\itemsep}{1pt}%
  \setlength{\parskip}{1pt}%
  \setlength{\baselineskip}{15pt}%
}
\makeatother

\bibliographystyle{ormsv080}
\bibliography{references}

\begin{thebibliography}{49}
\expandafter\ifx\csname natexlab\endcsname\relax\def\natexlab#1{#1}\fi
\expandafter\ifx\csname url\endcsname\relax
  \def\url#1{{\tt #1}}\fi
\expandafter\ifx\csname urlprefix\endcsname\relax\def\urlprefix{URL }\fi
\expandafter\ifx\csname urlstyle\endcsname\relax
  \expandafter\ifx\csname doi\endcsname\relax
  \def\doi#1{doi:\discretionary{}{}{}#1}\fi \else
  \expandafter\ifx\csname doi\endcsname\relax
  \def\doi{doi:\discretionary{}{}{}\begingroup \urlstyle{rm}\Url}\fi \fi

\bibitem[{Avinadav and Shamir(2023)}]{AvinadavShamir2023}
Avinadav, Tal, Noam Shamir. 2023.
\newblock Partial vertical ownership, capacity investment, and information
  exchange in a supply chain.
\newblock {\it Management~Science\/} {\bf 69}(10) 6038--6056.

\bibitem[{Aviv and Shamir(2021)}]{AvivShamir2021}
Aviv, Yossi, Noam Shamir. 2021.
\newblock Financial cross-ownership and information dissemination in a supply
  chain.
\newblock {\it Manufacturing~{\&}~Service~Operations~Management\/} {\bf 23}(6)
  1524--1538.

\bibitem[{Brueckner and Rosenthal(2026)}]{BruecknerRosenthal2025}
Brueckner, Jan~K., Stuart~S. Rosenthal. 2026.
\newblock Tenant riskiness, contract length, and the term structure of
  commercial leases.
\newblock {\it Management~Science\/} {\bf 72}(5) 3882--3905.

\bibitem[{Chen and Deshpande(2026)}]{ChenDeshpande2026}
Chen, Shi, Vinayak Deshpande. 2026.
\newblock Cloud value chains in the age of {AI}.
\newblock Working paper, {SSRN}.

\bibitem[{Chen et~al.(2019)Chen, Lee, and Moinzadeh}]{ChenLeeMoinzadeh2019}
Chen, Shi, Hau Lee, Kamran Moinzadeh. 2019.
\newblock Pricing schemes in cloud computing: Utilization-based vs.
  reservation-based.
\newblock {\it Production and Operations Management\/} {\bf 28}(1) 82--102.

\bibitem[{Chen et~al.(2024)Chen, Lei, and Moinzadeh}]{ChenLeiMoinzadeh2024}
Chen, Shi, Junfei Lei, Kamran Moinzadeh. 2024.
\newblock Cost optimization in cloud computing: Capacity reservation for
  intermittent random demand surges.
\newblock {\it Production and Operations Management\/} {\bf 33}(6) 1265--1284.

\bibitem[{Chen et~al.(2023)Chen, Moinzadeh, Song, and Zhong}]{ChenEtAl2023}
Chen, Shi, Kamran Moinzadeh, Jing-Sheng Song, Yuan Zhong. 2023.
\newblock Cloud computing value chains: Research from the operations management
  perspective.
\newblock {\it Manufacturing~{\&}~Service~Operations~Management\/} {\bf 25}(4)
  1338--1356.

\bibitem[{Chen et~al.(2025)Chen, Mihm, and Schlapp}]{ChenMihmSchlapp2025}
Chen, Zhi, J{\"u}rgen Mihm, Jochen Schlapp. 2025.
\newblock Sourcing innovation: When to own and when to control your supplier.
\newblock {\it Manufacturing~{\&}~Service~Operations~Management\/} {\bf 27}(6)
  1869--1888.

\bibitem[{Cho and Tang(2014)}]{ChoTang2014}
Cho, Soo-Haeng, Christopher~S. Tang. 2014.
\newblock Technical note---capacity allocation under retail competition:
  Uniform and competitive allocations.
\newblock {\it Operations~Research\/} {\bf 62}(1) 72--80.

\bibitem[{{CoreWeave, Inc.}(2025)}]{CoreWeave2025AmendedS1}
{CoreWeave, Inc.} 2025.
\newblock Amendment {No.} 1 to registration statement on {Form S-1}.
\newblock U.S. Securities and Exchange Commission.

\bibitem[{{CoreWeave, Inc.}(2026{\natexlab{a}})}]{CoreWeave2026Form10K}
{CoreWeave, Inc.} 2026{\natexlab{a}}.
\newblock Annual report on {Form 10-K} for the year ended {December} 31, 2025.
\newblock U.S. Securities and Exchange Commission.

\bibitem[{{CoreWeave, Inc.}(2026{\natexlab{b}})}]{CoreWeave2026DDTL4}
{CoreWeave, Inc.} 2026{\natexlab{b}}.
\newblock Current report on {Form 8-K} dated {March} 30, 2026.
\newblock U.S. Securities and Exchange Commission.

\bibitem[{{CoreWeave, Inc.}(2026{\natexlab{c}})}]{CoreWeave2026Proxy}
{CoreWeave, Inc.} 2026{\natexlab{c}}.
\newblock Definitive proxy statement on {Schedule 14A}.
\newblock U.S. Securities and Exchange Commission.

\bibitem[{Cui and Zhang(2018)}]{CuiZhang2018}
Cui, Tony~Haitao, Yinghao Zhang. 2018.
\newblock Cognitive hierarchy in capacity allocation games.
\newblock {\it Management~Science\/} {\bf 64}(3) 1250--1270.

\bibitem[{Cui et~al.(2024)Cui, Gaur, and Liu}]{CuiGaurLiu2024}
Cui, Yao, Vishal Gaur, Jingchen Liu. 2024.
\newblock Supply chain transparency and blockchain design.
\newblock {\it Management~Science\/} {\bf 70}(5) 3245--3263.

\bibitem[{Fang et~al.(2023)Fang, Jiang, and Sun}]{FangJiangSun2023}
Fang, Fang, Baojun Jiang, Jiong Sun. 2023.
\newblock Partial vertical ownership in the presence of downstream competition.
\newblock {\it Production and Operations Management\/} {\bf 32}(6) 1692--1704.

\bibitem[{Huang et~al.(2025)Huang, Lai, Wang, and Xiao}]{HuangEtAl2025}
Huang, Rongyi, Guoming Lai, Xiaofang Wang, Wenqiang Xiao. 2025.
\newblock Platform financing vs. trade credit for lending to third-party
  sellers.
\newblock {\it Management~Science\/} {\bf 71}(7) 5589--5604.

\bibitem[{{Ionic Digital and Nscale}(2025)}]{IonicNscale2025Lease}
{Ionic Digital and Nscale}. 2025.
\newblock Net lease agreement ({Buildings A, B, C, D and O\&M}), dated
  {October} 14, 2025, as amended {February} 27, 2026.
\newblock Exhibit 10.16 to {Ionic Digital Inc.'s} Registration Statement on
  {Form S-1}, U.S. Securities and Exchange Commission.

\bibitem[{Kazaz et~al.(2023)Kazaz, Webster, and Yadav}]{KazazWebsterYadav2023}
Kazaz, Burak, Scott Webster, Prashant Yadav. 2023.
\newblock Increasing the supply of health products in underserved regions.
\newblock {\it Production and Operations Management\/} {\bf 32}(12) 4212--4228.

\bibitem[{Khanjari et~al.(2022)Khanjari, Duenyas, and
  Iravani}]{KhanjariEtAl2022}
Khanjari, Neda, Izak Duenyas, Seyed M.~R. Iravani. 2022.
\newblock Should suppliers allow capacity transfers?
\newblock {\it Production and Operations Management\/} {\bf 31}(5) 2324--2340.

\bibitem[{Kouvelis and Xu(2021)}]{KouvelisXu2021}
Kouvelis, Panos, Fasheng Xu. 2021.
\newblock A supply chain theory of factoring and reverse factoring.
\newblock {\it Management~Science\/} {\bf 67}(10) 6071--6088.

\bibitem[{Kouvelis and Zhao(2016)}]{KouvelisZhao2016}
Kouvelis, Panos, Wenhui Zhao. 2016.
\newblock Supply chain contract design under financial constraints and
  bankruptcy costs.
\newblock {\it Management~Science\/} {\bf 62}(8) 2341--2357.

\bibitem[{Lai et~al.(2026)Lai, Meng, and Shang}]{LaiMengShang2026}
Lai, Guoming, Mingyou Meng, Weixin Shang. 2026.
\newblock Partial vertical ownership in {AI}-enabled enterprise software
  ecosystems.
\newblock Working paper, University of Texas at Austin.

\bibitem[{Lee et~al.(1997)Lee, Padmanabhan, and
  Whang}]{LeePadmanabhanWhang1997}
Lee, Hau~L., V.~Padmanabhan, Seungjin Whang. 1997.
\newblock Information distortion in a supply chain: The bullwhip effect.
\newblock {\it Management~Science\/} {\bf 43}(4) 546--558.

\bibitem[{Liu et~al.(2026)Liu, Song, and Xiao}]{LiuSongXiao2026}
Liu, Huihui, Haotian Song, Wenqiang Xiao. 2026.
\newblock Multidimensional signaling with supplier credit guarantees.
\newblock {\it Management~Science\/} {\bf 72}(10) 8755--8769.

\bibitem[{Liu et~al.(2025)Liu, Mellou, Gong, Li, Coffee, Pathuri, Simchi-Levi,
  and Menache}]{LiuEtAl2025CloudDeployment}
Liu, Rui~Peng, Konstantina Mellou, Evelyn Xiao-Yue Gong, Beibin Li, Thomas
  Coffee, Jeevan Pathuri, David Simchi-Levi, Ishai Menache. 2025.
\newblock Efficient cloud server deployment under demand uncertainty.
\newblock {\it Manufacturing~{\&}~Service~Operations~Management\/} {\bf 27}(2)
  425--440.

\bibitem[{Netessine and Shunko(2026)}]{NetessineShunko2026}
Netessine, Serguei, Masha Shunko. 2026.
\newblock The invisible backbone: How supply chains bring {AI} to life.
\newblock Maxime~C. Cohen, Tinglong Dai, eds., {\it {AI} in Supply Chains:
  Perspectives from Global Thought Leaders\/}. Springer, Cham, 55--73.

\bibitem[{Ning(2022)}]{Ning2022}
Ning, Jie. 2022.
\newblock Strategic trade credit in a supply chain with buyer competition.
\newblock {\it Manufacturing~{\&}~Service~Operations~Management\/} {\bf 24}(4)
  2183--2201.

\bibitem[{{Nscale}(2025)}]{Nscale2025MicrosoftDeployment}
{Nscale}. 2025.
\newblock {Nscale} contracts approximately 200,000 {NVIDIA GB300 GPUs} with
  {Microsoft} to deliver {NVIDIA AI} infrastructure across {Europe} and the
  {U.S.}
\newblock Company press release.

\bibitem[{{Nscale}(2026)}]{Nscale2026SeriesC}
{Nscale}. 2026.
\newblock {Nscale} raises \$2 billion in {Series C}---the largest in {European}
  history.
\newblock Company press release.

\bibitem[{{Nscale plc}(2026)}]{Nscale2026AmendedS1}
{Nscale plc}. 2026.
\newblock Amendment {No.} 1 to registration statement on {Form S-1}.
\newblock U.S. Securities and Exchange Commission.

\bibitem[{{Nscale Ward County Borrower SPV,
  LLC}(2026)}]{NscaleWardCounty2026CreditAgreement}
{Nscale Ward County Borrower SPV, LLC}. 2026.
\newblock Credit agreement dated {August} 27, 2026.
\newblock Exhibit 10.23 to {Nscale Limited}'s Registration Statement on {Form
  S-1}, U.S. Securities and Exchange Commission.

\bibitem[{{NVIDIA Corporation}(2025)}]{Nvidia2025Form10Q}
{NVIDIA Corporation}. 2025.
\newblock Quarterly report on {Form 10-Q} for the quarter ended {October} 26,
  2025.
\newblock U.S. Securities and Exchange Commission.

\bibitem[{{NVIDIA Corporation}(2026{\natexlab{a}})}]{NVIDIA2026Q3CFOCommentary}
{NVIDIA Corporation}. 2026{\natexlab{a}}.
\newblock {CFO} commentary on third quarter fiscal 2027 results.
\newblock Exhibit 99.2 to {Form 8-K}, U.S. Securities and Exchange Commission.

\bibitem[{{NVIDIA Corporation}(2026{\natexlab{b}})}]{NvidiaCoreWeave2026}
{NVIDIA Corporation}. 2026{\natexlab{b}}.
\newblock {NVIDIA} and {CoreWeave} strengthen collaboration to accelerate
  buildout of {AI} factories.
\newblock Company press release.

\bibitem[{{NVIDIA Corporation}(2026{\natexlab{c}})}]{NVIDIA2026Q2Form10Q}
{NVIDIA Corporation}. 2026{\natexlab{c}}.
\newblock Quarterly report on {Form 10-Q} for the quarter ended {July} 26,
  2026.
\newblock U.S. Securities and Exchange Commission.

\bibitem[{{NVIDIA Corporation}(2026{\natexlab{d}})}]{NVIDIA2026Q2EarningsCall}
{NVIDIA Corporation}. 2026{\natexlab{d}}.
\newblock Second quarter fiscal 2027 earnings call transcript.
\newblock {NVIDIA} Investor Relations.

\bibitem[{{NVIDIA Corporation}(2026{\natexlab{e}})}]{NVIDIA2026Q3EarningsCall}
{NVIDIA Corporation}. 2026{\natexlab{e}}.
\newblock Third quarter fiscal 2027 earnings call transcript.
\newblock {NVIDIA} Investor Relations.

\bibitem[{Perakis and Roels(2007)}]{PerakisRoels2007}
Perakis, Georgia, Guillaume Roels. 2007.
\newblock The price of anarchy in supply chains: Quantifying the efficiency of
  price-only contracts.
\newblock {\it Management~Science\/} {\bf 53}(8) 1249--1268.

\bibitem[{Peura et~al.(2017)Peura, Yang, and Lai}]{PeuraYangLai2017}
Peura, Heikki, S.~Alex Yang, Guoming Lai. 2017.
\newblock Trade credit in competition: A horizontal benefit.
\newblock {\it Manufacturing~{\&}~Service~Operations~Management\/} {\bf 19}(2)
  263--289.

\bibitem[{Spiliotopoulou et~al.(2022)Spiliotopoulou, Donohue, and
  G{\"u}rb{\"u}z}]{SpiliotopoulouEtAl2022}
Spiliotopoulou, Eirini, Karen Donohue, Mustafa~{\c C}agri G{\"u}rb{\"u}z. 2022.
\newblock Ordering behavior and the impact of allocation mechanisms in an
  integrated distribution system.
\newblock {\it Production and Operations Management\/} {\bf 31}(2) 422--441.

\bibitem[{{U.S. Department of the Treasury}(2025)}]{USTreasury2025Yields}
{U.S. Department of the Treasury}. 2025.
\newblock Daily {Treasury} par yield curve rates.
\newblock {U.S. Treasury} website.

\bibitem[{Van~Nieuwerburgh(2026)}]{VanNieuwerburgh2026}
Van~Nieuwerburgh, Stijn. 2026.
\newblock Financing the {AI} buildout.
\newblock Working paper, {NBER} No.~35865. Forthcoming in \emph{Brookings
  Papers on Economic Activity}, Fall 2026.

\bibitem[{Van~Nieuwerburgh and Su(2026)}]{VanNieuwerburghSu2026}
Van~Nieuwerburgh, Stijn, Zijin Su. 2026.
\newblock Clouds of credit: Mapping the financial web behind {AI} compute.
\newblock Working paper, {NBER} No.~36032.

\bibitem[{Wagner(2026)}]{Wagner2026}
Wagner, Alexander~F. 2026.
\newblock Leverage beyond debt: Evidence from the {AI} build-out.
\newblock Working paper, University of Zurich.

\bibitem[{Xiong(2026)}]{Xiong2026Compute}
Xiong, Nianzu. 2026.
\newblock Chipmakers, cloud providers, and frontier {AI} labs: Circular
  investment and the economics of the compute race.
\newblock Working paper, University of Oxford.

\bibitem[{Xu et~al.(2026)Xu, Wang, Chen, and Xie}]{XuWangChenXie2026FM}
Xu, Fasheng, Xiaoyu Wang, Wei Chen, Karen Xie. 2026.
\newblock The economics of {AI} foundation models: Openness, competition, and
  governance.
\newblock Working paper, {arXiv}:2510.15200v2.

\bibitem[{Yang and Birge(2018)}]{YangBirge2018}
Yang, S.~Alex, John~R. Birge. 2018.
\newblock Trade credit, risk sharing, and inventory financing portfolios.
\newblock {\it Management~Science\/} {\bf 64}(8) 3667--3689.

\bibitem[{Zhou et~al.(2020)Zhou, Lin, and Cai}]{ZhouLinCai2020}
Zhou, Weihua, Tiantian Lin, Gangshu~(George) Cai. 2020.
\newblock Guarantor financing in a four-party supply chain game with leadership
  influence.
\newblock {\it Production and Operations Management\/} {\bf 29}(9) 2035--2056.

\end{thebibliography}
\label{LastReferencesPage}
\clearpage
\setcounter{page}{1}
\renewcommand{\thepage}{ec\arabic{page}}
\setcounter{equation}{0}
\renewcommand{\theequation}{EC.\arabic{equation}}
\begin{APPENDICES}
\AtBeginEnvironment{equation}{\footnotesize}
\AtBeginEnvironment{equation*}{\footnotesize}
\AtBeginEnvironment{align}{\footnotesize}
\AtBeginEnvironment{align*}{\footnotesize}
\AtBeginEnvironment{alignat}{\footnotesize}
\AtBeginEnvironment{alignat*}{\footnotesize}
\renewcommand{\theHsection}{EC.\Alph{section}}
\renewcommand{\theHsubsection}{\theHsection.\arabic{subsection}}
\renewcommand{\theHequation}{EC.\arabic{equation}}
\setcounter{figure}{0}
\renewcommand{\thefigure}{EC.\arabic{figure}}
\renewcommand{\theHfigure}{EC.\arabic{figure}}
\setcounter{table}{0}
\renewcommand{\thetable}{EC.\arabic{table}}
\renewcommand{\theHtable}{EC.\arabic{table}}

\section{Supplementary Analysis}\label{app:supplementary}
\ECHowTheorems
\def\theHlemma{EC.\arabic{lemma}}
\def\theHproposition{EC.\arabic{proposition}}
\def\theHdefinition{EC.\arabic{definition}}
\def\theHcorollary{EC.\arabic{corollary}}

\subsection{A Calibration Based on Nscale's Texas Lease}\label{sec:benchmark}

Could the margin on additional GPU sales alone justify a lease guarantee? Nscale's Texas lease required a supplier guarantee, and NVIDIA received warrants in return \citep{IonicNscale2025Lease,Nscale2026AmendedS1}. To isolate the incentive to sell GPUs, we allow both providers to lease on their own. We set aside the warrants and the cash Nscale holds in escrow as recourse for NVIDIA. Initially, the supplier holds no equity in either provider. We use Nscale and CoreWeave as benchmarks for $A$ and $B$, respectively. Whether they competed for the same GPUs is unknown.

\textit{Calibration Inputs.}\label{sec:benchmark-inputs} We take the first five years of rent payments as one cycle, because base rent over that period equals the cap on NVIDIA's guarantee, and normalize $w=K_H=1$. We use NVIDIA's gross margin to approximate $h/w$, the supplier's margin per GPU as a fraction of the wholesale price (Table~\ref{tab:benchmark}, Panel~A). To scale rent by the GPU price, we divide guaranteed rent per kilowatt by NVIDIA's estimated revenue per kilowatt of Grace Blackwell capacity, assuming comparable measures of power.

We set each one-period default probability $\rho_i$ equal to the expected fraction of a level rent stream lost to default over five years. This fraction accounts for rent paid before default and is smaller than the probability of default by year five. Since credit spreads can include risk premia, we also examine lower values of $\rho_i$.

Bundled services make the compute price difficult to isolate, and the supplier does not disclose its minimum supply. We therefore vary $p/w$ from just above $(1+\eta_A)/(1-\rho_A)$ to 3.2 and $K_L/K_H$ from 0.02 to 0.98 on evenly spaced grids. We retain pairs satisfying $m_A>0$ and $L<m_B$. In each scenario, the \textit{band} consists of those pairs at which the supplier chooses $G_A$ among the four guarantee policies without equity. Panel~B of Table~\ref{tab:benchmark} weights the sampled pairs in each band equally. Within each column, we use that same band to examine discounts and equity in $B$.

\begin{table}[!htbp]
\TABLE{Calibrated Values and Outcomes\label{tab:benchmark}}{%
\begin{tabular}{@{}c@{}}
\begin{tabular*}{\linewidth}{@{\extracolsep{\fill}}l >{\raggedright\arraybackslash}p{.44\linewidth} r l@{}}
\multicolumn{4}{@{}l}{\textit{Panel A. Calibration Inputs}}\\[2pt]
\toprule
 & Empirical basis & Value & Source\\
\midrule
$h/w$ & NVIDIA's quarterly gross margin at signing & 0.73 & \citealt{Nvidia2025Form10Q}\\
$L/w$ & Rent per kW divided by revenue per kW & 0.15 & \parbox[t]{.32\linewidth}{\raggedright\citealt{IonicNscale2025Lease}}\\
$\rho_A$ & Nscale's credit spread in warrant valuation & 0.40 & \citealt{Nscale2026AmendedS1}\\
$\rho_B$ & CoreWeave's senior note spread & 0.25 & \citealt{CoreWeave2026Form10K}\\
$\eta_A$ & Nscale's GPU loan margin $\times$ loan life & 0.075 & \citealt{Nscale2026AmendedS1}\\
$\eta_B$ & CoreWeave's GPU loan margin $\times$ loan life & 0.071 & \citealt{CoreWeave2026DDTL4}\\
$\alpha_B$ & NVIDIA's equity stake in CoreWeave & 0.087 & \citealt{CoreWeave2026Proxy}\\
\bottomrule
\end{tabular*}\\
\noalign{\vskip 10pt}
\begin{tabular*}{\linewidth}{@{\extracolsep{\fill}}>{\raggedright\arraybackslash}p{.47\linewidth} c c c@{}}
\multicolumn{4}{@{}l}{\textit{Panel B. Outcomes Where the Supplier Chooses $G_A$ Without Equity}}\\[2pt]
\toprule
 & Baseline & $\rho_B=0.19$ & Both $\rho_i$ halved\\
\midrule
Range of $p/w$ in the band & 1.95--2.19 & 1.96--2.14 & 1.50--1.70\\
Guarantee induces $A$ to enter (\% of band) & 98 & 100 & 30\\
Supply chain profit falls (\% of band) & 100 & 100 & 67\\
Change in supply chain profit (\%) & $-5.3$ {\footnotesize[$-7.4$, $-2.9$]} & $-4.6$ {\footnotesize[$-6.7$, $-2.4$]} & $-0.4$ {\footnotesize[$-0.9$, 0.3]}\\
Change in supplier profit (\%) & 0.8 {\footnotesize[0.4, 1.3]} & 0.3 {\footnotesize[0.1, 0.5]} & 1.6 {\footnotesize[0.6, 3.1]}\\
$A$'s additional GPUs shifted from $B$ (\%) & 84 {\footnotesize[81, 87]} & 85 {\footnotesize[84, 87]} & 82 {\footnotesize[79, 87]}\\
Supplier prefers $G_A$ to discounts (\% of band) & 23 & 8 & 59\\
Withdrawal possible for $\alpha_B<1$ (\% of band) & 100 & 100 & 95\\
Stake in $B$ at first withdrawal (\%) & 10 {\footnotesize[5, 19]} & 5 {\footnotesize[2, 8]} & 40 {\footnotesize[18, 66]}\\
$A$ loses coverage at $\alpha_B=8.7\%$ (\% of band) & 43 & 77 & 12\\
\bottomrule
\end{tabular*}
\end{tabular}}{\scriptsize
Under the phased rent schedule, base rent totals \$860.34 million over five years for 234 MW. NVIDIA estimates revenue of about \$25 billion per GW \citep{NVIDIA2026Q2EarningsCall}. To approximate $\eta_A$ and $\eta_B$, we multiply the respective loan margins over SOFR (2.375\% and 2.25\%) by CoreWeave's weighted average loan life of 3.14 years. These margins do not separately identify funding and servicing costs. We assume 40\% recovery only to infer default risk from credit spreads, dividing each spread by $1-0.40$ to obtain the constant hazard $\nu$. In the model, creditors recover nothing from a defaulting provider. We set $\rho_i=1-(1-e^{-5\nu})/(5\nu)$. At year-end 2025, the spread used to value Nscale's warrants was 13.6\%. The yield implied by the fair value of CoreWeave's notes exceeded the five-year Treasury yield by about 7.24 percentage points \citep{USTreasury2025Yields}. The second scenario uses the mean spread at issuance (5.13 percentage points). Panel~B compares $G_A$ with $N$ unless indicated. Brackets give the 25th and 75th percentiles alongside each median. The first withdrawal is the lowest stake in $B$ at which the supplier chooses $N$ or $G_B$. Its distribution excludes pairs with no withdrawal below full ownership.}
\end{table}

\textit{When Does Guaranteeing $A$'s Lease Pay?}\label{sec:benchmark-band} At low compute prices, $A$'s expected contribution on its first reservation may fall short of the rent even with a guarantee. At high prices, $A$ orders on its own and few GPUs remain unsold. The supplier would have to cover $A$'s entire reservation for little gain in sales. Between these extremes, a guarantee can induce $A$ to enter, and the margin on new sales can exceed the expected guarantee payment.
Provider $B$ already orders under $N$. At 98\% of the sampled pairs in the baseline band, $A$ orders under $G_A$ but stays out under $N$.

\textit{Who Gains From the Guarantee?}\label{sec:benchmark-outcomes} Both providers order under $G_A$ throughout the baseline band. Entry need not translate into many new sales. The median share of $A$'s additional GPUs that would have gone to $B$ under $N$ is 84\%. The supplier earns the same margin per GPU from either provider, but the supply chain loses $m_B-m_A$ in expected contribution on each GPU shifted to $A$. At every sampled pair in this band, the value of new sales falls short of this loss plus the extra rent
(see Equation~\eqref{eq:joint-policy-comparison}). Relative to $N$, the median gain in supplier profit is 0.8\% and the median loss in supply chain profit is 5.3\%.

Halving both default probabilities narrows the contribution gap $m_B-m_A$ at a given compute price and changes which pairs enter the band. In the new band, the guarantee induces entry at only 30\% of the sampled pairs, and supply chain profit falls at 67\%.

\textit{Would GPU Discounts Earn the Supplier More?} A discount lets the supplier choose how much support to offer and applies only to GPUs delivered. When the supplier optimizes both discounts without equity, only $A$ receives a discount throughout the baseline band. The supplier earns more under $G_A$ than under optimal discounts at just 23\% of these pairs.

\textit{Equity in the Rival.} We return to the four guarantee policies and give the supplier a stake in $B$ alone. Withdrawing $A$'s guarantee can shift GPUs to $B$ and allow the supplier to share in $B$'s profit gain. At $\alpha_A=0$ and $\alpha_B=8.7\%$, the supplier switches from $G_A$ to $N$ at 43\% of the sampled pairs in the baseline band. Each switch raises supply chain profit. When both default probabilities are halved, the same stake sometimes induces the supplier to add $B$'s guarantee while retaining $A$'s. Provider $A$ loses coverage at only 12\% of the pairs in that band.

\subsection{When Providers Compete for Customers}\label{sec:demand-risk}\label{ec:demand}

In the baseline model, the providers compete for GPUs because supply may fall short of their orders. Each provider's customers have agreed to buy all the compute it can supply at the fixed price $p$. The providers now compete for the same customers and place their orders while both GPU supply and demand for compute are uncertain. Even if the supplier fills every order, demand at price $p$ may fall short of the providers' combined capacity, leaving some GPUs idle. Because customers divide their workload in proportion to installed capacity, a provider can then use additional GPUs to win work from its rival without increasing total compute sales.

The supplier holds no equity. We consider pure-strategy Nash equilibria throughout this extension. GPU supply, allocation, and rents follow Section~\ref{sec:model}. Demand is independent of supply and credit shocks. With probability $1-\lambda$, customers buy all available compute. With probability $\lambda\in(0,1)$, demand is $D_L$ units, below the minimum GPU supply ($0<D_L<K_L$).

Customers can send individual tasks to either provider at the same price.
For example, customers can route inference requests across deployments of the same model using each deployment's limit on requests per minute as its routing weight.\footnote{See the LiteLLM routing documentation at \url{https://docs.litellm.ai/docs/router/learn/strategies}.}
We treat the aggregate workload as divisible and assume that customers spread it evenly across identical GPUs.
Each provider then handles a share of the workload equal to its share of installed capacity, as in the proportional inventory rule of \citet[]{PerakisRoels2007}.

Because both providers face the same fill rate, provider $i$'s share of installed GPUs equals its order share $q_i/Q$ for $Q>0$. Since $D_L<K_L$, the providers can serve all $D_L$ units of low demand whenever $Q\ge D_L$, even if the supplier rations GPUs. Provider $i$'s compute sales before credit shocks are
\begin{equation}\label{eq:demand-allocation}
 y_i=\begin{cases}
 x_i, &\text{with probability }1-\lambda,\\[2pt]
 (q_i/Q)\min\{D_L,Q\}, &\text{with probability }\lambda.
 \end{cases}
\end{equation}
At $Q=0$, $y_i=0$. At $\lambda=0$ the model reduces to the baseline.

After observing deliveries but before learning demand, a competitive bank sets the loan rate $r_i$. It recovers nothing in default. If the provider survives, the bank collects the smaller of the promised repayment and realized compute revenue. Conditional on deliveries, the bank breaks even when
\begin{equation}\label{eq:spot-break-even}
 (1-\rho_i)\E\!\left[\min\{py_i,(1+r_i)wx_i\}\,\middle|\,x_A,x_B\right]
 =(1+\eta_i)wx_i.
\end{equation}
We assume that even for $A$, expected revenue from high demand covers the loan principal and financing premium ($(1-\rho_A)(1-\lambda)p>(1+\eta_A)w$). For $x_i>0$, expected repayment increases continuously and strictly with the promised payment up to $px_i$, so \eqref{eq:spot-break-even} determines a unique rate.

Low demand can limit repayment to the bank, but a provider that survives still pays the quoted rent on its full reservation. Only a credit shock triggers the guarantee. By \eqref{eq:spot-break-even}, the provider repays the bank $(1+\eta_i)w$ in expectation per GPU delivered. Subtracting expected repayment and rent from expected compute revenue gives
\begin{equation}\label{eq:spot-payoffs}
 \pi_i=(1-\rho_i)p\,\E[y_i]-(1+\eta_i)w\bar{x}_i-(1-\rho_i z_i)Lq_i.
\end{equation}

\textit{GPU Orders Without Guarantees.} In the baseline, $B$ would expand its order whenever $Q<K_L$ because the supplier would fill a slightly larger order and $B$ would earn $m_B>L$ on each extra GPU before rent. How far can orders fall when the providers risk paying for GPUs that sit idle?

We use the superscript $d$ for equilibrium outcomes with shared customers. At total orders $Q>0$, let $v_i(Q)$ denote provider $i$'s expected contribution per reservation before rent. By \eqref{eq:demand-allocation} and \eqref{eq:spot-payoffs}, this contribution equals the baseline contribution less the expected revenue lost to idle GPUs,
\[
 v_i(Q)=m_i\mathcal F(Q)-(1-\rho_i)\lambda p\left[\mathcal F(Q)-\frac{\min\{D_L,Q\}}{Q}\right].
\]

\begin{lemma}\label{lem:demand-orders}
Without guarantees, there exist rent thresholds satisfying $0<\underline L_D<\bar L_D<m_B$ and $\underline L_D<\underline L_K$.
\begin{enumerate}[\upshape(i)]
\item \textup{Persistent scarcity.} If $L\le\underline L_D$, then $Q_N^d\ge K_H$. Provider $i$ orders $q_{i,N}^d=\frac{v_i(K_H)Q_N^d}{v_A(K_H)+v_B(K_H)}$.

\item \textup{Contingent scarcity.} If $\underline L_D<L<\bar L_D$, then $K_L<Q_N^d<K_H$. Provider $i$'s equilibrium order is
 $q_{i,N}^d=\frac{Q_N^d\max\{v_i(Q_N^d)-L,0\}}{v_i(Q_N^d)-[m_i-(1-\rho_i)\lambda p]\Pr(K>Q_N^d)}.$ For $L=\bar L_D$, equilibrium orders are given by \eqref{eq:demand-upper-orders}.

\item \textup{Persistent sufficiency.} If $\bar L_D<L<m_B$, total orders are unique and satisfy $D_L\le Q_N^d<K_L$. Let $t_{i,N}(L)=1-(m_i-L)/[(1-\rho_i)\lambda p]$. For $Q_N^d>D_L$, provider $i$ orders
$ q_{i,N}^d=\frac{t_{j,N}(L)Q_N^d}{t_{A,N}(L)+t_{B,N}(L)}, j\ne i.$
For $Q_N^d=D_L$, equilibrium orders are given by \eqref{eq:demand-floor-orders}.
\end{enumerate}
\end{lemma}

Demand risk reduces the return on a reservation whenever total orders exceed $D_L$. The supplier therefore sells every available GPU over a narrower range of rents than in the baseline ($\underline L_D<\underline L_K$). For $\underline L_D<L<\bar L_D$, the supplier rations GPUs when supply is low and leaves some unsold when supply is high.

At higher rents ($\bar L_D<L<m_B$), total orders fall below $K_L$. The supplier would fill a slightly larger order. Once $Q\ge D_L$, however, an extra GPU can attract work in low demand only at the rival's expense. Below $D_L$, an extra GPU would be fully used in both demand states, so $B$ would expand its order because $m_B>L$. This prevents total orders from falling below $D_L$, which they reach at sufficiently high rents.

\textit{The Supplier's Guarantee Decision.} Can the risk of idle GPUs make the supplier more willing to guarantee rent? As in Proposition~\ref{prop:policy}, we vary the supplier's margin per GPU, $h=w-c$, through production cost $c$, holding all other primitives fixed. When a policy admits multiple procurement equilibria, the supplier's preferred policy can depend on which equilibrium the providers select.

\begin{lemma}\label{lem:demand-policy}
For each policy, hold the selected procurement equilibrium fixed as $h$ varies. The supplier guarantees neither lease under persistent scarcity ($L\le\underline L_D$). For $L>\underline L_D$, there exist thresholds $0\le h_0^d\le h_{AB}^d\le w$ for the margin per GPU with the following properties.
\begin{enumerate}[\upshape(i)]
\item \textup{Low margin.} If $h\le h_0^d$, the supplier chooses $N$.
\item \textup{Intermediate margin.} If $h_0^d<h\le h_{AB}^d$, the supplier covers one lease. It chooses $G_A$ if and only if
$ h\bigl(\bar{X}_{G_A}^d-\bar{X}_{G_B}^d\bigr)>\rho_A Lq_{A,G_A}^d-\rho_B Lq_{B,G_B}^d.$
Otherwise it chooses $G_B$.
\item \textup{High margin.} If $h>h_{AB}^d$, the supplier chooses $G_{AB}$.
\end{enumerate}
\end{lemma}

For $L\le\underline L_D$, the supplier sells every GPU under $N$ in both settings. The difference arises for $\underline L_D<L\le\underline L_K$. The supplier still sells every GPU in the baseline, but with shared customers the risk of idle capacity curbs orders, leaving some GPUs unsold in expectation ($\bar{X}_N^d<\bar K$). The supplier then offers a guarantee if and only if the margin on new sales under at least one policy exceeds the expected payment on all reservations it covers ($h>h_0^d$). At still higher rents ($L>\underline L_K$), some GPUs go unsold under $N$ in both settings. A higher margin per GPU can lead the supplier to guarantee one lease and then both. But if total orders stay at $D_L$ under every policy, a guarantee generates no new sales. The supplier then chooses $N$ at every feasible margin per GPU.

When the supplier covers one lease, it compares $A$'s reservation under $G_A$ with $B$'s under $G_B$. A sufficiently small reservation by $A$ can more than offset its higher default probability and make $G_A$ less costly. Even if $G_A$ costs more, the supplier prefers it when the margin on additional GPU sales exceeds the difference in expected payments.

In the baseline, a single rent cutoff $\hat L$ ranks expected GPU sales under $G_A$ and $G_B$. When both providers order under a single guarantee, the provider without coverage loses GPUs relative to $N$ (Proposition~\ref{prop:guarantee}(ii)). With shared customers, that provider may instead buy more GPUs to defend its share of the workload. Lemma~\ref{lem:demand-policy}(ii) compares sales and expected payments under the two policies directly.

\begin{corollary}\label{prop:demand-profit}
\begin{enumerate}[\upshape(i)]
\item \textup{A higher probability of low demand.} For any fixed policy $z$, total orders $Q_z^d$ and expected GPU deliveries $\bar{X}_z^d$ weakly decrease as $\lambda$ rises. Supplier profit $\pi_{S,z}^d$ and supply chain profit $W_z^d$ can nevertheless rise together.
\item \textup{A guarantee for $A$.} When the supplier chooses $G_A$, both providers can buy more GPUs and sell more compute in expectation than under $N$, even as supply chain profit falls.
\end{enumerate}
\end{corollary}

\textit{Demand Risk and Profit.} When $Q>D_L$, an active provider expects an additional reservation to bring less work in low demand than in high demand. The provider still pays rent on every reservation and finances every GPU delivered. A higher $\lambda$ therefore reduces the incentive to order.

To see how both profits can rise in part~\textup{(i)}, consider an interval of $\lambda$ over which the supplier chooses $G_A$ and $Q_{G_A}^d>K_H$. Because $A$ faces higher default risk and financing costs, a decline in expected utilization erodes a larger fraction of its expected contribution per installed GPU before rent. As $\lambda$ rises, $A$ cuts its order and loses order share to $B$. The supplier still sells every GPU but expects to pay less on $A$'s guarantee.

Why can the supply chain gain as well? The supplier and $A$ together still pay $L$ per reservation in expectation. With every GPU already sold, $B$ can obtain more GPUs only at $A$'s expense. When $A$ is the smaller buyer, its cut leaves $B$ less to gain from another reservation. Provider $B$ then reserves less capacity even as it receives more GPUs. When $A$'s order share is sufficiently small, the rent savings at both providers and the shift of GPUs to the provider with lower default risk and financing costs can more than offset the revenue lost to weaker demand.

\textit{A Guarantee and Supply Chain Profit.} In the baseline, the supplier's chosen guarantee raises supply chain profit whenever $B$ receives at least as many GPUs in expectation as under $N$ (Proposition~\ref{cor:private-guarantee}(i)). Part~\textup{(ii)} shows why this conclusion can fail when providers compete for customers. Consider the case in the proof. The supplier chooses $G_A$, and $D_L<Q_N^d<Q_{G_A}^d<K_L$. Under both policies, $A$ is the smaller buyer and the supplier fills every order. The guarantee lowers $A$'s rent and induces it to order more. Why would $B$ expand as well?

In low demand, $B$ handles $D_Lq_B/Q$ units of work. Its marginal gain in work from increasing $q_B$ is $D_Lq_A/Q^2$. Because $q_A<q_B$, this gain rises with $A$'s order, holding $B$'s order fixed. Provider $B$ therefore expands to defend its share of the workload. Its order grows proportionally less than $A$'s, so it still loses some work to $A$ in low demand. In high demand, both sell more compute. If $B$'s gain in high demand outweighs its loss in low demand after weighting each by its probability, both providers sell more compute in expectation.

Yet $B$ earns less in this example. Expected revenue from high demand alone must fall short of expected rent and loan repayment on an additional GPU. Otherwise, the chance to win work in low demand would lead $B$ to keep expanding while every order is filled. Thus $B$'s additional sales in high demand cannot cover its extra costs, and its sales in low demand fall.

The supplier earns the same margin per GPU on additional sales to either provider while guaranteeing only $A$'s lease. For the supply chain, those GPUs add to rent and financing costs in both demand states but increase total compute sales only in high demand. In the case constructed in the proof, $B$'s loss outweighs the combined gains of $A$ and the supplier. Supply chain profit falls even though $B$ receives more GPUs than under $N$.

\subsection{The Supplier's Optimal GPU Discount Policy}\label{ec:discount-entry}

We return to the discount policy in Section~\ref{sec:instrument-choice}. Each provider can sell all the compute it produces, and the supplier offers no guarantees. For any given total order $Q_s$, expected GPU sales are fixed at $Q_s\mathcal F(Q_s)$. How should the supplier divide these sales between the providers to minimize its expenditure on discounts?

\begin{lemma}\label{lem:discount-adoption}
If $L\le\underline L_K$, the supplier offers no discount ($s^*=(0,0)$). For $L>\underline L_K$, there exist thresholds $h_D(L)\le h_2(L)$ for the margin per GPU and a unique rent cutoff $L_c\in(\bar L_K,m_B)$ given by \eqref{eq:discount-rent-cutoff}. At $L=L_c$, $h_D(L_c)=h_2(L_c)$.
\begin{enumerate}[\upshape(i)]
\item \textup{No discount.} If $h\le h_D(L)$, then $s^*=(0,0)$.
\item \textup{One provider.} If $h_D(L)<h\le h_2(L)$, only one provider receives a discount. This range may be empty. For $L<L_c$, the supplier discounts only $A$'s purchases, 
\[
 s_A^*=\frac{1}{1+\eta_A}\left(\frac{L}{\mathcal F(Q_{s^*})+\Pr(K>Q_{s^*})-L/m_B}-m_A\right).
\]
For $L>L_c$, the supplier discounts only $B$'s purchases,
\[
 s_B^*=\frac{1}{1+\eta_B}\left(\frac{L}{\Pr(K>Q_{s^*})}-m_B\right).
\]
\item \textup{Both providers.} If $h>h_2(L)$, the supplier offers
\[
 s_i^*=\frac{\sqrt{L[m_i+(1+\eta_i)\mu(Q_{s^*})]/\mathcal F(Q_{s^*})}-m_i}{1+\eta_i},\qquad i\in\{A,B\}.
\]
Here $\mu(Q_{s^*})$ is the common marginal discount expenditure per additional unit of expected deliveries to either provider, holding total orders fixed at $Q_{s^*}$.
\end{enumerate}
\end{lemma}

When the supplier discounts only one provider, it chooses the one for whom an additional sale costs less to induce. At lower rents ($L<L_c$), $A$ buys fewer GPUs at the posted price, so fewer existing purchases receive the price cut. Each dollar of discount also saves $A$ more in financing costs. Even for $\bar L_K\le L<L_c$, when $A$ would stay out at the posted price, inducing entry can cost less than expanding $B$'s purchases. As rent rises further, the discount required to attract $A$ grows and $B$ buys fewer GPUs at the posted price. Above $L_c$, expanding $B$'s purchases becomes the cheaper option.

A deeper discount applies to every GPU the recipient buys. As its purchases grow, inducing another sale through that provider becomes more expensive. Once $h>h_2(L)$, the supplier discounts both providers. If marginal discount expenditure differed across providers, the supplier could induce the same total sales at lower cost by shifting purchases toward the less costly provider.

\subsection{Proofs of the Supplementary Analysis}\label{ec:supplementary-proofs}

\phantomsection\label{proof:demand-orders}
\noindent\textbf{Proof of Lemma~\ref{lem:demand-orders}}\par\nobreak
For any policy $z$, \eqref{eq:demand-allocation} and \eqref{eq:spot-payoffs} give $\pi_i=q_i[v_i(Q)-(1-\rho_i z_i)L]$.
By the proof of Lemma~\ref{lem:baseline}, $q_i\mathcal F(Q)$ and $q_i\min\{D_L,Q\}/Q$ are concave in $q_i$.
Since $m_i-(1-\rho_i)\lambda p>0$, $\pi_i$ is concave in $q_i$.
For $Q<D_L$, $B$'s marginal profit is $m_B-(1-\rho_B z_B)L>0$, so $Q\ge D_L$ in equilibrium.

For $Q>D_L$, let $b_i(Q)=[m_i-(1-\rho_i)\lambda p]\Pr(K>Q)$.
Using $\frac{\mathrm d[Q\mathcal F(Q)]}{\mathrm dQ}=\Pr(K>Q)$ gives
\begin{equation}\label{eq:demand-value}
 \frac{\partial\pi_i}{\partial q_i}
 =\left(1-\frac{q_i}{Q}\right)v_i(Q)+\frac{q_i}{Q}b_i(Q)-(1-\rho_i z_i)L.
\end{equation}
Since $\mathcal F(Q)\ge\Pr(K>Q)$ and $D_L>0$, $v_i(Q)>b_i(Q)$.
By concavity, the equilibrium conditions are
\begin{equation}\label{eq:demand-marginal}
 \frac{q_i}{Q}=\frac{\max\{v_i(Q)-(1-\rho_i z_i)L,0\}}{v_i(Q)-b_i(Q)},\qquad
 \sum_{i\in\{A,B\}}\frac{q_i}{Q}=1.
\end{equation}
Solving for $L$ gives
\begin{equation}\label{eq:demand-inverse}
 L=\Phi_z(Q)=\max\left\{
 \max_{i\in\{A,B\}}\frac{b_i(Q)}{1-\rho_i z_i},\,
 \frac{v_A(Q)v_B(Q)-b_A(Q)b_B(Q)}
 {\sum_{i\ne j}(1-\rho_i z_i)[v_j(Q)-b_j(Q)]}
 \right\}.
\end{equation}

For $D_L<Q_1<Q_2$, since $\sum_{i\in\{A,B\}}\frac{q_i}{Q}=1$,
at least one provider active at $Q_2$ has a weakly larger share than at $Q_1$.
By \eqref{eq:demand-value}, its marginal contribution before rent cannot rise since $v_i>b_i$, $v_i$ decreases strictly and $b_i$ is nonincreasing. This contribution equals $(1-\rho_i z_i)\Phi_z(Q_2)$ at $Q_2$ and is at most $(1-\rho_i z_i)\Phi_z(Q_1)$ at $Q_1$.
Hence $\Phi_z(Q_2)\le\Phi_z(Q_1)$, with equality only if $i$ orders alone at both totals and $b_i(Q_1)=b_i(Q_2)>0$, which requires $Q_2\le K_L$.

Since $\Phi_z$ is continuous and tends to zero as $Q$ rises, \eqref{eq:demand-inverse} has a solution for $0<L<\Phi_z(D_L)=\lim_{Q\downarrow D_L}\Phi_z(Q)$.
For $Q>K_L$, any solution is unique.
Define
$ \underline L_D=\Phi_N(K_H),
 \bar L_D=\Phi_N(K_L).$
Strict monotonicity on $[K_L,K_H]$ gives $0<\underline L_D<\bar L_D$, and $\bar L_D<m_B$ since $v_i(K_L)<m_B$ for both providers.

\textit{(i)} For $L\le\underline L_D$, $Q_N^d\ge K_H$. Equation \eqref{eq:demand-inverse} gives $Q_N^d=K_H\underline L_D/L$.
Substitution in \eqref{eq:demand-marginal} gives the stated orders.
Since $D_L<\bar K$, $v_i(K_H)<m_i\bar K/K_H$, so $\underline L_D<\underline L_K$ by Lemma~\ref{lem:baseline}.

\textit{(ii)} For $\underline L_D<L<\bar L_D$, $K_L<Q_N^d<K_H$.
The orders follow from \eqref{eq:demand-marginal}.

\textit{(iii)} For $L>\bar L_D$, $Q_N^d<K_L$. Let $t_{i,z}(L)=1-[m_i-(1-\rho_i z_i)L]/[(1-\rho_i)\lambda p]$.
For $D_L<Q\le K_L$, $\mathcal F(Q)=\Pr(K>Q)=1$, so \eqref{eq:demand-marginal} reduces to $q_i/Q=\max\{1-Qt_{i,z}(L)/D_L,0\}$.
Since $L>\bar L_D\ge b_B(K_L)>b_A(K_L)$, both $t_{i,N}(L)>0$.
Thus if $Q_N^d>D_L$, neither share can equal one. Substituting both shares into $\sum_{i\in\{A,B\}}q_i/Q=1$ gives
\begin{equation}\label{eq:demand-order-rule}
 Q_N^d=\frac{D_L}{t_{A,N}(L)+t_{B,N}(L)},\qquad
 q_{i,N}^d=\frac{t_{j,N}(L)(Q_N^d)^2}{D_L},\quad j\ne i.
\end{equation}

At $Q=D_L$, the one-sided optimality conditions from \eqref{eq:demand-value} and concavity give $q_i\ge D_L\max\{1-t_{i,z}(L),0\}$ and $q_i=0$ if $(1-\rho_i z_i)L>m_i$.
If $\sum_{i\in\{A,B\}}D_L\max\{1-t_{i,z}(L),0\}\le D_L$, then $q_A=D_L\max\{1-t_{A,z}(L),0\}$ and $q_B=D_L-q_A$ satisfy both providers' conditions since $(1-\rho_B z_B)L<m_B$.
Thus $D_L$ is an equilibrium total if and only if $L\ge\Phi_z(D_L)$.
Under $N$ with $L>\bar L_D$, $L\ge\Phi_N(D_L)$ is equivalent to $t_{A,N}(L)+t_{B,N}(L)\ge1$. When this holds, \eqref{eq:demand-order-rule} rules out any equilibrium total above $D_L$.
At $Q_N^d=D_L$, $q_{B,N}^d=D_L-q_{A,N}^d$ and
\begin{equation}\label{eq:demand-floor-orders}
 D_L[1-t_{A,N}(L)]\le q_{A,N}^d\le D_Lt_{B,N}(L)\ \text{if }L\le m_A,\qquad
 q_{A,N}^d=0\ \text{if }L>m_A.
\end{equation}

\begin{samepage}
At $L=\bar L_D=\Phi_N(K_L)$, \eqref{eq:demand-marginal} and the conditions at $D_L$ give
\begin{equation}\label{eq:demand-upper-orders}
 (q_{A,N}^d,q_{B,N}^d)=
 \begin{cases}
  \dfrac{K_L^2}{D_L}\bigl(t_{B,N}(L),t_{A,N}(L)\bigr),
  &\text{if }t_{B,N}(L)>0,\\[5pt]
  (0,Q),\quad \max\{D_L,D_L/t_{A,N}(L)\}\le Q\le K_L,
  &\text{if }t_{B,N}(L)=0.
 \end{cases}
\end{equation}
Thus $K_L$ is the largest equilibrium total.\nobreak\hfill\Halmos
\end{samepage}

\medskip
\phantomsection\label{proof:demand-policy}
\noindent\textbf{Proof of Lemma~\ref{lem:demand-policy}}\par\nobreak
For each policy $z$, hold the selected procurement equilibrium fixed as $h\in(0,w]$ varies through production cost $c$.
By \eqref{eq:supplier}, $\pi_{S,z}^d=h\bar X_z^d-L\sum_{i\in\{A,B\}}\rho_i z_i q_{i,z}^d$.
If $L\le\underline L_D$, Lemma~\ref{lem:demand-orders}(i) gives $\bar X_N^d=\bar K$, so the supplier chooses $N$.

Suppose $L>\underline L_D$. If $\bar X_z^d\le \bar X_N^d$ for every $z\in\mathcal Z$, the supplier always chooses $N$, so set $h_0^d=h_{AB}^d=w$.
Otherwise, as in the proof of Proposition~\ref{prop:policy}, the supplier chooses $N$ if and only if $h\le h_0^d$, where
\[
 h_0^d=\min\left\{w,\min_{z\in\mathcal Z:\,\bar X_z^d>\bar X_N^d}
 \frac{L\sum_{i\in\{A,B\}}\rho_i z_i q_{i,z}^d}{\bar X_z^d-\bar X_N^d}\right\}.
\]

Suppose $\bar X_z^d>\bar X_{G_{AB}}^d$ for some $z$, so $D_L\le Q_{G_{AB}}^d<Q_z^d$.
Since shares sum to one under both policies, there exists \(i\) with \(q_{i,z}^d>0\) such that
$\frac{q_{i,G_{AB}}^d}{Q_{G_{AB}}^d}
\le\frac{q_{i,z}^d}{Q_z^d}.$
Provider $i$'s marginal profit is zero under $z$ and nonpositive under $G_{AB}$, using the right derivative if $Q_{G_{AB}}^d=D_L$.

By \eqref{eq:demand-value}, $i$'s marginal profit cannot decrease 
under $G_{AB}$ and must therefore remain zero.
This requires $i$ to order alone under both policies, $z=G_i$, 
and $\Pr(K>Q_{G_{AB}}^d)=\Pr(K>Q_{G_i}^d)>0$.
Hence $Q_{G_i}^d\le K_L$ and $\pi_{S,k}^d=(h-\rho_i L)Q_k^d$ for $k\in\{G_i,G_{AB}\}$.
If $h\le\rho_i L$, then $\pi_{S,N}^d>0\ge\pi_{S,G_{AB}}^d$.
If $h>\rho_i L$, then $\pi_{S,G_i}^d>\pi_{S,G_{AB}}^d$.
Thus the supplier never chooses $G_{AB}$, so set $h_{AB}^d=w$.

Now suppose $\bar X_{G_{AB}}^d\ge\bar X_z^d$ for every $z$.
If $\bar X_z^d=\bar X_{G_{AB}}^d$ and $\pi_{S,z}^d\ge\pi_{S,G_{AB}}^d$ for some $z\ne G_{AB}$, again set $h_{AB}^d=w$.
Otherwise, comparing $G_{AB}$ with policies that sell fewer GPUs gives
\[
 h_{AB}^d=\min\left\{w,\max_{z\in\mathcal Z:\,\bar X_z^d<\bar X_{G_{AB}}^d}
 \frac{L\sum_{i\in\{A,B\}}\rho_i(q_{i,G_{AB}}^d-z_i q_{i,z}^d)}
 {\bar X_{G_{AB}}^d-\bar X_z^d}\right\}.
\]
In this case, the comparison between $N$ and $G_{AB}$ enters both thresholds, so $h_0^d\le h_{AB}^d$.
The supplier chooses $G_{AB}$ if and only if $h>h_{AB}^d$.

For $h_0^d<h\le h_{AB}^d$, only $G_A$ and $G_B$ remain. Comparing their profits in \eqref{eq:supplier} gives \textup{(ii)}. \hfill\Halmos

\medskip
\noindent\phantomsection\label{proof:demand-profit}%
\textbf{Proof of Corollary~\ref{prop:demand-profit}}\par\nobreak
\textit{(i)} Fix $z$. For $Q>D_L$, lowering $\lambda$ strictly raises each active provider's marginal profit by \eqref{eq:demand-value}, as $\mathcal F(Q)>D_L/Q$ and a sole buyer requires $Q<K_H$.
If $Q$ fell, some initially active provider's share would not rise, leaving positive marginal profit (Lemma~\ref{lem:demand-orders}). Thus $Q_z^d$ and $\bar X_z^d$ weakly decrease in $\lambda$.

First take $\rho_A=\rho_B=\rho\in(0,1)$. Fix $m_A$ and $\lambda p$ with $m_A>(1-\rho)\lambda p>0$ and choose $v_A(K_H)<L<v_A(K_H)/(1-\rho)$.
By \eqref{eq:demand-inverse}, $\lim_{m_B\to\infty}\Phi_z(K_H)=v_A(K_H)/(1-\rho z_A)$.
For large $m_B$, $b_B(K_L)>L$, so all totals are unique and $\max\{Q_N^d,Q_{G_B}^d\}<K_H<Q_{G_A}^d<Q_{G_{AB}}^d$.
Only $G_A$ and $G_{AB}$ sell $\bar K$ in expectation, and $G_A$ covers fewer reservations. Thus $\pi_{S,G_A}^d>\max_{z\ne G_A}\pi_{S,z}^d$ for sufficiently large $h$ by \eqref{eq:supplier}.
Choose $w>h$ and $\eta_B\ge0$, set $p=[m_B+(1+\eta_B)w]/(1-\rho)$ and $\eta_A=\eta_B+(m_B-m_A)/w$, and keep $\lambda p$ fixed. By \eqref{eq:demand-marginal},
\begin{equation}\label{eq:demand-profit-foc}
 LQ_{G_A}^d=K_H\left[\frac{1-\rho}{v_A(K_H)}+\frac{1}{v_B(K_H)}\right]^{-1},\qquad
 \frac{q_{A,G_A}^d}{Q_{G_A}^d}=\frac{LQ_{G_A}^d}{K_Hv_B(K_H)}.
\end{equation}
As $\lambda$ alone rises, $v_A(K_H)$ and $v_A(K_H)/v_B(K_H)$ fall. By \eqref{eq:demand-profit-foc}, $q_{A,G_A}^d$ falls, so $\pi_{S,G_A}^d=h\bar K-\rho Lq_{A,G_A}^d$ rises.
Differentiating $W_{G_A}^d=h\bar K+K_H[v_A(K_H)+v_B(K_H)]-(3-\rho)LQ_{G_A}^d$ using \eqref{eq:demand-profit-foc} gives
$\lim\limits_{m_B\to\infty}\!\frac{1}{p(\bar K-D_L)}\frac{\mathrm d W_{G_A}^d}{\mathrm d\lambda}\!=1+\rho>0.$
For large finite $m_B$, these strict inequalities persist by continuity on an open set with $\rho_A>\rho_B$.

\textit{(ii)} Let $u_i=L+(1+\eta_i)w-(1-\lambda)p$. For $0<L<\min\{w,(1-\lambda)p-w,\lambda p/2\}$, choose $\eta_i$ so that $0<3u_B<u_A<L$, then take $u_B<h<2u_B$ and $0<D_L/K_L<(u_A+u_B)/(\lambda p)<1$.

Fix $\rho_B/\rho_A\in(0,1)$ and take $\rho_A>0$ sufficiently small. Then $m_i>\lambda p$ since $u_i<L$.
As $\lim_{\rho_A\downarrow0}t_{i,z}(L)=u_i/(\lambda p)$, the argument for \eqref{eq:demand-order-rule} gives, for every $z$,
$D_L<Q_z^d=D_L/\sum_i t_{i,z}(L)<K_L$ and $\bar x_{i,z}^d=q_{i,z}^d=t_{j,z}(L)(Q_z^d)^2/D_L$ for $j\ne i$.
Thus
$\displaystyle\frac{1}{Q_N^d}-\frac{1}{Q_z^d}=\frac{L}{\lambda pD_L}\;\sum_i\;\frac{\rho_i z_i}{1-\rho_i}.$
By \eqref{eq:supplier},
$\lim_{\rho_A\downarrow0}\frac{\pi_{S,z}^d-\pi_{S,N}^d}{\rho_A LQ_N^d}
=\frac{z_A(h-u_B)+(\rho_B/\rho_A)z_B(h-u_A)}{u_A+u_B}$.
Since $u_B<h<u_A$, $\pi_{S,G_A}^d>\max_{z\ne G_A}\pi_{S,z}^d$.

Let $\Delta$ denote the change from $N$ to $G_A$. Thus $\Delta Q^d>0$.
Since $t_{B,G_A}(L)=t_{B,N}(L)$, $\lim_{\rho_A\downarrow0}\frac{\Delta q_A^d}{\Delta Q^d}=\frac{2u_B}{u_A+u_B}\in\bigl(\frac{u_B}{u_A-u_B},\frac12\bigr)$.
Both orders rise and $A$ gains share, so $\Delta\E[y_A^d]>0$.
By \eqref{eq:demand-allocation}, $\Delta\E[y_B^d]=(1-\lambda)\Delta q_B^d-\lambda t_{B,N}(L)\Delta Q^d>0$ since $\Delta q_B^d>\Delta Q^d/2$ and $(1-\lambda)p>2u_B$.
Thus \eqref{eq:spot-payoffs} gives $\Delta\pi_B^d<-u_B\Delta q_B^d<0$.
Since $\sum_i\Delta\E[y_i^d]=(1-\lambda)\Delta Q^d$, \eqref{eq:supplier} and \eqref{eq:spot-payoffs} give
$\Delta W^d<h\Delta Q^d-\sum_i u_i\Delta q_i^d<(h-2u_B)\Delta Q^d<0$. \hfill\Halmos

\medskip
\noindent\textbf{Proof of Lemma~\ref{lem:discount-adoption}}\par\nobreak
\textit{(i)} If $L\le\underline L_K$, $\bar X_N=\bar K$ and $s^*=(0,0)$.
Otherwise $Q_N<K_H$ and $q_{B,N}>0$, so discounting $B$ raises sales.
By \eqref{eq:discount-profit-gain}, $s^*=(0,0)$ if and only if $h\le h_D(L)=\inf_{\substack{s\in[0,w]^2\\\bar X_s>\bar X_N}}
\frac{\sum_i s_i\bar x_{i,s}}{\bar X_s-\bar X_N}$.

\textit{(ii)} By \eqref{eq:appKKT} and the proof of Proposition~\ref{prop:guarantee}(i), orders are unique, continuous in $s$, and satisfy
\begin{equation}\label{eq:discount-procurement}
 -q_{i,s}\left.\frac{\mathrm d\mathcal F(Q)}{\mathrm dQ}\right|_{Q=Q_s}
 =\max\left\{\mathcal F(Q_s)-\frac{L}{m_i+(1+\eta_i)s_i},0\right\}.
\end{equation}
For $h>h_D(L)$, $Q_{s^*}>Q_N$. 
By \eqref{eq:rival-response}, $Q_{s^*}\le K_H$.
Otherwise, the supplier could reduce discount expenditure without sacrificing profitable sales.
Also, $s_i^*>0$ requires $s_i^*<h$ and $\bar x_{i,s^*}>0$.
Since $\frac{\partial\pi_{S,s}}{\partial h}=\bar X_s$ for each $s$ and sales increase strictly up to $K_H$, both $\bar X_{s^*}$ and $Q_{s^*}$ are nondecreasing in $h$.

At fixed $Q$, minimize $\sum_i s_i\bar x_i$ subject to $\sum_i\bar x_i=Q\mathcal F(Q)$.
For each provider $i$, define
\[
 \mu_i=
 \begin{cases}
 \dfrac{\mathcal F(Q)[m_i+(1+\eta_i)s_i]^2/L-m_i}{1+\eta_i}, & \bar x_i>0,\\[5pt]
 \dfrac{L/\mathcal F(Q)-m_i}{1+\eta_i}, & \bar x_i=0.
 \end{cases}
\]
By \eqref{eq:discount-procurement}, $\mu_i$ is the marginal discount expenditure for an active provider and the entry threshold for an inactive provider.
It increases strictly in $\bar x_i$.
With only $i$ discounted, optimality requires $\mu_i\le\mu_j$.
If entry is infeasible, this follows from $\mu_j\ge w\ge h$ and
the supplier's first-order condition $(h-\mu_i)\Pr(K>Q)=Q\mathcal F(Q)\left.\frac{\partial s_i}{\partial Q}\right|_{\bar x_i}>0$ by \eqref{eq:rival-response}.
If $i=A$, $B$ orders, since otherwise \eqref{eq:margin} and $s_A^*<w$ imply $\mu_B<s_A^*<\mu_A$.
If $i=B$, $A$ stays out, since otherwise $m_B>m_A$ and $\eta_B<\eta_A$ imply $\mu_B>\mu_A$.

With only $i$ discounted, \eqref{eq:discount-procurement} gives $m_i+(1+\eta_i)s_i=L/[\mathcal F(Q)R_i(Q)]$.
As $\mathcal F(Q)$ and $R_i(Q)$ decrease in $Q$, $\mu_A-\mu_B$ increases strictly for $i=A$.
For $i=B$, $\mathcal F(Q)[\mu_B-\mu_A]$ also increases strictly since $m_B/(1+\eta_B)>m_A/(1+\eta_A)$.
Thus both discounts remain positive once adopted.
For $L\ne L_c$, let $h_2(L)=\inf\{h:s_A^*s_B^*>0\}$, with $\inf\varnothing=+\infty$.
By continuity and the tie-breaking rule, exactly one provider
receives a discount for $h_D(L)<h\le h_2(L)$.

Discounting only $B$ requires $L>\bar L_K$, since
$\mu_B>\mu_A=0$ at $A$'s exit. 
For $L\ge\bar L_K$, $q_{A,N}=0$, so $\mu_A=\mu_B$ at $Q_N$ if and only if
\begin{equation}\label{eq:discount-rent-cutoff}
 \frac{L/\mathcal F(Q_N)-m_A}{1+\eta_A}
 =\frac{m_B}{1+\eta_B}\left(\frac{m_B\mathcal F(Q_N)}{L}-1\right).
\end{equation}
As $L/\mathcal F(Q_N)$ increases strictly from $m_A$ toward $m_B$ by Lemma~\ref{lem:baseline}, \eqref{eq:discount-rent-cutoff} uniquely defines $L_c$.

If $L<L_c$, only $A$ receives a discount, and summing \eqref{eq:discount-procurement} over both active providers gives $s_A^*$.
If $L>L_c$, only $B$ receives a discount, and \eqref{eq:discount-procurement} with $q_{B,s^*}=Q_{s^*}$ gives $s_B^*$.
At $L=L_c$, neither single discount is optimal above $Q_N$, so we take $h_2(L_c)=h_D(L_c)$ even if $h_D(L_c)\ge w$.

\textit{(iii)} For $h>h_2(L)$, both discounts are positive. Solving $\mu_A=\mu_B=\mu(Q_{s^*})$ gives the stated discounts. \hfill\Halmos

\medskip
\section{Proofs of Statements in the Main Text}\label{app:proofs}

\noindent \textbf{Proof of Lemma \ref{lem:baseline}}\par\nobreak
For $Q>0$, let $\bar{X}(Q)=\E[\min\{K,Q\}]$. By \eqref{allocation_q},
\begin{equation}\label{eq:appF}
\mathcal F(Q)=\frac{\bar{X}(Q)}{Q}
=\begin{cases}
1,&0<Q\le K_L,\\
1-\dfrac{(Q-K_L)^2}{2Q(K_H-K_L)},&K_L<Q<K_H,\\
\bar K/Q,&Q\ge K_H.
\end{cases}
\end{equation}
For fixed $K$ and $q_j$,
$\frac{\partial x_i}{\partial q_i}=1\ (Q<K),\quad \frac{\partial x_i}{\partial q_i}=Kq_j/Q^2\ (Q>K).$
At $Q=K$, the right derivative of $x_i$ with respect to $q_i$ is $q_j/K\le 1$.
For $Q>K$, $\frac{\partial x_i}{\partial q_i}$ is nonincreasing in $q_i$, so $x_i$ and hence
expected profit $\pi_i$ are concave in $q_i$.
Under $N$, an extra reservation earns $B$ a marginal profit of $m_B-L>0$ for $0\le Q\le K_L$. Thus $Q_N>K_L$. For $Q>K_L$,
\begin{equation}\label{eq:appg}
\frac{\mathrm d \mathcal{F}(Q)}{\mathrm d Q}=
\begin{cases}
-\dfrac{1-K_L^2/Q^2}{2(K_H-K_L)},&K_L<Q<K_H,\\[3pt]
-\bar K/Q^2,&Q\ge K_H.
\end{cases}
\end{equation}
Under $N$, differentiating \eqref{eq:buyer} with respect to $q_i$ gives
$\frac{\partial\pi_i}{\partial q_i}=m_i\bigl[\mathcal{F}(Q)+q_i \frac{\mathrm d \mathcal{F}(Q)}{\mathrm d Q}\bigr]-L.$
At equilibrium, this condition and $q_i\ge0$ imply
\begin{equation}\label{eq:appKKT}
 -q_{i,N}\left.\frac{\mathrm d\mathcal F(Q)}{\mathrm dQ}\right|_{Q=Q_N}
 =\max\left\{\mathcal F(Q_N)-\frac{L}{m_i},0\right\}.
\end{equation}
Thus $\pi_{i,N}=m_i q_{i,N}\max\{\mathcal F(Q_N)-L/m_i,0\}$. Since $L/m_B<L/m_A$ and $Q_N>K_L$, \eqref{eq:appKKT} gives $q_{B,N}>q_{A,N}$.

If $B$ orders alone, $\Pr(K>Q_N)=L/m_B$ and $\mathcal F(Q_N)\le L/m_A$.

If both
order, summing \eqref{eq:appKKT}
and using $\mathcal F(Q)+Q\frac{\mathrm d\mathcal F(Q)}{\mathrm dQ}=\Pr(K>Q)$ gives $\mathcal F(Q_N)+\Pr(K>Q_N)=L/m_A+L/m_B$,
with $\mathcal F(Q_N)>L/m_A$.
Since $m_A<m_B$ and $\Pr(K>Q_N)<\mathcal F(Q_N)$,
\begin{equation}\label{eq:appPhi}
 L=\max\left\{m_B\Pr(K>Q_N),\,
 \frac{m_A m_B}{m_A+m_B}\bigl[\mathcal F(Q_N)+\Pr(K>Q_N)\bigr]\right\}
 <m_B\mathcal F(Q_N).
\end{equation}
By \eqref{eq:appF}, $\max\left\{m_B\Pr(K>Q_N),\,
 \frac{m_A m_B}{m_A+m_B}\bigl[\mathcal F(Q_N)+\Pr(K>Q_N)\bigr]\right\}$
falls continuously and strictly from $m_B$ to zero as $Q_N$ rises from $K_L$ to $\infty$.
Hence $Q_N$ is unique, continuous, and strictly decreasing in $L$.
The orders in \eqref{eq:appKKT} are continuous in
$L$, sum to $Q_N$ by \eqref{eq:appPhi}, and are best responses by concavity.

When $B$ orders alone, $Q_N=q_{B,N}$ and $\Pr(K>Q_N)=L/m_B$, so
\begin{equation}\label{eq:appsolo}
 Q_N=K_H-(K_H-K_L)\frac{L}{m_B}.
\end{equation}

When both providers order, \eqref{eq:appPhi} gives $\mathcal F(Q_N)+\Pr(K>Q_N)=L/m_A+L/m_B$.
For $Q_N\ge K_H$, this reduces to
\begin{equation}\label{eq:appfull}
 Q_N=\frac{\bar K m_A m_B}{L(m_A+m_B)}.
\end{equation}
By \eqref{eq:appKKT}, $q_{i,N}/Q_N=m_i/(m_A+m_B)$.
If both providers order and $K_L<Q_N<K_H$, \eqref{eq:appg} and \eqref{eq:appKKT} give
$ q_{i,N}=\frac{Q_N}{2}+\frac{(K_H-K_L)L}{1-(K_L/Q_N)^2}
 \left(\frac{1}{m_j}-\frac{1}{m_i}\right), j\ne i.$
Substituting \eqref{eq:appF} into the equilibrium condition for two active providers in \eqref{eq:appPhi} gives the corresponding total order
\begin{equation}\label{eq:apppartial}
Q_{N}=\frac{1}{3}\left[
2K_H-(K_H-K_L)L\left(\frac{1}{m_A}+\frac{1}{m_B}\right)
+\sqrt{\left[2K_H-(K_H-K_L)L\left(\frac{1}{m_A}+\frac{1}{m_B}\right)\right]^2-3K_L^2}
\right].
\end{equation}

Setting $Q_N=K_H$ in \eqref{eq:appfull} gives $\underline L_K=\frac{\bar K m_A m_B}{K_H(m_A+m_B)}.$

$\bar L_K$ is the rent at which $A$ stops ordering. At $B$'s best response to
$q_A=0$ in \eqref{eq:appsolo}, the return on $A$'s first reservation is
\[
 \left.\frac{\partial\pi_A}{\partial q_A}\right|_{q_A=0,\,q_B=K_H-(K_H-K_L)L/m_B}
 =m_A\mathcal F\!\left(K_H-(K_H-K_L)L/m_B\right)-L.
\]
At $q_A=0$, $A$'s marginal profit is positive at $L=0$ and negative at $L=m_A$. For $0<L<m_B$, \eqref{eq:appg} gives
\[
 \frac{\mathrm d}{\mathrm dL}\left[m_A\mathcal F\!\left(K_H-(K_H-K_L)L/m_B\right)-L\right]
 =\frac{m_A}{2m_B}\left[1-\frac{K_L^2}{(K_H-(K_H-K_L)L/m_B)^2}\right]-1<0.
\]
Thus $q_{A,N}=0$ if and only if $L\ge\bar L_K$, where
$\bar L_K
=2\bar K m_A/
(K_H+\sqrt{K_L^2+(K_H^2-K_L^2)(1-m_A/m_B)^2}).$

At $L=\bar L_K$, \eqref{eq:appsolo} gives $Q_N<K_H$. Since $Q_N$ decreases strictly in $L$, we obtain
$0<\underline L_K<\bar L_K<m_A$ and the three stated regimes.

We next examine how equilibrium orders and expected deliveries vary with $L$.
In \textup{(i)}, \eqref{eq:appfull} and the fixed order shares imply that $q_{i,N}$ decreases strictly in $L$ while $\bar x_{i,N}$ remains constant.

In (ii), \eqref{eq:appPhi} and \eqref{eq:appg} give
\[
\frac{\mathrm{d}Q_{N}}{\mathrm{d}L}
=-\frac{2(K_H-K_L)Q_{N}^2}{3Q_{N}^2-K_L^2}
\left(\frac{1}{m_A}+\frac{1}{m_B}\right)<0,\qquad
\frac{\mathrm{d}\bar{X}_{N}}{\mathrm{d}L}
=\frac{K_H-Q_{N}}{K_H-K_L}\frac{\mathrm{d}Q_{N}}{\mathrm{d}L}<0.
\]
Subtracting the two conditions in \eqref{eq:appKKT} gives
\[
\left(\frac{q_{B,N}}{Q_{N}}-\frac{q_{A,N}}{Q_{N}}\right)
\frac{Q_{N}-K_L^2/Q_{N}}{2(K_H-K_L)}
=L\left(\frac{1}{m_A}-\frac{1}{m_B}\right).
\]
Since $\frac{\mathrm d Q_N}{\mathrm d L}<0$ and $m_A<m_B$,
\[
 \frac{\mathrm d}{\mathrm dL}\left(\frac{q_{B,N}}{Q_N}\right)
 =-\frac{\mathrm d}{\mathrm dL}\left(\frac{q_{A,N}}{Q_N}\right)
 =(K_H-K_L)\left(\frac1{m_A}-\frac1{m_B}\right)
 \frac{\mathrm d}{\mathrm dL}\left(\frac{L}{Q_N-K_L^2/Q_N}\right)>0.
\]
Provider $A$'s share, total orders, and expected sales all fall, so $\frac{\mathrm d q_{A,N}}{\mathrm d L}<0$ and $\frac{\mathrm d\bar{x}_{A,N}}{\mathrm d L}<0$. Provider $B$'s order share $q_{B,N}/Q_N$ increases strictly.

At $L=\underline L_K$,
$Q_N=K_H$ and $\bar X_N=\bar K$.
Since $\Pr(K>K_H)=0$,
$\left.\frac{\mathrm{d}\bar{x}_{B,N}}{\mathrm{d}L}\right|_{L=\underline L_K^+}=\bar K\left.\frac{\mathrm{d}}{\mathrm{d}L}\left(\frac{q_{B,N}}{Q_{N}}\right)\right|_{L=\underline L_K^+}>0.$
By continuity, $\frac{\mathrm d\bar{x}_{B,N}}{\mathrm dL}>0$ on an interval immediately above $\underline L_K$.

Moreover, differentiating $q_{B,N}$ in Lemma~\ref{lem:baseline}(ii)
with respect to $L$ gives
$\left.\frac{\mathrm d q_{B,N}}{\mathrm dL}\right|_{L=\underline L_K^+}<0$
if $m_B/m_A<2K_H^2/(K_H^2+K_L^2)$.
Under this condition, $B$'s expected deliveries rise even
as its order falls just above $\underline L_K$.

Combine \eqref{eq:appg} and \eqref{eq:appKKT}
to obtain
\[
 \left.\frac{\partial\bar{x}_B}{\partial q_B}\right|_{q_A=q_{A,N},\,q_B=q_{B,N}}
 =\mathcal F(Q_N)-q_{B,N}\frac{1-K_L^2/Q_N^2}{2(K_H-K_L)}
 =\frac{L}{m_B}.
\]
Differentiating with respect to $L$ and substituting for $\frac{\mathrm dQ_N}{\mathrm dL}$ gives
\[
\frac{\mathrm d q_{B,N}}{\mathrm d L}=
\frac{2(K_H-K_L)Q_{N}^2}{3Q_{N}^2-K_L^2}
\left[\frac{1}{m_A}-\frac{2}{m_B}
+\frac{2K_L^2}{Q_{N}(Q_{N}^2-K_L^2)}
 \left(\frac{q_{B,N}}{m_A}-\frac{q_{A,N}}{m_B}\right)\right].
\]
If $m_B\ge2m_A$, then $q_{B,N}>q_{A,N}$ implies $\frac{\mathrm d q_{B,N}}{\mathrm d L}>0$. Since $\mathcal F(Q_N)$ increases in $L$, $\frac{\mathrm d\bar{x}_{B,N}}{\mathrm d L}>0$.

In \textup{(iii)}, $q_{A,N}=0$. Then \eqref{eq:appF} and \eqref{eq:appsolo} give $\frac{\mathrm d q_{B,N}}{\mathrm d L}=-(K_H-K_L)/m_B<0$ and $\frac{\mathrm d\bar{x}_{B,N}}{\mathrm d L}=-(K_H-K_L)L/m_B^2<0$, with right derivatives at $L=\bar L_K$.\hfill\Halmos

\medskip
\noindent \textbf{Proof of Proposition~\ref{prop:guarantee}}\par\nobreak
\textit{(i)} Since $L<m_B$, $Q_z>K_L$. Replacing $L$ by $(1-\rho_i z_i)L$ for provider $i$ in \eqref{eq:appKKT} gives
\begin{equation}\label{eq:guarantee-kkt}
 -q_{i,z}\left.\frac{\mathrm d\mathcal F(Q)}{\mathrm dQ}\right|_{Q=Q_z}
 =\max\left\{\mathcal F(Q_z)-\frac{(1-\rho_i z_i)L}{m_i},0\right\}.
\end{equation}
If only one provider orders, it can be either $A$ or $B$.
Following the argument in the proof of Lemma~\ref{lem:baseline}, we obtain from \eqref{eq:guarantee-kkt}
\begin{equation}\label{eq:guarantee-root}
 L=\max\left\{
 \max_{i\in\{A,B\}}\frac{m_i\Pr(K>Q_z)}{1-\rho_i z_i},\,
 \frac{\mathcal F(Q_z)+\Pr(K>Q_z)}{\sum_{i\in\{A,B\}}(1-\rho_i z_i)/m_i}
 \right\}.
\end{equation}
Equilibrium orders are unique and continuous in
the two expected rents.

Moving from $N$ to $G_i$ reduces $i$'s expected rent from
$L$ to $(1-\rho_i)L$, leaving $j$'s expected rent unchanged.
For fixed $Q>K_L$ and $z_j$, the right-hand side of \eqref{eq:guarantee-root} weakly increases as $z_i$ changes from $0$ to $1$.
Since it is strictly decreasing in $Q$ under each policy, $Q_{G_i}\ge Q_N$.

If $q_{i,G_i}=0$, removing $i$'s guarantee leaves both
providers' orders unchanged, so $Q_{G_i}=Q_N$.
Conversely, if $Q_{G_i}=Q_N$, \eqref{eq:guarantee-kkt}
implies $q_{j,G_i}=q_{j,N}$ and hence $q_{i,G_i}=q_{i,N}$.
Since $i$'s expected rent differs across the two policies,
its common order must be zero.
Thus $Q_{G_i}>Q_N$ if and only if $q_{i,G_i}>0$.

Applying the same argument to $j$ with $z_i=1$ gives
$Q_{G_{AB}}\ge Q_{G_i}$. Since expected sales
$\bar X(Q)=\E[\min\{K,Q\}]$ are nondecreasing in $Q$, we obtain
$Q_{G_{AB}}\ge Q_{G_i}\ge Q_N,\quad \bar{X}_{G_{AB}}\ge\bar{X}_{G_i}\ge\bar{X}_N,$
and $\bar{X}_{G_i}>\bar{X}_N$ if and only if $q_{i,G_i}>0$ and $Q_N<K_H$.

At fixed $z_j$, \eqref{eq:rival-response} below applies with $(1-\rho_j z_j)L$ in place of $L$.
As $Q_z$ rises, $j$'s share and expected deliveries fall until exit and remain zero thereafter, so $i$'s share and expected deliveries are nondecreasing.
Provider $j$'s profit falls until exit because its profit per expected delivery, $m_j-(1-\rho_j z_j)L/\mathcal F(Q_z)$, also falls.
By \eqref{eq:buyer}, \eqref{eq:appg}, and \eqref{eq:guarantee-kkt}, $\pi_{i,z}=m_i(q_{i,z}/Q_z)^2[\min\{Q_z,K_H\}^2-K_L^2]/[2(K_H-K_L)]$ is nondecreasing.

\textit{(ii)} Under both $N$ and $G_i$, $j$'s expected rent is $L$.
View $q_j$ as a function of $Q$ defined by \eqref{eq:guarantee-kkt}.
For $q_j>0$, \eqref{eq:appg} and \eqref{eq:guarantee-kkt} give
\begin{equation}\label{eq:rival-response}
\begin{aligned}
 \frac{\mathrm{d}q_j}{\mathrm{d}Q}
 &=-1-\frac{2K_L^2q_j}{Q(Q^2-K_L^2)}<-1, && K_L<Q<K_H,\\
 \frac{q_j}{Q}
 &=1-\frac{LQ}{m_j\bar K}, && Q\ge K_H.
\end{aligned}
\end{equation}

Suppose now that both providers order under $G_i$. By (i), $Q_{G_i}>Q_N$ and $q_j>0$ throughout $[Q_N,Q_{G_i}]$.
Fix $K$ and let $X=\min\{K,Q\}$ denote realized sales.
If $Q<K$, the allocation rule gives $X=Q$ and $x_j=q_j$.
By \eqref{eq:rival-response}, the decrease in $j$'s deliveries exceeds the increase in total sales.
For $Q>K$, total sales remain at $X=K$, while
$j$'s deliveries $x_j=Kq_j/Q$ decrease strictly in $Q$.

Since both $X$ and $x_j$ are continuous at $Q=K$, we have
$x_{j,N}-x_{j,G_i}>X_{G_i}-X_N$ for every realization of $K$.
Thus more than half of $i$'s additional deliveries come from $j$.
Taking expectations gives
$ \bar{x}_{j,N}-\bar{x}_{j,G_i}>\bar{X}_{G_i}-\bar{X}_N\ge0.$
\hfill\Halmos

\medskip
\noindent \textbf{Proof of Proposition~\ref{prop:policy}}\par\nobreak
For each policy $z$, varying $h\in(0,w]$ through production cost $c$ while holding all other primitives fixed leaves orders and deliveries unchanged.
By \eqref{eq:supplier}, $\pi_{S,z}=h\bar X_z-L\sum_{i\in\{A,B\}}\rho_i z_i q_{i,z}$. By Proposition~\ref{prop:guarantee},
$\bar{X}_{N}\le \min\{\bar{X}_{G_A},\bar{X}_{G_B}\}\le \max\{\bar{X}_{G_A},\bar{X}_{G_B}\}\le \bar{X}_{G_{AB}}.$
If $L\le\underline L_K$,
every policy sells $\bar K$ in expectation, so the supplier chooses $N$.

If $L>\underline L_K$, then $Q_N<K_H$ and $B$ orders under $G_B$, so $\bar X_{G_B}>\bar X_N$.
The lowest margin at which a policy with higher sales matches the supplier's profit under $N$ is
\begin{equation}\label{eq:adoption-threshold}
h_0(L)=\min_{z\in\mathcal Z:\,\bar{X}_z>\bar{X}_N}
\frac{L\sum_{i\in\{A,B\}}\rho_i z_i q_{i,z}}{\bar{X}_{z}-\bar{X}_{N}}.
\end{equation}
The supplier chooses $N$ for $h\le h_0(L)$ and guarantees
at least one lease for $h>h_0(L)$, with ties at $h_0(L)$
resolved in favor of $N$.

If $\bar X_{G_i}=\bar X_{G_{AB}}$ and $\pi_{S,G_i}\ge\pi_{S,G_{AB}}$ for some $i\in\{A,B\}$,
the supplier never chooses $G_{AB}$, so we set
$h_{AB}(L)=+\infty$.
Otherwise, $G_{AB}$ yields strictly higher profit than any single guarantee with the same sales. Comparing $G_{AB}$ with policies that sell fewer GPUs gives the finite threshold
\begin{equation}\label{eq:guarantee-both-threshold}
h_{AB}(L)=
\max_{z\in\mathcal Z:\,\bar X_z<\bar X_{G_{AB}}}
\frac{L\sum_{i\in\{A,B\}}\rho_i
\bigl(q_{i,G_{AB}}-z_i q_{i,z}\bigr)}
{\bar X_{G_{AB}}-\bar X_z}.
\end{equation}
When $h_{AB}(L)$ is finite, the comparison of $G_{AB}$ with $N$ enters both thresholds, so $h_0(L)\le h_{AB}(L)$.
The supplier chooses $G_{AB}$ if and only if $h>h_{AB}(L)$.

For $h_0(L)<h\le h_{AB}(L)$, the supplier guarantees exactly one lease. Comparing the two single guarantees gives
$\pi_{S,G_A}-\pi_{S,G_B}
=h(\bar X_{G_A}-\bar X_{G_B})
-L(\rho_Aq_{A,G_A}-\rho_Bq_{B,G_B}).$
We first determine the sign of $\bar X_{G_A}-\bar X_{G_B}$.
\begin{enumerate}[(a)]
  \item
Suppose both providers order under $G_B$.
By \eqref{eq:guarantee-kkt} and $\rho_A/m_A>\rho_B/m_B$,
\[
\begin{aligned}
\mathcal{F}(Q_{G_A})+\Pr(K>Q_{G_A})
\le \frac{(1-\rho_A)L}{m_A}+\frac{L}{m_B}
< \frac{L}{m_A}+\frac{(1-\rho_B)L}{m_B}
= \mathcal{F}(Q_{G_B})+\Pr(K>Q_{G_B}).
\end{aligned}
\]
Since $\mathcal{F}(Q)+\Pr(K>Q)$ strictly decreases for $Q>K_L$, we have $Q_{G_A}>Q_{G_B}$ and hence $\bar{X}_{G_A}\ge \bar{X}_{G_B}$.

\item Suppose now that only $B$ orders under $G_B$.
By \eqref{eq:appsolo}, with $L$ replaced by $(1-\rho_B)L$,
$Q_{G_B}=q_{B,G_B}\in(K_L,K_H)$ and
$m_B\Pr(K>Q_{G_B})=(1-\rho_B)L.$
By \eqref{eq:margin},
\[
\max\left\{\frac{m_A}{1-\rho_A},m_B\right\}
\Pr(K>Q_{G_B})
<\frac{m_B}{1-\rho_B}\Pr(K>Q_{G_B})=L.
\]
Since expected sales strictly increase in $Q$ below $K_H$
and the right-hand side of \eqref{eq:guarantee-root}
strictly decreases for $Q>K_L$, we have
\[
\begin{aligned}
\bar X_{G_B}>\bar X_{G_A}
\iff Q_{G_B}>Q_{G_A}
\iff
\frac{\mathcal F(Q_{G_B})+\Pr(K>Q_{G_B})}
{(1-\rho_A)/m_A+1/m_B}<L.
\end{aligned}
\]
Substituting $Q_{G_B}$ from \eqref{eq:appsolo} gives
\begin{equation}\label{eq:appLhat}
\mathcal F\left(K_H-(K_H-K_L)
\frac{(1-\rho_B)L}{m_B}\right)
<L\left(\frac{1-\rho_A}{m_A}+\frac{\rho_B}{m_B}\right).
\end{equation}
Since the right-hand side is strictly below $L/m_A$,
\eqref{eq:appLhat} implies that $A$ stays out under $G_B$.
Hence, the equivalence holds for all $0<L<m_B$.

By \eqref{eq:appg} and \eqref{eq:margin},
\[
\frac{\mathrm d}{\mathrm dL}
\mathcal F\left(K_H-(K_H-K_L)
\frac{(1-\rho_B)L}{m_B}\right)
<\frac{1}{m_B}
<\frac{1-\rho_A}{m_A}+\frac{\rho_B}{m_B}.
\]
The left-hand side of \eqref{eq:appLhat} exceeds the
right-hand side at $L=\underline L_K$ and falls below
it at $L=m_B$. Thus, there exists a unique
$\hat L\in(\underline L_K,m_B)$ such that $\bar X_{G_A}\ge\bar X_{G_B}$ for $L\le\hat L$ and $\bar X_{G_A}<\bar X_{G_B}$ for $L>\hat L$.
\end{enumerate}

For $\bar X_{G_A}\ne\bar X_{G_B}$, define
$\hat h(L)=\frac{L(\rho_Aq_{A,G_A}-\rho_Bq_{B,G_B})}{\bar X_{G_A}-\bar X_{G_B}}.$
Then
$\pi_{S,G_A}-\pi_{S,G_B}
=(\bar X_{G_A}-\bar X_{G_B})(h-\hat h(L)).$
For $\bar X_{G_A}=\bar X_{G_B}$, set $\hat h(L)=-\infty$
if $\rho_Aq_{A,G_A}<\rho_Bq_{B,G_B}$ and
$\hat h(L)=+\infty$ otherwise.

Thus, for $L\le\hat L$, the supplier chooses $G_A$
if $h>\hat h(L)$ and $G_B$ otherwise.
For $L>\hat L$, the supplier chooses $G_A$
if $h<\hat h(L)$ and $G_B$ otherwise.
\hfill\Halmos

\medskip

\noindent \textbf{Proof of Proposition~\ref{prop:financing-premia}}\par\nobreak
Let $\xi\in\{\rho_A,\eta_A\}$ vary, holding all other primitives fixed.
By \eqref{eq:appsolo}, $B$ has the same best response to $q_A=0$ under $N$ and $G_A$.
Thus, by concavity and uniqueness of equilibrium, for $z\in\{N,G_A\}$,
\[
 q_{A,z}>0
 \quad\Longleftrightarrow\quad
 \left.\frac{\partial\pi_A}{\partial q_A}\right|_{q_A=0,\,q_B=K_H-(K_H-K_L)L/m_B}>0
 \quad\Longleftrightarrow\quad
 m_A>(1-\rho_A z_A)\underline m.
\]
For fixed $\eta_A$, the exit thresholds under $N$ and $G_A$, respectively, are
$\underline{\rho}_A=1-\frac{(1+\eta_A)w+\underline m}{p},$ $\bar{\rho}_A=1-\frac{(1+\eta_A)w}{p-\underline m},$
provided that the thresholds lie in the admissible range of $\rho_A$.
At $B$'s best response to $q_A=0$, 
$\mathcal F(K_H-(K_H-K_L)L/m_B)>L/m_B$,
so $\underline m<m_B<p$.

Provider $B$ orders under $N$ by Lemma~\ref{lem:baseline} and under $G_A$ by assumption.
When both providers order under policy $z$, summing the two conditions in \eqref{eq:guarantee-kkt} gives
$\mathcal F(Q_z)+\Pr(K>Q_z)=\frac{(1-\rho_A z_A)L}{m_A}+\frac{L}{m_B}.$
By \eqref{eq:margin}, the derivatives of $(1-\rho_A)L/m_A$ with respect to $\rho_A$ and $\eta_A$ are $L(1+\eta_A)w/m_A^2$ and $L(1-\rho_A)w/m_A^2$, respectively. Since $m_A>0$ and $\rho_A>0$,
\[
 0<\frac{\partial[(1-\rho_A)L/m_A]}{\partial\xi}
 \le (1-\rho_A)\frac{\partial(L/m_A)}{\partial\xi}
 <\frac{\partial(L/m_A)}{\partial\xi}.
\]
Since $\mathcal F(Q_z)+\Pr(K>Q_z)$ is strictly decreasing in $Q_z$ for $Q_z>K_L$, total orders fall as $\xi$ rises while $A$ orders. After $A$ exits, $B$'s sole order is fixed. Hence $\bar X_z$ is nonincreasing in $\xi$ under both policies.

Suppose first that $m_A>\underline m$. Then $A$ orders under both policies and $K_L<Q_N<Q_{G_A}$ by the proof of Proposition~\ref{prop:guarantee}(i).
For $Q_z<K_H$, implicit differentiation using \eqref{eq:appg} gives
\begin{equation}\label{eq:credit-order-response}
 -\frac{\partial Q_z}{\partial\xi}
 =\frac{2(K_H-K_L)}{3-(K_L/Q_z)^2}
 \frac{\partial}{\partial\xi}\left(\frac{(1-\rho_A z_A)L}{m_A}\right).
\end{equation}
If $Q_{G_A}<K_H$, both factors on the right of \eqref{eq:credit-order-response} are larger under $N$, so
$ -\frac{\partial Q_N}{\partial\xi}>-\frac{\partial Q_{G_A}}{\partial\xi}>0.$
Since $\frac{\mathrm{d}\bar X}{\mathrm{d}Q}=\Pr(K>Q)$, expected sales fall faster under $N$.
If $Q_N<K_H<Q_{G_A}$, expected sales fall under $N$ and remain at $\bar K$ under $G_A$.
Thus $\bar X_{G_A}-\bar X_N$ increases strictly in $\xi$.

To compare deliveries shifted from $B$, subtract $A$'s deliveries from total sales.
Multiplying $B$'s first-order condition in \eqref{eq:guarantee-kkt} by $Q_z$ and using $\mathcal F(Q)+Q\frac{\mathrm{d}\mathcal F(Q)}{\mathrm{d}Q}=\Pr(K>Q)$ gives
$\bar x_{A,z}=\frac{LQ_z}{m_B}-q_{B,z}\Pr(K>Q_z),$ $\bar x_{B,z}=\bar X_z-\bar x_{A,z}.$
Since $B$ pays the same expected rent $L$ under both policies, differentiating along $B$'s first-order condition for $K_L<Q_z<K_H$ gives
\[
 -\frac{\mathrm{d}\bar x_{B,z}}{\mathrm{d}Q_z}
 =\frac{L}{m_B}+\frac{q_{B,z}}{K_H-K_L}
 -\Pr(K>Q_z)\left(1+\frac{\mathrm{d}q_{B,z}}{\mathrm{d}Q_z}\right).
\]
By \eqref{eq:rival-response}, both $q_{B,z}$ and $-1-\frac{\mathrm{d}q_{B,z}}{\mathrm{d}Q_z}$ are positive and strictly decreasing in $Q_z$ while $B$ orders and $K_L<Q_z<K_H$.

If $Q_{G_A}<K_H$, then $Q_N<Q_{G_A}$ and $\Pr(K>Q_N)>\Pr(K>Q_{G_A})$, so
$-\frac{\mathrm d\bar x_{B,N}}{\mathrm dQ_N}
>-\frac{\mathrm d\bar x_{B,G_A}}{\mathrm dQ_{G_A}}>0$.
This inequality and \eqref{eq:credit-order-response} give, by the chain rule,
$\frac{\partial\bar x_{B,N}}{\partial\xi}>
 \frac{\partial\bar x_{B,G_A}}{\partial\xi}>0$.

If $Q_N<K_H<Q_{G_A}$,
then $-\Pr(K>Q_N)
\left(1+\frac{\mathrm dq_{B,N}}{\mathrm dQ_N}\right)>0$.
Using \eqref{eq:credit-order-response} and $2(K_H-K_L)L/m_B=2(K_H-Q_N)+[1-(K_L/Q_N)^2]q_{A,N}$ from $B$'s first-order condition, we obtain
\[
\begin{aligned}
 \frac{\partial\bar x_{B,N}}{\partial\xi}
 >-\left(\frac{L}{m_B}+\frac{q_{B,N}}{K_H-K_L}\right)
 \frac{\partial Q_N}{\partial\xi}=\frac{2K_H-[1+(K_L/Q_N)^2]q_{A,N}}{3-(K_L/Q_N)^2}
 \frac{\partial(L/m_A)}{\partial\xi}
 >\frac{K_H}{2}\frac{\partial(L/m_A)}{\partial\xi},
\end{aligned}
\]
where the last inequality follows from $q_{A,N}<Q_N/2<K_H/2$ by Lemma~\ref{lem:baseline}.

Under $G_A$, all GPUs sell, so $\bar x_{A,G_A}+\bar x_{B,G_A}=\bar K$ and \eqref{eq:guarantee-kkt} gives
$\bar x_{B,G_A}/\bar x_{A,G_A}=(1-\rho_A)m_B/m_A$.
Differentiating the log of this ratio and using $\bar x_{A,G_A}\bar x_{B,G_A}\le\bar K^2/4$ gives
\[
\begin{aligned}
 0<\frac{\partial\bar x_{B,G_A}}{\partial\xi}
 =\frac{\bar x_{A,G_A}\bar x_{B,G_A}}{\bar K}
 \frac{\partial\ln[(1-\rho_A)L/m_A]}{\partial\xi}
 \le\frac{\bar K}{4(L/m_A)}\frac{\partial(L/m_A)}{\partial\xi}
 <\frac{K_H}{2}\frac{\partial(L/m_A)}{\partial\xi},
\end{aligned}
\]
where $2L/m_A>L/m_A+L/m_B>\bar K/K_H$ since $m_A<m_B$ and $Q_N<K_H$.
Thus $\bar x_{B,N}-\bar x_{B,G_A}$ also increases strictly in $\xi$.
Continuity of equilibrium orders and deliveries extends both comparisons across $Q_{G_A}=K_H$.

Once $m_A\le\underline m$, $B$ orders alone under $N$, so $\bar X_N=\bar x_{B,N}$ is independent of $\xi$ by \eqref{eq:appF} and \eqref{eq:appsolo}.
Under $G_A$, as $\xi$ rises, $\bar X_{G_A}$ weakly decreases and $\bar x_{B,G_A}$ weakly increases by \eqref{eq:appF} and \eqref{eq:rival-response}.
Hence, both $\bar X_{G_A}-\bar X_N$ and
$\bar x_{B,N}-\bar x_{B,G_A}$ weakly decrease in $\xi$
and equal zero when $m_A\le(1-\rho_A)\underline m$.

By continuity, both attain their maxima at $m_A=\underline m$ whenever this threshold is feasible. \hfill\Halmos

\medskip

\noindent \textbf{Proof of Corollary~\ref{cor:credit-limits}}\par\nobreak
By the tie-breaking rule, the supplier guarantees $A$'s lease only if $A$ orders.
Since $A$ faces the same expected rent under $G_A$ and $G_{AB}$ and $\mathcal F(Q_{G_A})\ge\mathcal F(Q_{G_{AB}})$, \eqref{eq:guarantee-kkt} implies $q_{A,G_A}>0$.
By the entry condition in the proof of Proposition~\ref{prop:financing-premia} and \eqref{eq:margin}, this requires
$m_A>(1-\rho_A)\underline m \Longleftrightarrow \eta_A<\frac{(1-\rho_A)(p-\underline m)}{w}-1.$

Let $z\in\{G_A,G_{AB}\}$ be the selected policy and $k\in\{N,G_B\}$
the corresponding policy without $A$'s guarantee.
By optimality and the tie-breaking rule,
$\pi_{S,z}>\pi_{S,k}$.
Substituting $q_{B,z}-q_{B,k}=Q_z-Q_k-q_{A,z}+q_{A,k}$ into \eqref{eq:supplier} gives
\[
 0<L\big[(\rho_A-\rho_Bz_B)q_{A,z}+\rho_Bz_B(q_{A,k}+Q_z-Q_k)\big]
 <h(\bar X_z-\bar X_k),
\]
where the first inequality follows from $q_{A,z}>0$, $\rho_A>\rho_Bz_B$, and $Q_z\ge Q_k$ by Proposition~\ref{prop:guarantee}(i).
Since $L<m_B$ and $\bar X_z>\bar X_k$, $K_L<Q_k<\min\{Q_z,K_H\}$.

By \eqref{eq:guarantee-root} under $k$, $\Pr(K>Q_k)\le(1-\rho_Bz_B)L/m_B$.
Since $\frac{\mathrm{d}\bar X}{\mathrm{d}Q}=\Pr(K>Q)$ is nonincreasing in $Q$ and zero for $Q\ge K_H$,
\[
 \bar X_z-\bar X_k
 \le \Pr(K>Q_k)\bigl(\min\{Q_z,K_H\}-Q_k\bigr)
 \le \frac{L}{m_B}\bigl(\min\{Q_z,K_H\}-Q_k\bigr).
\]

If $q_{B,z}>0$, uniform supply, $B$'s first-order condition in \eqref{eq:guarantee-kkt}, and \eqref{eq:appg} give
\[
\begin{aligned}
 \frac{\min\{Q_z,K_H\}-Q_k}{K_H-K_L}
 &=\Pr(K>Q_k)-\Pr(K>Q_z)
 \le\frac{(1-\rho_Bz_B)L}{m_B}-\Pr(K>Q_z)\\
 &=-q_{A,z}\left.\frac{\mathrm{d}\mathcal F(Q)}{\mathrm{d}Q}\right|_{Q=Q_z}
 <\frac{q_{A,z}}{2(K_H-K_L)}.
\end{aligned}
\]
The maximum of $-\frac{\mathrm d\mathcal F(Q)}{\mathrm dQ}$ occurs at $Q=K_H$ and equals $\frac{\bar K}{K_H^2}<\frac{1}{2(K_H-K_L)}$.
Thus $q_{A,z}>2(\min\{Q_z,K_H\}-Q_k)$ if $B$ orders under $z$. 
If $q_{B,z}=0$, then $q_{A,z}=Q_z>\min\{Q_z,K_H\}-Q_k$.
In either case, both $Lq_{A,z}$ and $L(q_{A,k}+Q_z-Q_k)$ are at least $m_B(\bar X_z-\bar X_k)$.
Substituting into the profit comparison gives
 $\rho_A m_B(\bar X_z-\bar X_k)<h(\bar X_z-\bar X_k),$
so $\rho_A<h/m_B$.

If the supplier selects $G_A$ and both providers order, the additional expected payment is $\rho_A Lq_{A,G_A}$. The stronger order bound gives
$ 2\rho_A m_B(\bar X_{G_A}-\bar X_N)
 <\rho_A Lq_{A,G_A}<h(\bar X_{G_A}-\bar X_N).$
Hence $\rho_A<h/(2m_B)$. \hfill\Halmos

\medskip
\noindent \textbf{Proof of Proposition~\ref{cor:private-guarantee}}\par\nobreak
By optimality and the tie-breaking rule, $\pi_{S,z}>\pi_{S,N}$.
Thus \eqref{eq:guarantee-profit-gain} implies $\bar X_z>\bar X_N$ and hence $Q_z>Q_N$.

\textit{(i)} Suppose $\bar x_{B,z}\ge\bar x_{B,N}$.
For each policy, substituting \eqref{eq:guarantee-kkt} into \eqref{eq:buyer} and using \eqref{eq:appg} gives
\begin{equation}\label{eq:appcustomerprofitdelivery}
 \pi_{i,z}
 =-m_i q_{i,z}^2\left.\frac{\mathrm{d}\mathcal F(Q)}{\mathrm{d}Q}\right|_{Q=Q_z}
 =m_i\bar x_{i,z}^2
 \begin{cases}
 \dfrac{1-(K_L/Q_z)^2}{2(K_H-K_L)\mathcal F(Q_z)^2},&K_L<Q_z<K_H,\\[5pt]
 \dfrac{1}{\bar K},&Q_z\ge K_H.
 \end{cases}
\end{equation}
The coefficient of $m_i\bar x_{i,z}^2$ increases with $Q_z$ up to $K_H$ and remains constant thereafter.
Since $m_B>m_A$ and $\bar x_{B,N}>\bar x_{A,N}$ by Lemma~\ref{lem:baseline}, convexity of the square gives
\[
\begin{aligned}
 \sum_i m_i(\bar x_{i,z}^2-\bar x_{i,N}^2)
 &\ge 2\sum_i m_i\bar x_{i,N}(\bar x_{i,z}-\bar x_{i,N})\\
 &=2m_A\bar x_{A,N}(\bar X_z-\bar X_N)
 +2(m_B\bar x_{B,N}-m_A\bar x_{A,N})(\bar x_{B,z}-\bar x_{B,N})\ge0.
\end{aligned}
\]
Thus $\pi_{A,z}+\pi_{B,z}\ge\pi_{A,N}+\pi_{B,N}$. Together with $\pi_{S,z}>\pi_{S,N}$, this gives $W_z>W_N$.

\textit{(ii)} Suppose $\bar x_{B,z}<\bar x_{B,N}$.
Since $\bar x_{B,G_B}\ge\bar x_{B,N}$ by the proof of Proposition~\ref{prop:guarantee}(i), $z\in\{G_A,G_{AB}\}$.
For any policy $z$ with $\bar X_z>\bar X_N$, define the break-even margin per GPU for comparing $W_z$ and $W_N$ by
\begin{equation}\label{eq:private-surplus-cutoff}
 \tilde h_z=\frac{L(Q_z-Q_N)+(m_B-m_A)(\bar x_{B,N}-\bar x_{B,z})}{\bar X_z-\bar X_N}-m_A.
\end{equation}
By \eqref{eq:joint-policy-comparison}, $W_z-W_N=(\bar X_z-\bar X_N)(h-\tilde h_z)$.
Hence $W_z<W_N$ if and only if $h<\tilde h_z$.

For $Q_z\ge Q_N$, concavity of expected sales and \eqref{eq:appPhi} give
$ m_B(\bar X_z-\bar X_N)\le m_B\Pr(K>Q_N)(Q_z-Q_N)\le L(Q_z-Q_N).$
Substituting into \eqref{eq:joint-policy-comparison} yields
\begin{equation}\label{eq:joint-displacement-bound}
 W_z-W_N\le [h-(m_B-m_A)](\bar X_z-\bar X_N)
 -(m_B-m_A)(\bar x_{B,N}-\bar x_{B,z}).
\end{equation}
If $z=G_A$ and both providers order, Proposition~\ref{prop:guarantee}(ii) and the strict increase in sales shown above give
$\bar x_{B,N}-\bar x_{B,G_A}>\bar X_{G_A}-\bar X_N>0$.
Thus, for $h\le 2(m_B-m_A)$, \eqref{eq:joint-displacement-bound} implies
$W_{G_A}-W_N<[h-2(m_B-m_A)](\bar X_{G_A}-\bar X_N)\le0.$\nobreak\hfill\Halmos

\medskip\noindent \textbf{Proof of Lemma \ref{prop:surplus}}\par\nobreak
\textit{(i)} Suppose $L\le\underline L_K$. By Lemma~\ref{lem:baseline} and Proposition~\ref{prop:guarantee}(i),
$Q_z\ge Q_N\ge K_H$ and $\bar X_z=\bar K$.
If provider $i$ ordered alone, its first-order condition would require $m_i\Pr(K>Q_z)=(1-\rho_i z_i)L>0$.
Since $Q_z\ge K_H$, both providers order under every policy, and \eqref{eq:guarantee-kkt} gives
$\bar x_{B,z}=\frac{(1-\rho_A z_A)LQ_z}{m_A}=\bar K-\frac{(1-\rho_B z_B)LQ_z}{m_B}.$
By the proof of Proposition~\ref{prop:guarantee}(i), adding $A$'s guarantee at fixed $z_B$ strictly increases $Q_z$ and hence reduces $\bar x_{B,z}$.
Thus \eqref{eq:joint-policy-comparison} gives $W_{G_A}<W_N$ and $W_{G_{AB}}<W_{G_B}$.

Under $N$ and $G_B$, $LQ_z=m_A\bar x_{B,z}$. Since $Q_{G_B}>Q_N$, we have $\bar x_{B,G_B}>\bar x_{B,N}$ and
 $W_{G_B}-W_N=(m_B-2m_A)(\bar x_{B,G_B}-\bar x_{B,N}).$
The chain therefore selects $G_B$ if $m_B>2m_A$ and $N$ otherwise.

\textit{(ii)} Suppose $\underline L_K<L<m_B$.
Varying production cost $c$ alone leaves orders and deliveries unchanged under each policy.
Since $h=w-c$, \eqref{eq:joint-policy-comparison} gives, for any two distinct policies $z$ and $k$,
$\frac{\mathrm d(W_z-W_k)}{\mathrm dh}=\bar X_z-\bar X_k.$
If $\bar X_z=\bar X_k$, the allocation of deliveries and total rent determine $W_z-W_k$ independently of $h$.
The profit ranking and the tie-breaking rule are then fixed, so at least one of the two policies is never selected.
Thus, as $h$ rises, the chain can switch from $k$ to $z$ only if $\bar X_z>\bar X_k$.

By Proposition~\ref{prop:guarantee}(i), $\bar X_N\le\bar X_{G_i}\le\bar X_{G_{AB}}$ for $i=A,B$.
Hence, if selected, $N$ comes first and $G_{AB}$ last.
If $\bar X_{G_A}>\bar X_{G_B}$ and both policies are selected for some values of $h$, $G_B$ precedes $G_A$.
It remains to exclude $G_A$ when $\bar X_{G_A}\le\bar X_{G_B}$.

By the proof of Proposition~\ref{prop:guarantee}(i), $\bar x_{B,G_A}\le\bar x_{B,N}\le\bar x_{B,G_B}$.
If $\bar X_{G_A}=\bar X_{G_B}<\bar K$, then $Q_{G_A}=Q_{G_B}$.
If $\bar X_{G_A}=\bar X_{G_B}=\bar K$, both providers order under $G_B$, so $Q_{G_A}>Q_{G_B}$ by the proof of Proposition~\ref{prop:policy}.
In either case, \eqref{eq:joint-policy-comparison} gives $W_{G_A}\le W_{G_B}$.

Suppose $\bar X_{G_A}<\bar X_{G_B}$.
For $h\le m_B-m_A$, \eqref{eq:joint-displacement-bound} gives $W_{G_A}\le W_N$.
For $h\ge m_B-m_A$, compare $G_B$ with $G_A$.
By the proof of Proposition~\ref{prop:policy}, only $B$ orders under $G_B$ and $K_L<Q_{G_A}<Q_{G_B}<K_H$.
By \eqref{eq:guarantee-root} and $B$'s first-order condition under $G_B$,
$ m_A\Pr(K>Q_{G_A})\le(1-\rho_A)L<(1-\rho_B)L=m_B\Pr(K>Q_{G_B}).$
Since $K$ is uniform, this implies
$\frac{m_B(Q_{G_B}-Q_{G_A})}{K_H-K_L}<(m_B-m_A)\Pr(K>Q_{G_A}).$
If $B$ orders under $G_A$, \eqref{eq:appg} and \eqref{eq:guarantee-kkt} give
\[
 \frac{L}{m_B}-\Pr(K>Q_{G_A})
 =\frac{q_{A,G_A}[1-(K_L/Q_{G_A})^2]}{2(K_H-K_L)}
 \le\frac{q_{A,G_A}}{K_H-K_L}.
\]
If $q_{B,G_A}=0$, the same bound holds since $L/m_B<1<\Pr(K>Q_{G_A})+Q_{G_A}/(K_H-K_L)$ and $q_{A,G_A}=Q_{G_A}$.
By \eqref{eq:appF},
\[
 \bar X_{G_B}-\bar X_{G_A}
 =(Q_{G_B}-Q_{G_A})\left[\Pr(K>Q_{G_A})-\frac{Q_{G_B}-Q_{G_A}}{2(K_H-K_L)}\right]
 \ge\frac{Q_{G_B}-Q_{G_A}}{2}\Pr(K>Q_{G_A}).
\]
Combining these bounds with $\bar x_{A,G_A}\ge q_{A,G_A}\Pr(K>Q_{G_A})$ gives
\[
\begin{aligned}
 L(Q_{G_B}-Q_{G_A})-m_B(\bar X_{G_B}-\bar X_{G_A})
 &\le\frac{m_B(Q_{G_B}-Q_{G_A})}{K_H-K_L}
 \left(q_{A,G_A}+\frac{Q_{G_B}-Q_{G_A}}{2}\right)\\
 &<(m_B-m_A)(\bar x_{B,G_B}-\bar x_{B,G_A}).
\end{aligned}
\]
The last inequality uses $\bar x_{B,G_B}-\bar x_{B,G_A}=\bar X_{G_B}-\bar X_{G_A}+\bar x_{A,G_A}$, since only $B$ orders under $G_B$.
Hence, for $h\ge m_B-m_A$, \eqref{eq:joint-policy-comparison} gives
$ W_{G_B}-W_{G_A}>[h-(m_B-m_A)](\bar X_{G_B}-\bar X_{G_A})\ge0.$
Thus the chain selects $G_A$ only if $\bar X_{G_A}>\bar X_{G_B}$.
As $h$ rises, the policies occur in the order $N$, $G_B$, $G_A$, $G_{AB}$, with some intervals possibly empty.\nobreak\hfill\Halmos

\medskip
\noindent \textbf{Proof of Lemma~\ref{lem:matched-orders}}\par\nobreak
When $s_i=s_i^0$ and $s_j=0$ as in \eqref{eq:matching-discount}, $G_i$ and $M_i$ induce identical equilibrium orders and deliveries.
Hence
 $\pi_{S,G_i}-\pi_{S,M_i}=s_i^0\bar x_{i,G_i}-\rho_i Lq_{i,G_i}.$
Fix all primitives except $\eta_i$.
Holding $q_j$ fixed, differentiate \eqref{allocation_q} with respect to $q_i$.
Since $q_i=Q-q_j$ and $\frac{\mathrm d\bar X(Q)}{\mathrm dQ}=\Pr(K>Q)$, we obtain
\[
 \frac{\partial\bar x_i}{\partial q_i}
 =\mathcal F(Q)+q_i\frac{\mathrm d\mathcal F(Q)}{\mathrm dQ}
 =\Pr(K>Q)-q_j\frac{\mathrm d\mathcal F(Q)}{\mathrm dQ}.
\]
Substituting $j$'s first-order condition from \eqref{eq:guarantee-kkt} under $G_i$ gives
$ \left.\frac{\partial\bar x_i}{\partial q_i}\right|_{G_i}
 =\mathcal F(Q_{G_i})R_i(Q_{G_i}),$
where
\[
 R_i(Q)=
 \frac{\Pr(K>Q)}{\mathcal F(Q)}
 +\max\left\{1-\frac{L}{m_j\mathcal F(Q)},0\right\},\qquad Q>K_L.
\]
If $q_{i,G_i}>0$, $i$'s first-order condition in \eqref{eq:guarantee-kkt} and \eqref{eq:matching-discount} give
\begin{align}
 \frac{(1-\rho_i)L}{m_i}
 &=\mathcal F(Q_{G_i})R_i(Q_{G_i})<\mathcal F(Q_{G_i}),\label{eq:matched-order-condition}\\
 \frac{s_i^0\bar x_{i,G_i}}{\rho_i Lq_{i,G_i}}
 &=\frac{m_i\mathcal F(Q_{G_i})}{(1-\rho_i)(1+\eta_i)L}
 =\frac{1}{(1+\eta_i)R_i(Q_{G_i})}.\label{eq:matched-cost-ratio}
\end{align}
The strict inequality follows from \eqref{eq:appg}.
If $q_{i,G_i}=0$, both costs are zero and $R_i(Q_{G_i})=1$.
Thus in either case, $\pi_{S,G_i}>\pi_{S,M_i}$ if and only if $(1+\eta_i)R_i(Q_{G_i})<1$.

For $K_L<Q<K_H$, \eqref{eq:appF} gives
$ \frac{\Pr(K>Q)}{\mathcal F(Q)}
 =\left(1+\frac{Q-K_L^2/Q}{2(K_H-Q)}\right)^{-1}.$
This ratio decreases strictly in $Q$ up to $K_H$ and is zero thereafter.
Since $\mathcal F(Q)$ decreases in $Q$, the second term in $R_i(Q)$ is also nonincreasing in $Q$.

As $\eta_i$ rises, $m_i$ falls by \eqref{eq:margin}, so the right-hand side of \eqref{eq:guarantee-root} under $G_i$ weakly decreases at each fixed $Q$.
It is continuous in $(Q,\eta_i)$ and strictly decreasing in $Q$ for $Q>K_L$.
Thus $Q_{G_i}$ is continuous and nonincreasing in $\eta_i$, so $R_i(Q_{G_i})$ is continuous, positive, and nondecreasing in $\eta_i$.
Hence $(1+\eta_i)R_i(Q_{G_i})$ increases strictly in $\eta_i$, and the cost ratio in \eqref{eq:matched-cost-ratio} decreases strictly while $i$ orders.

By \eqref{eq:matched-order-condition} and \eqref{eq:margin},
$q_{i,G_i}>0 \Longrightarrow m_i>(1-\rho_i)L \Longrightarrow 0\le\eta_i<\frac{(1-\rho_i)(p-L)}{w}-1.$
If $(1-\rho_i)(p-L)\le w$, then $i$ never orders and we set $\bar\eta_i=0$.

Otherwise, we locate the cutoff by solving \eqref{eq:guarantee-root} under $G_i$ for $0\le\eta_i<\frac{(1-\rho_i)(p-L)}{w}-1$, including any premiums outside the admissible range.
At $Q=K_L$, the right-hand side is at least $m_i/(1-\rho_i)>L$, so $Q_{G_i}>K_L$ throughout the interval.
By \eqref{eq:matched-order-condition} and $\mathcal F(Q_{G_i})\le1$,
$ \frac{(1-\rho_i)L}{m_i}\le R_i(Q_{G_i})\le1,$
where $R_i(Q_{G_i})=1$ if $q_{i,G_i}=0$.
Hence $\left.(1+\eta_i)R_i(Q_{G_i})\right|_{\eta_i=0}\le 1$. Both bounds tend to one at the upper endpoint, so
$\lim_{\eta_i\uparrow (1-\rho_i)(p-L)/w-1} (1+\eta_i)R_i(Q_{G_i})=\frac{(1-\rho_i)(p-L)}{w}>1.$
By continuity and strict monotonicity in $\eta_i$, $(1+\eta_i)R_i(Q_{G_i})$ equals one at a unique $\bar\eta_i$.
Thus, for every admissible $\eta_i$,
 $\pi_{S,G_i}>\pi_{S,M_i}$ if and only if $\eta_i<\bar\eta_i$.

Finally, \eqref{eq:matching-discount} gives $\pi_{i,M_i}=\pi_{i,G_i}/(1-\rho_i)$ and $\pi_{j,M_i}=\pi_{j,G_i}$.
Adding the three firms' profit changes yields
\[
 W_{M_i}-W_{G_i}
 =\frac{\rho_i}{1-\rho_i}\pi_{i,G_i}+\rho_i Lq_{i,G_i}-s_i^0\bar x_{i,G_i}
 =\eta_i s_i^0\bar x_{i,G_i}\ge0.
\]
Since $s_i^0>0$ and $\mathcal F(Q_{G_i})>0$, the inequality is strict if and only if $\eta_i>0$ and $q_{i,G_i}>0$.\nobreak\hfill\Halmos

\medskip
\noindent\textbf{Proof of Proposition~\ref{prop:discount}}\par\nobreak
\textit{(i)} By Proposition~\ref{prop:policy} and Lemma~\ref{lem:discount-adoption}, the supplier offers no support if $L\le\underline L_K$. For $L>\underline L_K$,
$\max_{z\in\mathcal Z}\pi_{S,z}>\pi_{S,N}\iff h>h_0(L),$
$\max_{s\in[0,w]^2}\pi_{S,s}>\pi_{S,N}\iff h>h_D(L).$
Thus, for $L>\underline L_K$, the supplier offers no support if and only if $h\le\min\{h_0(L),h_D(L)\}$.

\textit{(ii)} Fix $z\in\{G_A,G_B,G_{AB}\}$ and optimize discounts at each $h$. By \eqref{eq:guarantee-profit-gain} and \eqref{eq:discount-profit-gain},
\begin{equation}\label{eq:instrument-margin-cutoffs}
 \pi_{S,z}-\max_{s\in[0,w]^2}\pi_{S,s}
 =\min_{s\in[0,w]^2}\left\{h(\bar X_z-\bar X_s)
 +\sum_{i\in\{A,B\}}\bigl(s_i\bar x_{i,s}-L\rho_i z_i q_{i,z}\bigr)\right\}.
\end{equation}
Varying $h$ through $c$ leaves orders and deliveries unchanged. 
The pointwise minimum of affine functions of $h$ in \eqref{eq:instrument-margin-cutoffs} is concave. 
It is continuous because the slopes satisfy $|\bar X_z-\bar X_s|\le\bar K$. 
Extending the comparison to $h=0$ by continuity gives $\pi_{S,z}\le\pi_{S,N}=\max_{s\in[0,w]^2}\pi_{S,s}=0$.

Thus, there exist thresholds
$\underline h_z(L)\le\overline h_z(L)$ such that
$\pi_{S,z}>\max\limits_{s\in[0,w]^2}\pi_{S,s} \Longleftrightarrow \underline h_z(L)<h<\overline h_z(L).$
Set both thresholds to zero if the interval is empty and $\overline h_z(L)=+\infty$ if the inequality holds at $h=w$. Suppose the supplier offers support.
If $\underline h_z(L)<h<\overline h_z(L)$ for at least one $z$, the supplier guarantees rent.
Otherwise, it offers GPU discounts.

By \eqref{eq:instrument-margin-cutoffs}, \(\pi_{S,z}-\pi_{S,s^*}\) is nondecreasing in \(h\) if \(\bar X_z\ge\bar X_{s^*}\) and constant if \(\bar X_z=\bar X_{s^*}\). Reoptimizing discounts can only reduce this difference.

Finally, fix all other primitives and consider two admissible values $\eta_i^L<\eta_i^H$ of $\eta_i$.
Given the optimal discounts $s^*$ at $\eta_i^H$, construct a feasible pair at $\eta_i^L$ by setting
$\tilde s_i=\max\left\{0,w-\frac{1+\eta_i^H}{1+\eta_i^L}(w-s_i^*)\right\}\le s_i^*,$ $\tilde s_j=s_j^*,\quad j\ne i.$
If $\tilde s_i>0$, then $(1+\eta_i^L)(w-\tilde s_i)=(1+\eta_i^H)(w-s_i^*)$, so both orders and deliveries are unchanged by \eqref{eq:discount-procurement}.
If $\tilde s_i=0$, then $(1+\eta_i^L)w\le(1+\eta_i^H)(w-s_i^*)$. Thus \eqref{eq:discount-procurement}, \eqref{eq:guarantee-root}, and \eqref{eq:rival-response} give
 $\bar X_{\tilde s}(\eta_i^L)\ge\bar X_{s^*}(\eta_i^H)$ and $\bar x_{j,\tilde s}(\eta_i^L)\le\bar x_{j,s^*}(\eta_i^H).$

In either case, $\pi_{S,t}=h\bar X_t-t_i\bar x_{i,t}-t_j\bar x_{j,t}$ gives
\[
\begin{aligned}
 \max_{t\in[0,w]^2}\pi_{S,t}(\eta_i^L)-\max_{t\in[0,w]^2}\pi_{S,t}(\eta_i^H)
 \ge \pi_{S,\tilde s}(\eta_i^L)-\pi_{S,s^*}(\eta_i^H)\ge (s_i^*-\tilde s_i)\bar x_{i,s^*}(\eta_i^H)\ge0.
\end{aligned}
\]
If $s_i^*>0$, then $s_i^*<h\le w$ and $\bar x_{i,s^*}(\eta_i^H)>0$ by the proof of Lemma~\ref{lem:discount-adoption}. Hence $\tilde s_i<s_i^*$, so the supplier's maximum profit under discounts is strictly lower at $\eta_i^H$. \hfill\Halmos

\medskip
\noindent\textbf{Proof of Proposition~\ref{prop:single-equity-outcomes}}\par\nobreak
\textit{(i)} Fix $\alpha_j=0$ and $0\le\alpha_i<\hat\alpha_i<1$.
Let $k$ and $z$ be the distinct policies selected at $\alpha_i$ and $\hat\alpha_i$, respectively.
Under each policy, orders are independent of the stake.
By \eqref{eq:supplier}, optimality of $k$ at $\alpha_i$ and of $z$ at $\hat\alpha_i$ gives
\begin{equation}\label{eq:single-stake-order}
 \alpha_i(\pi_{i,z}-\pi_{i,k})
 \le \pi_{S0,k}-\pi_{S0,z}
 \le \hat\alpha_i(\pi_{i,z}-\pi_{i,k}).
\end{equation}
The tie-breaking rule is fixed, so at least one inequality is strict.
Since $\hat\alpha_i>\alpha_i\ge0$, we obtain
 $\pi_{i,z}>\pi_{i,k}, \pi_{S0,z}\le\pi_{S0,k}.$

\textit{(ii)} By the proof of Proposition~\ref{prop:guarantee}(i), adding $j$'s guarantee or withdrawing $i$'s cannot raise $i$'s profit.
Thus (i) requires $z_i>k_i$ or $z_j<k_j$.
By Proposition~\ref{prop:guarantee}(i), adding guarantees alone cannot reduce expected sales.
Withdrawing guarantees alone cannot increase them. Hence
$\bar X_z<\bar X_k\ \Longrightarrow\ z_j<k_j,\quad \bar X_z>\bar X_k\ \Longrightarrow\ z_i>k_i.$

\textit{(iii)} If $z_i\ge k_i$ and $z_j\le k_j$, the proof of Proposition~\ref{prop:guarantee}(i) gives
 $\bar x_{i,z}\ge\bar x_{i,k},
 \bar x_{j,z}\le\bar x_{j,k},$ and $\pi_{j,z}\le\pi_{j,k}.$
By (ii), the only remaining switches are $G_{AB}\to N$ and $N\to G_{AB}$.
For $G_{AB}\to N$, part (i) gives $\pi_{i,N}>\pi_{i,G_{AB}}$.
Since $Q_N\le Q_{G_{AB}}$, the coefficient of $\bar x_i^2$ in \eqref{eq:appcustomerprofitdelivery} cannot increase.
Thus $\bar x_{i,N}>\bar x_{i,G_{AB}}$. Since $\bar X_N\le\bar X_{G_{AB}}$,
 $\bar x_{j,N}=\bar X_N-\bar x_{i,N}
 <\bar X_{G_{AB}}-\bar x_{i,G_{AB}}=\bar x_{j,G_{AB}}.$
Equation~\eqref{eq:appcustomerprofitdelivery} then gives $\pi_{j,N}<\pi_{j,G_{AB}}$.
Only $N\to G_{AB}$ can reverse any of the three comparisons. \hfill\Halmos

\medskip
\noindent\textbf{Proof of Lemma~\ref{prop:equityA}}\par\nobreak
\textit{(i)} Suppose $L\le\underline L_K$. By the proof of Lemma~\ref{prop:surplus}(i), both providers order and $\bar X_k=\bar K$ under every policy $k$.
For $j\ne i$, \eqref{eq:guarantee-kkt} and \eqref{eq:appcustomerprofitdelivery} give
\[
 m_j\bar x_{i,k}=(1-\rho_j k_j)LQ_k,\qquad
 q_{i,k}=\frac{Q_k\bar x_{i,k}}{\bar K},\qquad
 \pi_{i,k}=\frac{m_i\bar x_{i,k}^2}{\bar K}.
\]
Since $\bar x_{i,k}+\bar x_{j,k}=\bar K$, the first identity and \eqref{eq:appfull} give
$(m_A+m_B)(\bar x_{i,k}-\bar x_{i,N})=m_j\bar x_{i,k}-m_i\bar x_{j,k}=(\rho_i k_i-\rho_j k_j)LQ_k$.
For $k_i=1$, the change in $i$'s profit per dollar of expected payment on its lease is
\[
 \frac{\pi_{i,k}-\pi_{i,N}}{\rho_i Lq_{i,k}}
 =\frac{m_i}{m_A+m_B}
 \left(1-\frac{\rho_j k_j}{\rho_i}\right)
 \left(1+\frac{\bar x_{i,N}}{\bar x_{i,k}}\right).
\]

For $k\in\{G_A,G_{AB}\}$, $\rho_A>\rho_B$ implies $\bar x_{A,k}>\bar x_{A,N}$ and $\pi_{B,k}<\pi_{B,N}$.
For any ownership stakes, \eqref{eq:supplier} and $m_A<m_B$ imply
\[
 \pi_{S,k}-\pi_{S,N}
 \le \pi_{A,k}-\pi_{A,N}-\rho_A Lq_{A,k}
 <\left(\frac{2m_A}{m_A+m_B}-1\right)\rho_A Lq_{A,k}<0.
\]
Under $G_B$, $\pi_{A,G_B}<\pi_{A,N}$ and $\pi_{B,G_B}>\pi_{B,N}$.
Thus $z(\alpha_A,0)=N$.
With a stake in $B$ alone, \eqref{eq:supplier} gives
$z(0,\alpha_B)=G_B \iff \alpha_B(\pi_{B,G_B}-\pi_{B,N})>\rho_B Lq_{B,G_B} \iff \alpha_B>\bar\alpha_B.$
Substituting $\bar x_{B,N}/\bar x_{B,G_B}=[m_B+(1-\rho_B)m_A]/(m_A+m_B)$ into the ratio for $B$ gives
\begin{equation}\label{eq:equity-B-threshold}
 \bar\alpha_B=\frac{\rho_B Lq_{B,G_B}}{\pi_{B,G_B}-\pi_{B,N}}
 =\frac{(m_A+m_B)^2}{m_B[2m_B+(2-\rho_B)m_A]}>\frac12.
\end{equation}
Thus
$\bar\alpha_B<1 \iff m_B^2-\rho_Bm_Am_B-m_A^2>0 \iff m_B>\frac{\rho_B+\sqrt{\rho_B^2+4}}{2}m_A.$

\textit{(ii)} Suppose $\underline L_K<L<m_B$. By the proof of Proposition~\ref{prop:guarantee}(i),
$ \pi_{i,G_j}\le\pi_{i,k}\le\pi_{i,G_i}, k\in\{N,G_{AB}\}.$
By Proposition~\ref{prop:single-equity-outcomes}(i), each policy change strictly increases $i$'s profit as $\alpha_i$ rises.
Thus $G_j$ can occur only first and $G_i$ only last.
Let $\alpha_i^l$ be the upper endpoint of the interval for $G_j$, or zero if $G_j$ is never selected.
Let $\alpha_i^u$ be the lower endpoint of the interval for $G_i$, or one if $G_i$ is never selected.
Then $0\le\alpha_i^l\le\alpha_i^u\le1$. For $\alpha_i^l<\alpha_i<\alpha_i^u$, only $N$ and $G_{AB}$ remain. \hfill\Halmos

\medskip
\noindent\textbf{Proof of Proposition~\ref{prop:single-equity-chain}}\par\nobreak
\textit{(i)} Suppose $L\le\underline L_K$. By Proposition~\ref{prop:policy}, $z(0,0)=N$.
By Lemma~\ref{prop:equityA}(i), the policy remains $N$ unless $i=B$ and $\alpha_B>\bar\alpha_B$.
In that case, $z(0,\alpha_B)=G_B$. The proof of Lemma~\ref{prop:surplus}(i) gives
$ W(0,\alpha_B)-W(0,0)
 =(m_B-2m_A)(\bar x_{B,G_B}-\bar x_{B,N}).$
Since $\bar x_{B,G_B}>\bar x_{B,N}$, supply chain profit rises if and only if $m_B>2m_A$.

\textit{(ii)} At the given $h$, fix the policies $z$ and $k$ selected with and without equity, respectively.
Subtracting \eqref{eq:joint-policy-comparison} for the two policies gives
$ W_z-W_k=(h+m_A)(\bar X_z-\bar X_k)
 +(m_B-m_A)(\bar x_{B,z}-\bar x_{B,k})-L(Q_z-Q_k).$
For $\bar X_z\ne\bar X_k$, setting $W_z=W_k$ gives
\begin{equation}\label{eq:single-stake-surplus-cutoff}
 h_W=\frac{L(Q_z-Q_k)-(m_B-m_A)(\bar x_{B,z}-\bar x_{B,k})}
 {\bar X_z-\bar X_k}-m_A.
\end{equation}
In particular, $h_W=\tilde h_{G_j}$ for $G_j\to N$ by \eqref{eq:private-surplus-cutoff}.
Since $W_z-W_k=(\bar X_z-\bar X_k)(h-h_W)$,
$W_z>W_k$ if and only if either $\bar X_z>\bar X_k$ and $h>h_W$, or $\bar X_z<\bar X_k$ and $h<h_W$.
For $\bar X_z=\bar X_k$,
if $(m_B-m_A)(\bar x_{B,z}-\bar x_{B,k})>L(Q_z-Q_k)$, set $h_W=-\infty$.
Otherwise, set $h_W=+\infty$. \hfill\Halmos

\medskip
\noindent\textbf{Proof of Proposition~\ref{prop:equal}}\par\nobreak
\textit{(i)} Since $\alpha<1$, maximizing supplier profit in \eqref{eq:equal-objective} is equivalent to maximizing
$\frac{\pi_{S,k}}{1-\alpha}=\pi_{S0,k}+\frac{\alpha}{1-\alpha}W_k$.
The weight $\alpha/(1-\alpha)$ increases strictly in $\alpha$.
The proof of Proposition~\ref{prop:single-equity-outcomes}(i) therefore applies with $W_k$ in place of $\pi_{i,k}$.
Supply chain profit rises strictly at each policy change and stays constant between changes.

Choose $k$ such that $W_k=\max_{z\in\mathcal Z}W_z$.
For every $z$ with $W_z<W_k$, \eqref{eq:equal-objective} gives
 $\lim_{\alpha\uparrow1}(\pi_{S,k}-\pi_{S,z})=W_k-W_z>0.$
Since $\mathcal Z$ is finite, there exists $\bar\alpha<1$ such that, for $\alpha>\bar\alpha$,
 $\pi_{S,k}>\pi_{S,z}$ for every $z$ with $W_z<W_k.$
Hence $W(\alpha,\alpha)=W_k$ for $\alpha>\bar\alpha$.

\textit{(ii)} For $L\le\underline L_K$, the proof of Lemma~\ref{prop:equityA}(i) rules out $G_A$ and $G_{AB}$.
Both $N$ and $G_B$ sell $\bar K$ GPUs in expectation. By \eqref{eq:supplier},
$\pi_{S,G_B}-\pi_{S,N}=\alpha\sum_{i\in\{A,B\}}(\pi_{i,G_B}-\pi_{i,N})-\rho_B Lq_{B,G_B}.$
By Lemma~\ref{lem:baseline} and the proof of Lemma~\ref{prop:surplus}(i),
$\bar x_{B,G_B}>\bar x_{B,N}>\bar x_{A,N}>\bar x_{A,G_B}$.
Since $m_B>m_A$, \eqref{eq:appcustomerprofitdelivery} gives
\[
 0<\frac{\pi_{A,N}-\pi_{A,G_B}}{\pi_{B,G_B}-\pi_{B,N}}
 =\frac{m_A(\bar x_{A,N}+\bar x_{A,G_B})}
 {m_B(\bar x_{B,N}+\bar x_{B,G_B})}<1.
\]
Thus the providers' combined profit rises under $G_B$.
The supplier chooses $G_B$ if and only if $\alpha>\bar\alpha_e$, where
\begin{equation}\label{eq:equal-full-cutoff}
 \bar\alpha_e
 =\frac{\rho_B Lq_{B,G_B}}{\sum_{i\in\{A,B\}}(\pi_{i,G_B}-\pi_{i,N})}
 >\frac{\rho_B Lq_{B,G_B}}{\pi_{B,G_B}-\pi_{B,N}}
 =\bar\alpha_B.
\end{equation}
By \eqref{eq:joint} and the proof of Lemma~\ref{prop:surplus}(i), $\bar\alpha_e<1$ if and only if $W_{G_B}>W_N$ (equivalently, $m_B>2m_A$).
By Lemma~\ref{prop:equityA}(i), the policies differ only for $\bar\alpha_B<\alpha\le\bar\alpha_e$ within $[0,1)$.
On this interval, $z(0,\alpha)=G_B$ and $z(\alpha,\alpha)=N$.
Hence $W(\alpha,\alpha)-W(0,\alpha)=W_N-W_{G_B}$. \hfill\Halmos

\end{APPENDICES}
\end{document}